\documentclass[11pt,a4paper]{article}
\usepackage[T1]{fontenc}
\usepackage[utf8]{inputenc}
\usepackage{lmodern}
\usepackage{comment}
\usepackage[margin=28mm]{geometry}
\usepackage{amsmath,amssymb,amsthm,mathtools,booktabs,array}
\usepackage{microtype}
\usepackage{caption}
\usepackage{enumitem}
\usepackage{xcolor}
\usepackage{tikz}
\usetikzlibrary{arrows.meta,calc,positioning}
\newtheoremstyle{exstyle}{6pt}{6pt}{\normalfont}{}{\bfseries}{.}{.5em}{}
\usepackage{amsthm}
\usepackage{etoolbox}
\theoremstyle{exstyle}
\newtheorem{example}{Example}
\AtBeginEnvironment{example}{\pushQED{\qed}}
\AtEndEnvironment{example}{\popQED}
\newcommand{\scal}{\operatorname{sc}}
\tikzset{job/.style={draw,rounded corners,fill=blue!6,align=center,font=\small,inner sep=4pt},fake/.style={draw,dashed,fill=gray!8,align=center,font=\small,inner sep=4pt},op/.style={draw,fill=orange!8,align=center,font=\small,inner sep=4pt},root/.style={draw,fill=green!8,align=center,font=\small,inner sep=4pt},discard/.style={draw,fill=red!6,align=center,font=\small,inner sep=4pt},edge/.style={-{Stealth[length=2mm]},thick},repair/.style={-{Stealth[length=2mm]},thick,dashed,red!70!black},lab/.style={font=\scriptsize,fill=white,inner sep=1pt}}

\usepackage[hypertexnames=false,colorlinks=true,linkcolor=blue!45!black,citecolor=blue!45!black,
            urlcolor=blue!45!black,breaklinks=true]{hyperref}
\hypersetup{pdftitle={An EPTAS for Makespan Minimization on Uniform Machines},
            pdfsubject={Self-contained algorithm and proof}}
\setlist{topsep=5pt,itemsep=3pt,parsep=0pt}
\newtheorem{theorem}{Theorem}[section]
\newtheorem{lemma}[theorem]{Lemma}
\newtheorem{claim}[theorem]{Claim}

\newtheorem{corollary}[theorem]{Corollary}
\theoremstyle{definition}
\newtheorem{definition}[theorem]{Definition}
\theoremstyle{remark}
\newtheorem{remark}[theorem]{Remark}

\newcommand{\OPT}{\operatorname{OPT}}
\newcommand{\NN}{\mathbb{Z}_{\ge0}}
\newcommand{\ZZ}{\mathbb{Z}}

\newcommand{\norminf}[1]{\left\|#1\right\|_\infty}
\newcommand{\normone}[1]{\left\|#1\right\|_1}
\newcommand{\floor}[1]{\left\lfloor#1\right\rfloor}
\newcommand{\ceil}[1]{\left\lceil#1\right\rceil}

\newcommand{\eps}{\varepsilon}
\newcommand{\ret}{\mathrm{ret}}
\newcommand{\RRad}{\mathcal R}
\newcommand{\Err}{\mathcal E}
\newcommand{\Phys}{\mathcal P}
\newcommand{\Hard}{\mathcal H}
\title{An EPTAS for Makespan Minimization\\on Uniform Machines\\[5pt]
}
\author{Klaus Jansen, University of Kiel}
\date{\today}

\begin{document}
\maketitle

\begin{abstract}
We study the classical makespan minimization problems on identical and uniformly related machines. For both problems, we develop a deterministic efficient polynomial-time approximation scheme (EPTAS) with approximation ratio $1+\varepsilon$ for $0<\varepsilon\le1/2$ and running time
\[
2^{O(1/\varepsilon \log(1/\varepsilon))}+O(n)
\]
arithmetic operations, where $n$ denotes the number of jobs. For uniformly related machines, no restriction on the ratio of machine speeds is required. This improves the running times of the best previously known approximation schemes for both problems.

Our algorithms are based on a new integer linear programming (ILP) formulation. Instead of using variables that describe the entire set of jobs assigned to a machine, we introduce variables for operations that combine two groups of jobs, assign a group of jobs to a machine, or represent an empty machine. The resulting constraint matrix has columns of constant $\ell_1$-norm (the sum of the absolute values of the entries in a column).

For identical machines, this formulation allows us to apply a known dynamic programming algorithm for integer programming based on discrepancy theory. For uniformly related machines, however, the number of linear constraints may be considerably larger. We therefore develop a dynamic program that enforces only a subset of the linear constraints in each state of the dynamic program.
The main technical contribution for uniformly related machines is a reconstruction algorithm that transforms the resulting integer vector into a feasible schedule, even if some linear constraints are violated. 
\end{abstract}

\section{Problem, statement, and relation to the literature}\label{sec:intro}

There are \(n\ge1\) independent jobs, all available at time zero, and \(m\ge1\)
machines. Job \(j\) has processing requirement \(p_j>0\), and machine \(i\)
has speed \(s_i>0\). A job is assigned in its entirety to one machine and
takes \(p_j/s_i\) time on that machine. A schedule can therefore be
specified by an assignment \(\sigma:\{1,\ldots,n\}\to\{1,\ldots,m\}\);
its makespan is
\[
 C_{\max}(\sigma)=
 \max_{1\le i\le m}\frac{\sum_{j:\,\sigma(j)=i}p_j}{s_i}.
\]
The total processing requirement assigned to machine $i$ is its work; its completion time is this work divided by $s_i$. We write $\OPT=\min_\sigma C_{\max}(\sigma)$ for the optimal makespan. This is \(Q\|C_{\max}\) in standard scheduling notation. The identical
case \(P\|C_{\max}\) has \(s_i=1\) for every \(i\). Jobs and machines are
listed explicitly. 
All input numbers are rational and binary encoded.
We write \(|I|\) for the binary input length, including the accuracy
parameter $\eps>0$ when it is provided as a rational input. In the arithmetic model, we count exact rational arithmetic, comparisons, floor and ceiling operations, integer digit extraction, array indexing and access to a dynamic programming table as unit-cost operations. The lengths of numbers and table addresses are accounted for separately in the bit-complexity analysis.
An efficient polynomial-time approximation scheme (EPTAS) has running
time \(f(1/\eps)|I|^c\), where $f$ is a computable function and \(c\) is an absolute constant independent of \(\eps\), and returns
a solution of value at most \((1+\eps)\OPT\).

\begin{theorem}\label{thm:main}
For every $0<\varepsilon\le 1/2$, there is a deterministic
$(1+\varepsilon)$-approximation algorithm for $Q\|C_{\max}$,
and hence for $P\|C_{\max}$.
The algorithm uses
\[
2^{O(1/\varepsilon \log(1/\varepsilon))}
+O(n)
\]
operations in the arithmetic model described above, under the input convention stated immediately after the theorem.
For binary-encoded rational input, the bit complexity is \(2^{O(1/\varepsilon\log(1/\varepsilon))}+|I|^{O(1)}\), with an absolute polynomial exponent. No restriction is
imposed on the ratio of machine speeds.
\end{theorem}

\paragraph{Input convention.}
The arithmetic-operation bound in Theorem~\ref{thm:main} assumes that the fastest $\min\{m,n\}$ machines are supplied. Otherwise, they can be selected in $O(m)$ additional arithmetic and comparison operations by linear-time selection. At most $n$ machines receive jobs in any schedule. Mapping the used machines in nonincreasing order of speed to the fastest machines cannot increase any completion time; this is an existence argument, not a sorting step of the algorithm. Thus the restriction is without loss of generality. Throughout the paper, $n$ and $m$ denote the original numbers of jobs and machines.

\paragraph{Overview of the algorithms.}
The common construction first removes very slow machines (only relevant for nonidentical speeds), fixes a proposed makespan $T>0$, and rounds job sizes and machine capacities. The capacity of machine $i$ for makespan $T$ is $Ts_i$, the maximum total processing requirement that can be assigned to that machine within time $T$. To combine two groups of jobs, we form their union and round the sum of their associated sizes upwards. Each such group is represented by a rooted binary tree whose leaves are jobs and whose internal nodes are these combinations.

We formulate an integer linear program (ILP) with linear equality constraints $Ax=b$ and nonnegative integer variables $x$. Here $A$ is the constraint matrix, $b$ is the vector of required multiplicities of rounded original job sizes and machine capacities (with zero entries for intermediate sizes without original jobs), and each variable counts how often the operation represented by its column is used. There are three types of columns: combining two groups of jobs, assigning a group to a machine, and representing an empty machine. The constraints account for the original jobs, the production and consumption of intermediate groups of jobs, and the number of machines of each rounded capacity. From a nonnegative integer solution of the ILP we reconstruct a schedule using a graph: each operation has input slots for the rounded sizes it requires and output slots for the rounded sizes it produces. Matching input and output slots of the same size connects the operations into trees representing assignments of jobs to machines. The formal construction is given in Section~\ref{sec:grid}.

For identical machines the number of linear constraints is $O(\eps^{-1}\log(1/\eps))$. The known exact dynamic programming (DP) algorithm for integer programming based on discrepancy theory therefore already yields our improved bound (Section~\ref{sec:identical}). The discrepancy result used here permits partitioning a multiset of selected columns into two parts whose column sums are close to half the original sum in each coordinate.

For uniformly related machines, the number of linear constraints also depends on the number of jobs. To reduce the number of states of the dynamic program, we associate each linear constraint with the corresponding rounded job size, rounded size of a group of jobs, or rounded machine capacity. In each state of the dynamic program, we enforce only those constraints whose associated sizes are sufficiently large relative to the largest rounded size or machine capacity corresponding to a nonzero entry of a selected column. In a state, selected columns are counted with their multiplicities. We also record one distinguished copy of a selected column that attains this maximum. This column will be used later to identify a group of jobs or machine to which previously unassigned jobs can be assigned.

The resulting violations of linear constraints are repaired by assigning initially unassigned groups of jobs to larger groups or machines using a directed graph. The sizes associated with its vertices strictly increase along the edges, so every maximal directed path ends at a tree assigned to a machine. We bound the additional processing requirement assigned to each machine. Finally, jobs with sufficiently small processing requirements are inserted and a search over $T$ produces the approximation scheme. The full algorithm summary is given in Section~\ref{sec:summary}.

\paragraph{The algorithmic challenge.}
A central difficulty in designing fast approximation schemes for scheduling and packing problems is the representation of feasible assignments. Classical approaches often describe the contents of a machine or bin by configurations. A configuration for a machine (or bin) of specified capacity is a multiset of rounded job (or item) sizes whose total size does not exceed that capacity. The corresponding integer program optimizes over the multiplicities of these configurations.

For a vector $x\in\mathbb Z_{\ge0}^M$, where $M$ is the number of variables, its support is $\operatorname{supp}(x)=\{j\in\{1,\ldots,M\}:x_j\ne0\}$. A support bound is an upper bound on $|\operatorname{supp}(x)|$, the number of nonzero variables. In particular, results about support bounds often establish the existence of a feasible or optimal solution with small support, not that every solution has small support. While powerful, formulations based on configurations may have columns with large norms or require many nonzero variables.

An alternative is to represent an assignment through operations that successively combine groups of jobs. For a column, its $\ell_1$-norm is the sum of the absolute values of its entries. The resulting matrix has columns with small $\ell_1$-norm. A dynamic program that enforces all linear equality constraints of the ILP may still have too many states, particularly if the number of different rounded job sizes and rounded machine capacities is large. This leads to the guiding question of our work: \emph{Can we reduce the number of linear constraints that must be enforced in each state of the dynamic program and still reconstruct a schedule with makespan at most $(1+\eps)\OPT$?}

We answer this question affirmatively for uniformly related machines. We explicitly bound the violations of the linear constraints that are not enforced and use these bounds in a combinatorial reconstruction algorithm.

\paragraph{Known results.}

Graham~\cite{Graham66} introduced classical list scheduling for identical-machine makespan minimization.
Hochbaum and Shmoys established classical approximation schemes and the
dual-approximation framework for identical and uniform
machines~\cite{HS87,HS88}. We use this framework in the following sense: for a proposed makespan $T$, the test must accept if a schedule of makespan at most $T$ exists, and whenever it accepts it must provide a schedule with makespan at most $(1+O(\eps))T$;
our search argument is proved in Section~\ref{sec:optimization}. The first EPTAS for identical machines $P||C_{max}$  is due to Alon, Azar, Woeginger, and Yadid \cite{AAWY98} with double exponential run time in $1/\epsilon$. Other EPTASs for $P||C_{max}$ and also $Q||C_{max} $ are based on integer linear programming (ILP) and mixed integer linear programming (MILP) formulations (in a MILP only some variables are required to be integers) \cite{J10,JKV20} with a constant number of integral variables, support bounds by Eisenbrand and Shmonin \cite{ES06}, ILP and MILP solvers by Lenstra or Kannan \cite{Lenstra83,Kannan87} and structural properties of optimum solutions. In a next step new techniques for solving ILPs with few constraints together with discrepancy arguments were used for $P||C_{max}$ by Jansen and Rohwedder \cite{JR23}. This was extended by Berndt, Deppert, Jansen, and Rohwedder~\cite{BDJR22} to achieve the best previously known 
running time for $P||C_{max}$ of $2^{O(1/\epsilon \log(1/\epsilon) \log \log (1/\epsilon))} + O(n)$. Recently the run time for $Q||C_{max}$ was stepwise reduced by Berndt, Brinkop, Jansen, Mnich, and Stamm \cite{DBLP:conf/isaac/0001BJMS23}  (based on a reduced MILP formulation and better support bounds) and by Jansen, Schumacher, and Solis-Oba \cite{JSSO25} (via a dynamic program based on a divide and conquer approach and linear programming (LP) subproblems) to $2^{O(1/\epsilon \log^2(1/\epsilon)) } + O(n)$. An overview of the progress on the running times of the approximation schemes with $k=1/\eps$ for these two classical scheduling problems can be found in Table~\ref{progress:overview}. For the results of Jansen, Klein and Verschae, see Theorems~11 and~20 of the full version of~\cite{JKV20}. For the result of Jansen and Rohwedder, we give the bound after eliminating the multiplicative factor $\log n$ as in Section~5.3 of the full version of~\cite{JR23}.

\begin{table}[h]
\begin{center}
\small
\begin{tabular}{l|l|l}
Work	& Problem	& Running time \\
\hline 
Hochbaum, Shmoys 1987/1988	& \(P||C_{\max}\), 
\(Q||C_{\max}\)	& \((nk)^{O(k^2)}\) \\

Alon, Azar, Woeginger, and Yadid 1998 & \(P||C_{\max}\) & \(2^{\,2^{\,O(k\log(k))}} + O(n) \) \\

Jansen 2010	&  \(Q||C_{\max}\) &  	
\(2^{O(k^2\log^3 k)}+\operatorname{poly}(n)\)	\\

Jansen, Klein, Verschae 2016/2020 & \(P||C_{\max}\) & \(2^{O(k\log^4 k)}+O(n\log n)\) \\

Jansen, Klein, Verschae 2016/2020  &	 \(Q||C_{\max}\) &	\(2^{O(k\log^4 k)}+\operatorname{poly}(n)\)	\\

Jansen, Rohwedder 2023	& \(P||C_{\max}\) & \(2^{O(k\log^2 k)}+O(n)\)	\\

Berndt, Deppert, Jansen, Rohwedder 2022	&\(P||C_{\max}\)	
& \(2^{O(k\log k\log\log k)}+O(n)\)	\\

Berndt, Brinkop, Jansen, Mnich, Stamm 2023	& \(Q||C_{\max}\) &	
\(2^{O(k\log^3 k\log\log k)}+O(n)\)	\\

Jansen, Schumacher, Solis-Oba 2026 &	\(Q||C_{\max}\)	& \(2^{O(k\log^2 k)}+O(n)\)	\\

This work & \(P||C_{\max}\), \(Q||C_{\max}\) &	\(2^{O(k\log k)}+ O(n) \)
\end{tabular}    
\end{center}  
\caption{Running-time bounds for approximation schemes for $P\|C_{\max}$ and $Q\|C_{\max}$, with $k=1/\eps$, in the computational models and under the input conventions of the respective works.}
\label{progress:overview}
\end{table}

\paragraph{Known and new techniques.}
Building on the rounding and exact merge operations of Berndt, Deppert, Jansen and Rohwedder~\cite[Sections~2.1--2.3 of the full version]{BDJR22}, we replace configurations containing several groups of jobs by operations that combine two groups at a time and assign a single combined group to a machine. The earlier formulation retains configurations with column $\ell_1$-norm $O(\log(1/\eps))$. In contrast to its exact additions, our operations may round the sum upwards. The proof in Section~\ref{sec:grid} bounds the accumulated rounding error and shows that a single combined group suffices for each nonempty machine, with only a small increase in machine capacities. Every column $\alpha$ of the resulting integer constraint matrix satisfies $\|\alpha\|_1\le3$, where the $\ell_1$-norm is the sum of the absolute values of its entries. In particular, every column has at most three nonzero entries. This bound, rather than a bound on the number of nonzero variables in a solution, is central to our approach.

Our partition of selected columns is based on a discrepancy result of Beck and Fiala~\cite{BF81}. Recursive dynamic programs for integer programming based on discrepancy theory were developed by Jansen and Rohwedder~\cite[Section~3.1 of the full version]{JR23}. Their analysis also permits different bounds on the absolute entries in different rows of the matrix (Section~3.5 of the full version), but still enforces all linear equality constraints. For identical machines, we use their dynamic programming algorithm to solve our ILP. For uniformly related machines, we reduce the number of states of the dynamic program by enforcing only a subset of the linear equality constraints. We then construct a feasible schedule from the resulting nonnegative integer vector, even if some of the remaining constraints are violated. The reconstruction uses the graph described above and a bound on the additional processing requirement that can be assigned to each machine. Neither the dual approximation test nor the reconstruction requires an LP, ILP, or MILP solver. For the initial feasible upper bound in the uniform-machine case we invoke the EPTAS of~\cite{DBLP:conf/isaac/0001BJMS23} once with accuracy parameter $1/2$. All subsequent makespan tests use our dynamic program and reconstruction.

In the computational models of the cited works, the identical-machine bound in~\cite{BDJR22} is $2^{O(k\log k\log\log k)}+O(n)$ and the uniform-machine bound in~\cite{JSSO25} is $2^{O(k\log^2 k)}+O(n)$, where $k=1/\eps$. Our results improve both bounds to $2^{O(k\log k)}+O(n)$. The new techniques may also be useful for bin packing with different bin capacities and other packing and scheduling problems in which groups of jobs can be combined with a small increase in their total size.

\paragraph{Comparison with the previous uniform-machine EPTAS.}
Jansen, Schumacher and Solis-Oba~\cite{JSSO25} already use recursive approximate halving of right-hand sides and the relative sizes of jobs and machines to handle small jobs. Their algorithm combines partial solutions of a mixed integer formulation and uses linear programming subproblems to account for small-job work. We instead split a multiset of columns with constant absolute column sum; constraints associated with small rounded sizes may be violated, and these violations are repaired by the graph construction. Thus the novelty is not recursive halving itself, but the ILP formulation and the way in which the number of DP states can be reduced without losing the guarantee for the reconstructed schedule.

\paragraph{Lower bounds.}
The reduction of Chen, Jansen and Zhang~\cite{CJZ18} still excludes running time $2^{O((1/\eps)^{1-\gamma})}+|I|^{O(1)}$ for every fixed $\gamma>0$ under the Satisfiability Hypothesis (SH), equivalently the weak Exponential Time Hypothesis (Weak ETH) in the sense of~\cite[Lemma~2.1 and Theorem~2.4]{SH26}. Here we use the deterministic formulation that, for every fixed $\gamma>0$, 3-SAT with $S$ equal to the sum of its numbers of variables and clauses cannot be solved in time $2^{O(S^{1-\gamma})}$ times a polynomial in the input length. We give the transfer argument in Section~\ref{sec:lowerbound}. This does not exclude an EPTAS with dependence $2^{O(1/\eps)}$, or even $2^{O((1/\eps)/\log(1/\eps))}$.

\paragraph{Conventions.}
All logarithms without a base are binary logarithms. We distinguish a column of a matrix from its individual occurrences: if a variable has value $h$, there are $h$ separately labeled copies of its column. For a multiset $X$ of column occurrences of $A$, $AX$ denotes the sum of its columns and $|X|$ denotes its cardinality, counting repetitions. We call the rows indexed by rounded sizes of jobs or groups of jobs and rounded machine capacities the scheduling rows of the matrix, to distinguish them from the auxiliary row counting column occurrences introduced later.

\section{Preprocessing and the dual approximation test}\label{sec:preprocess}

We first reduce the number of machines and the ratio of the largest to the smallest retained speed. We then describe the two guarantees required of a test for a proposed makespan. Let
\[
 q=\ceil{100/\eps},\qquad \delta=1/q\le1/100.
 \tag{P}\label{eq:parameter}
\]
Since $0<\eps\le1/2$, we have $0<\delta\le\eps/100\le1/200$. The reduction of the machine set increases the optimum by at most a factor of $1+\delta$. 
Retain only the fastest $\min\{m,n\}$ machines before applying Lemma~\ref{lem:prune}. By the argument in the introduction, we can reduce to these machines in $O(n)$ time under the supplied-machine convention. Let $s_{\max}$ denote the maximum speed and $p_{\max}$ the maximum original processing requirement.
The next lemma can be found in a paper by Berndt et al.~\cite{DBLP:conf/isaac/0001BJMS23}.

\begin{lemma}[Removing very slow machines]\label{lem:prune}
Discard every machine with \(s_i<\delta s_{\max}/n\). At least one
machine remains. If \(\OPT_{\ret}\) is the optimum on the retained
machines, then
\[
 \OPT\le\OPT_{\ret}\le(1+\delta)\OPT,
 \qquad
 \frac{s_{\max}}{s_{\min}}\le \frac{n}{\delta},
 \label{eq:speedrange}\tag{1}
\]
where \(s_{\min}\) denotes the minimum speed of a retained machine. The optimum before machine removal is $\OPT$, since the initial restriction to the fastest machines does not change it.
\end{lemma}
\begin{proof}
The idea is to move all jobs assigned to removed machines to one fastest machine. A fastest machine is retained because \(\delta/n<1\).
There are at most $n$ machines before the slow-machine removal, so the sum of discarded speeds is at most \(\delta s_{\max}\).
In a schedule of makespan \(\OPT\), their total assigned work is
therefore at most \(\delta s_{\max}\OPT\).
Move all these jobs to one fastest retained machine. Its additional
processing time is at most \(\delta\OPT\), and every other retained
machine keeps its old load. This proves the upper bound; the lower
bound follows because removing machines cannot improve the optimum.
Every retained speed $s_i$ is at least \(\delta s_{\max}/n\), proving the
ratio bound.
\end{proof}

Let $m_{\mathrm{ret}}$ be the number of retained machines, with $1\le m_{\mathrm{ret}}\le\min\{m,n\}$. For the retained instance, compute and store
$$
P=\sum_j p_j,\qquad S_{\mathrm{tot}}=\sum_i s_i,\qquad
B_0=\max\left\{\frac{p_{\max}}{s_{\max}},\frac{P}{S_{\mathrm{tot}}}\right\}.
$$
The quantity $B_0$ is a lower bound
on the optimum of the retained instance.
Assigning all jobs to a fastest machine
gives the elementary feasible upper
bound $P/s_{\max}$.
For the optimization algorithm, we
instead use the stronger initialization
in Section~\ref{sec:optimization}. It computes a feasible
upper bound $T_{\mathrm{ub}}$ in linear time with
\(
\mathrm{OPT}_{\mathrm{ret}}
\le T_{\mathrm{ub}}<2\mathrm{OPT}_{\mathrm{ret}}.
\)
Together with $B_0$, this yields the
initial binary-search lower bound
\(
T_0=\max\{T_{\mathrm{ub}}/2,B_0\},
\)
satisfying
\(
T_0\le\mathrm{OPT}_{\mathrm{ret}}
\le T_{\mathrm{ub}}\le2T_0
\).

No job is removed by
Lemma~\ref{lem:prune}. The rest of the construction concerns this retained
instance. Relabel its machines from $1$ to $m_{\mathrm{ret}}$, storing their original identifiers. For a proposed makespan \(T>0\), let \(c_i=Ts_i\) be the capacity of retained machine $i$; a schedule has makespan at most $T$ exactly when the total processing requirement on every retained machine is at most its capacity.
First reject unless
\[
 p_{\max}\le Ts_{\max},
 \qquad
 P:=\sum_jp_j\le T\sum_{i=1}^{m_{\mathrm{ret}}}s_i.
 \label{eq:prechecks}\tag{2}
\]
Both conditions are necessary for feasibility at \(T\).

\begin{definition}
A dual approximation test for a proposed makespan $T$ with factor \(1+22\delta\) is a procedure satisfying the following two properties on the retained instance:
\begin{enumerate}[label=(\roman*)]
\item if a schedule of makespan at most \(T\) exists, the test accepts;
\item whenever the test accepts, it produces a schedule of makespan
at most \((1+22\delta)T\).
\end{enumerate}
Acceptance below the optimum is allowed. 
\end{definition}

We construct this dual test in Sections~\ref{sec:grid}--\ref{sec:tiny}.

\section{The grid and a binary-merge representation}\label{sec:grid}

Fix a proposed makespan $T>0$ satisfying the necessary conditions~\eqref{eq:prechecks}. We describe how to round the processing requirements and machine capacities and represent assignments by an integer linear program.
Set \(a=\delta Ts_{\min}\), and temporarily set aside the
\emph{tiny jobs}, namely those with \(p_j\le a\).
Let \(n_L\) be the number of non-tiny jobs. The tiny jobs will be inserted after reconstructing the assignment of the non-tiny jobs.
We adapt the rounding of job sizes introduced for identical machines in~\cite[Section~2.1 and Lemma~3 of the full version]{BDJR22}, using upward rather than downward rounding.
For \(\ell\in\NN\) and \(r\in\{0,\ldots,q-1\}\), define
\[
 g_{\ell,r}=a2^\ell(1+r\delta).
\]
Let $\mathcal G=\{g_{\ell,r}:\ell\in\NN,\ 0\le r\le q-1,\ r\in\mathbb Z\}$ be the set of allowable rounded sizes, called the \emph{grid}. For each integer $\ell\ge0$, the interval $[a2^\ell,a2^{\ell+1})$ is called a dyadic interval; it contains exactly the $q$ grid points $g_{\ell,0},\ldots,g_{\ell,q-1}$.
For \(v\ge a\), let \(R(v)\) be the least point of this infinite grid
that is at least \(v\). The following properties are the upward-rounding analogue of the rounding bound and the exact addition identity in~\cite[Lemma~3 of the full version]{BDJR22}. We include the short proof for our choice of grid:

\begin{lemma}[Grid properties]\label{lem:grid}
For every \(v\ge a\),
\[
 v\le R(v)\le(1+\delta)v.
 \label{eq:round}\tag{3}
\]
For $r,r'\in\{0,\ldots,q-1\}$ of equal parity and $\ell\in\NN$, we have
\[
 g_{\ell,r}+g_{\ell,r'}
   =g_{\ell+1,(r+r')/2}.
 \label{eq:parity}\tag{4}
\]
\end{lemma}
\begin{proof}
We bound the ratio between consecutive allowable rounded sizes to control the rounding error, and then prove the exact addition identity. Within a dyadic interval $[a2^\ell,a2^{\ell+1})$, the ratio of consecutive grid points is
\[
 \frac{1+(r+1)\delta}{1+r\delta}
 =1+\frac{\delta}{1+r\delta}\le1+\delta.
\]
At the boundary to the next interval it is
\(2/(2-\delta)\le1+\delta\), since \(\delta\le1\).
These inequalities prove~\eqref{eq:round}.
The identity~\eqref{eq:parity} follows by addition.
Its new index is an integer between \(0\) and \(q-1\).
\end{proof}

Round every non-tiny job up to \(R(p_j)\), and give machine \(i\) the
rounded capacity
\[
 C_i=R((1+18\delta)c_i) \ge (1+18\delta)c_i.
\]
Since \((1+\delta)(1+18\delta)\le1+20\delta\),
\[
 (1+18\delta)c_i\le C_i\le(1+20\delta)c_i.
 \label{eq:capacity}\tag{5}
\]
Let \(U=\max_i C_i\), and let \(G\) consist of all grid points from \(a\)
through \(U\), inclusive. Write \(g=|G|\).
Every rounded non-tiny job size belongs to $G$: by the definition of a non-tiny job, $R(p_j)\ge p_j>a$. By the first necessary condition in~\eqref{eq:prechecks}, $p_j\le Ts_{\max}$, so the monotonicity of $R$ gives
\[
 R(p_j)\le R((1+18\delta)Ts_{\max})=U.
\]
The rounded machine capacities also belong to $G$.

\paragraph{Rows of the constraint matrix $A$.}
An \emph{object} consists of a group of original jobs together with an associated rounded size that is an upper bound on the sum of their processing requirements. In particular, an original non-tiny job $j$ is an object containing just that job and having rounded size $R(p_j)$. Objects obtained by combining groups of jobs also have rounded sizes. We call a possible rounded size $v\in G$ an object type; several objects may have the same type.

Let $\mathcal C=\{C_i:1\le i\le m_{\mathrm{ret}}\}\subseteq G$ be the set of distinct rounded machine capacities. For $C\in\mathcal C$, the machines with rounded capacity $C_i=C$ form a \emph{capacity class}, and $m_C$ denotes the number of machines in that class.

The constraint matrix $A$ has two types of rows: one for each possible rounded size $v\in G$ of a job or a group of jobs, and one for each distinct rounded machine capacity $C\in\mathcal C$. We distinguish these rows by the labels $\mathrm J$ (job or group of jobs) and $\mathrm M$ (machine). Define the two row index sets and their disjoint union by
\[
 \mathcal P_{\mathrm J}=\{(\mathrm J,v):v\in G\},\qquad
 \mathcal P_{\mathrm M}=\{(\mathrm M,C):C\in\mathcal C\},\qquad
 \mathcal P=\mathcal P_{\mathrm J}\mathbin{\dot\cup}\mathcal P_{\mathrm M}.
\]
Thus a rounded size $v$ and a machine capacity $C$ give different rows even if $v=C$. For each row $\rho\in\mathcal P$, its weight $w_\rho$ is the associated rounded size or capacity:
\[
 w_{(\mathrm J,v)}=v,\qquad w_{(\mathrm M,C)}=C.
\]
Let $e_v^{\mathrm J}$ and $e_C^{\mathrm M}$ denote the unit vectors in $\mathbb Z^{\mathcal P}$ corresponding to rows $(\mathrm J,v)$ and $(\mathrm M,C)$, respectively. A unit vector has entry one in the indicated row and zero in all other rows.

Define the right-hand side $b=(b_\rho)_{\rho\in\mathcal P}$ by
\[
 b_{(\mathrm J,v)}=\bigl|\{j:p_j>a,\ R(p_j)=v\}\bigr|,
 \qquad b_{(\mathrm M,C)}=m_C.
\]
A row $(\mathrm J,v)$ is included even if no original job has rounded size $v$, in which case $b_{(\mathrm J,v)}=0$: an object of this size may be produced by combining other objects. In later sections we abbreviate the unit vectors by $e_v$ and $e_C$, and the corresponding coordinates by subscripts $v$ and $C$, whenever the type of row is specified by the context. In particular, $e_v$ refers to a job-size row, whereas $e_C$ refers to a machine-capacity row in an assignment or empty-machine column. These abbreviations never identify two distinct rows of $A$.

\begin{lemma}[Size and density]\label{lem:density}
The grid satisfies
\[
 U/a\le(1+20\delta)n q^2,\qquad
 g=O(q\log(n q)).
 \label{eq:gridcount}\tag{6}
\]
At every grid point there is one object row and at most one machine-capacity row. Consequently, for every \(z>0\),
\[
\sum_{\rho\in\mathcal P:\,w_\rho<z}w_\rho\le8qz.
\label{eq:density}\tag{7}
\]
For $c>0$ and $0<\eta<1$, call $[\eta c,c]$ a band of row weights, namely the interval defining the rows $\rho$ with $\eta c\le w_\rho\le c$. Such a band contains at most
\[
 2q\bigl(\ceil{\log_2(1/\eta)}+2\bigr)
 \label{eq:banddimension}\tag{8}
\]
rows of $A$ (of either type).
\end{lemma}
\begin{proof}
We count the dyadic intervals containing rounded sizes and bound the sum of the weights of the rows in those intervals. The smallest grid point is $a = \delta T s_{min}$ and the largest capacity $U=\max_i \, C_i \le (1+20\delta )T s_{max}$.
By~\eqref{eq:capacity} and Lemma~\ref{lem:prune},
\[
 \frac{U}{a}\le
 (1+20\delta)\frac{T s_{\max}}{\delta T s_{\min}}
 \le(1+20\delta)n q^2.
\]
There are $q$ grid points in every half-open dyadic interval.
Consequently,
\[
g\le q\bigl(\lfloor\log_2(U/a)\rfloor+1\bigr)
  =O(q\log(nq)).
\]

If \(z<a\), the sum in~\eqref{eq:density} is zero.
Otherwise let \(J=\floor{\log_2(z/a)}\).
Then $a 2^J \le z < a 2^{J+1}$. Therefore, every weight less than $z$ belongs to an interval with index $\ell \in \{0,\ldots,J\}$.
Each dyadic interval with index \(\ell\) contains at most \(2q\)
rows of $A$, each of weight less than \(a2^{\ell+1}\). Including even the
grid points of the last interval that exceed \(z\) only increases the sum:
\[
 \sum_{\rho:\,w_\rho<z}w_\rho
 \le4qa\sum_{\ell=0}^{J}2^\ell 
 = 4qa(2^{J+1}-1)
 <8qa2^J\le8qz.
\]
The last step uses $a 2^J \le z$.
Finally, the interval $[\eta c,c]$ has an upper-to-lower endpoint ratio of $1/\eta$ and intersects at most $\ceil{\log_2(1/\eta)}+2$ dyadic intervals: apart from the two intervals containing its endpoints, each complete interval increases the size by a factor of two. Each interval contributes at most $q$ job-size rows and at most $q$ machine-capacity rows.
\end{proof}

\paragraph{Binary merge trees and the columns of $A$.}
A merge tree is a rooted binary tree whose leaves represent distinct rounded jobs. The size of a leaf is the rounded size of its job. At an internal node with children of sizes $u$ and $v$, the size of the node is $w=R(u+v)$; the node represents the union of the two groups of jobs. Thus the size of every node is an upper bound on the total original processing requirement of its leaves. A tree assigned to machine $i$ must have root size at most $C_i$; the root size need not equal $C_i$. A machine with no jobs is represented separately. During reconstruction we will also allow dummy leaves with a prescribed size but zero original work.

The matrix $A$ describes how groups of jobs are combined and assigned to machines. Our construction extends the exact merges of Berndt et al.~\cite{BDJR22} by allowing upward rounding of the sum, and replaces configurations containing several objects by elementary operations. A nonnegative integer variable for each column counts the number of uses of the corresponding operation.
Define the matrix \(A\) by the following columns:
\begin{enumerate}[label=(\roman*)]
\item for \(u,v\in G\) with \(w=R(u+v)\in G\), a merge column \(e_u^{\mathrm J}+e_v^{\mathrm J}-e_w^{\mathrm J}\). It consumes two objects of sizes $u,v$ and produces one object of size $w$;
\item for \(v\in G\) and \(C\in\mathcal C\) with $v\le C$, a machine-assignment column (also called a root-assignment column) \(e_v^{\mathrm J}+e_C^{\mathrm M}\). It consumes one object of size $v$ and uses one machine of capacity $C$;
\item for each \(C\in\mathcal C\), an empty-machine column \(e_C^{\mathrm M}\). It counts a machine of class $C$ to which no object is initially assigned.

\end{enumerate}
If $u=v$ in step $(i)$ then the merge column is
\(2e_u^{\mathrm J}-e_w^{\mathrm J}\). If a group has rounded size equal to the machine capacity, its assignment column is $e_C^{\mathrm J}+e_C^{\mathrm M}$, with two distinct nonzero entries, not a single entry equal to two.
For a column $\alpha\in\mathbb Z^{\mathcal P}$, its support is $\operatorname{supp}(\alpha)=\{\rho\in\mathcal P:\alpha_\rho\ne0\}$ and its column sparsity is $|\operatorname{supp}(\alpha)|$. Its $\ell_1$-norm and $\ell_\infty$-norm are, respectively,
\[
 \|\alpha\|_1=\sum_{\rho\in\mathcal P}|\alpha_\rho|,
 \qquad \|\alpha\|_\infty=\max_{\rho\in\mathcal P}|\alpha_\rho|.
\]
Since the entries of $\alpha$ are integers, each nonzero entry contributes at least one to its $\ell_1$-norm, and hence $|\operatorname{supp}(\alpha)|\le\|\alpha\|_1$. For our matrix every column has $\ell_1$-norm at most 3 and $\ell_\infty$-norm at most 2. Thus each column has at most three nonzero entries; this is a bound on the column support, not on the support of an integer solution. The matrix $A$ has at most $2g$ rows, since there are $g$ possible rounded sizes of jobs or groups of jobs and at most $g$ distinct rounded machine capacities. There are at most $g^2$ merge columns in $A$, one for each admissible pair of sizes $u,v\in G$. There are at most $g^2$ machine-assignment columns in $A$, since each is specified by a pair $v\in G$, $C\in\mathcal C$ with $v\le C$. Finally, there is one empty-machine column for each distinct rounded machine capacity, giving at most $g$ such columns. Hence the number $M$ of columns of $A$ satisfies
\[
 M\le 2g^2+g=O(g^2).
\]
Enumerate the columns as $\alpha_1,\ldots,\alpha_M$. The variable $x_\nu$ denotes the multiplicity of column $\alpha_\nu$ in the integer solution, for $1\le \nu\le M$. Thus $Ax=\sum_{\nu=1}^M x_\nu\alpha_\nu$. All these columns are explicitly enumerated.
For a nonzero column $\alpha$ of $A$, define its \emph{scale} by
\[
 \scal(\alpha)=\max_{\rho:\,\alpha_\rho\ne0} w_\rho.
\]
This is the maximum weight associated with a row containing a nonzero entry of $\alpha$, not the maximum coefficient of $\alpha$. It equals the output size $w$ for a merge and the capacity $C$ for a machine-assignment or empty-machine column.

A vector $x\in\mathbb Z_{\ge0}^{M}$ satisfying $Ax=b$ is called an exact certificate, that is, a nonnegative integer solution of the ILP feasibility problem. The following lemma establishes that every feasible assignment can be represented by merge columns and machine-assignment columns. For this purpose we show that the non-tiny jobs on one machine can be combined into a single object whose rounded size fits the enlarged capacity $C_i$.

\begin{lemma}[Merge tree for the jobs on one machine]\label{lem:bin}
A nonempty collection of non-tiny jobs of original total size at most
\(c_i\) can be represented
by a merge tree whose root has rounded size at most $C_i$ and whose internal nodes correspond to merge columns in $A$.
\end{lemma}
\begin{proof}
First perform as many exact merges as possible, introducing no error. This leaves at most two objects per dyadic interval. Then combine these remaining objects from small to large, showing that the total additional rounding error is at most $16\delta$ times their total rounded size. For the existence proof we use the infinite grid $\mathcal G$; at the end we show that every size used is in the finite set $G$, so all the corresponding columns belong to $A$.

1. Round the individual jobs.
Let $J_i$ be the given nonempty set of non-tiny jobs on machine $i$, with $\sum_{j\in J_i}p_j\le c_i$. Denote their total rounded size by $W$. By Lemma~\ref{lem:grid},
\[
 W=\sum_{j\in J_i}R(p_j)\le(1+\delta)\sum_{j\in J_i}p_j\le(1+\delta)c_i.
\]

2. Perform exact merges until at most two objects remain per interval.
Equation~\eqref{eq:parity} gives
\(
g_{\ell,r}+g_{\ell,r'}
=g_{\ell+1,(r+r')/2}
\) whenever \(r,r'\) have the same parity.
Repeatedly merge such pairs. Each merge reduces the number of objects by one and preserves their total size. At termination, every interval contains at most two objects: if there were three, two of their indices would have the same parity, allowing another merge. More precisely, there is at most one remaining object of each parity in each dyadic interval (counting multiplicities). We call the objects left after these exact merges the remaining objects.
Thus the remaining objects still have total size \(W\), but now there are at most two in each dyadic interval.

3. Combine the remaining objects from small to large.
Let $b_\ell=a2^\ell$ for $\ell\ge0$. Process the remaining objects in nondecreasing order of their rounded sizes, using any fixed order for equal sizes. Maintain a single group of jobs consisting of the union of all objects processed so far, represented by the merge tree constructed so far. Its associated rounded size is obtained by successive upward roundings, not by rounding the total original processing requirement just once. The first object becomes this group without an additional rounding. If the current group has rounded size $z$ and the next object has rounded size $r$, combine them into one group of rounded size $R(z+r)$.

For each $\ell\ge0$, let $A_\ell$ be the rounded size of the group obtained after processing all remaining objects with rounded size strictly less than $b_\ell$, and before processing any remaining object of size at least $b_\ell$. If no object has been processed, set $A_\ell=0$; this value denotes an empty group, not a grid point. Thus $A_{\ell+1}$ is the size after also processing all remaining objects in $[b_\ell,2b_\ell)$. For example, if the two remaining sizes in this interval are $r_1\le r_2$ and $A_\ell>0$, then $A_{\ell+1}=R(R(A_\ell+r_1)+r_2)$. If $A_\ell=0$, then $A_{\ell+1}=R(r_1+r_2)$. For one remaining object, use a single rounded addition if the group is nonempty, and its own size otherwise; with no remaining objects, $A_{\ell+1}=A_\ell$. These are values in an existence proof for a merge tree of the jobs on one machine; the dynamic program does not know this group of jobs in advance.

We prove that $A_\ell\le8b_\ell$. The purpose of this bound is to keep the size of the group constructed so far comparable to the sizes of the next objects, thereby controlling the rounding error.
Our induction claim is
\[A_\ell\le8b_\ell\qquad\text{for all }\ell\ge0.
\]

Base case \(\ell=0\).
Before processing the first interval, the group is empty. Hence
\(
A_0=0\le8a=8b_0.
\)

Induction step.
Assume $A_\ell\le8b$ for $b=b_\ell$. At most two remaining objects of the current interval have total size less than $4b$. At most two upward roundings are performed (initializing an empty group is exact). Consequently
\[
 A_{\ell+1}\le (1+\delta)^2(8b+4b)\le16b,
\]
where the last inequality holds for $\delta\le1/100$. This also bounds the rounded size of the group immediately after each insertion.

Therefore,
\(
A_{\ell+1}\le16b=8b_{\ell+1},
\) which completes the induction.



4. Bound the total rounding error.
Consider an insertion of a remaining object of size \(r\in[b,2b)\) into a nonempty group, and let \(z\) be the rounded size of that group immediately before the insertion. The estimates in Step 3 show that the rounded size immediately after the insertion satisfies
\(R(z+r)\le16b\).
Since rounding is upward,
\(z+r\le R(z+r)\le16b \).
Consequently, the rounding error of this insertion is bounded by
\( 0\le R(z+r)-(z+r) \le\delta(z+r) \le16\delta b
   \le16\delta r\),
where the first upper bound follows from Lemma \ref{lem:grid} and the last inequality uses \(r\ge b\). If the group is empty, the inserted object initializes it without rounding and incurs zero error.
Every remaining object is inserted exactly once, and their total size is \(W\). Summing the insertion errors therefore gives
total additional rounding error $\le16\delta W$.
Consequently, the final root size is at most
\(
W+16\delta W=(1+16\delta)W.
\)

5. Show that the root fits and all merges are available in \(A\).
Combining the bounds,
\(
\text{root size}
\le(1+16\delta)(1+\delta)c_i
\le(1+18\delta)c_i
\le C_i.
\)
Finally, every parent is larger than either child. Thus every intermediate object is bounded by the final root, hence by \(C_i\le U\). All these objects are grid points at least \(a\), so they belong to \(G\), and all required merge columns really occur in \(A\).
The lemma therefore provides the merge tree needed to represent that machine’s jobs; a root column then assigns its final object to the machine.
\end{proof}

\begin{example}[A feasible trial and an exact
merge certificate]\label{ex:exact-merge}
Consider six jobs with processing requirements
\[
31.99,\quad 47.99,\quad 95.99,\quad
63.99,\quad 79.99,\quad 191.99
\]
and three uniformly related machines of speeds
\[
s_1=200,\qquad s_2=400,\qquad s_3=600.
\]
Let $\varepsilon=1/2$, so that $q=200$
and $\delta=1/200$, and consider the
trial makespan $T=1$.

All three machines are retained by
Lemma~\ref{lem:prune}. We have $s_{\min}=200$
and hence
\[
a=\delta Ts_{\min}=1.
\]
The resulting grid is
\[
g_{\ell,r}
 =2^\ell\left(1+\frac r{200}\right),
\qquad 0\le r<200.
\]
The six jobs round upward to
\[
32,\quad48,\quad96,\quad64,\quad80,\quad192.
\]

A feasible assignment places the first
three jobs on machine~1 and the remaining
three jobs on machine~2, leaving machine~3
empty. Its makespan is
\[
\max\left\{
\frac{175.97}{200},
\frac{335.97}{400}
\right\}
=0.87985<1.
\]

Figure~\ref{fig:example1-schedule}
illustrates this assignment. The widths
of the job rectangles are proportional to
their processing times $p_j/s_i$, rather
than to their processing requirements
$p_j$. Machine~1 determines the makespan,
while machine~3 remains idle.

\begin{figure}[htbp]
\centering
\begin{tikzpicture}[
    x=11cm,
    y=0.85cm,
    font=\small
]
\def\a{0.15995}
\def\b{0.23995}
\def\c{0.47995}
\def\d{0.159975}
\def\e{0.199975}
\def\f{0.479975}

\node[anchor=east] at (-0.015,2.5)
    {$M_1\ (s_1=200)$};
\node[anchor=east] at (-0.015,1.5)
    {$M_2\ (s_2=400)$};
\node[anchor=east] at (-0.015,0.5)
    {$M_3\ (s_3=600)$};

\foreach \y in {0,1,2}{
    \draw[gray!50] (0,\y)
       rectangle (1,\y+0.75);
}

\filldraw[fill=blue!15,draw=black]
    (0,2) rectangle (\a,2.75);
\node at ({\a/2},2.375) {$j_1$};

\filldraw[fill=blue!35,draw=black]
    (\a,2) rectangle ({\a+\b},2.75);
\node at ({\a+\b/2},2.375) {$j_2$};

\filldraw[fill=blue!55,draw=black]
    ({\a+\b},2)
    rectangle ({\a+\b+\c},2.75);
\node at ({\a+\b+\c/2},2.375) {$j_3$};

\filldraw[fill=orange!20,draw=black]
    (0,1) rectangle (\d,1.75);
\node at ({\d/2},1.375) {$j_4$};

\filldraw[fill=orange!40,draw=black]
    (\d,1) rectangle ({\d+\e},1.75);
\node at ({\d+\e/2},1.375) {$j_5$};

\filldraw[fill=orange!65,draw=black]
    ({\d+\e},1)
    rectangle ({\d+\e+\f},1.75);
\node at ({\d+\e+\f/2},1.375) {$j_6$};

\node[gray] at (0.5,0.375)
    {idle};

\draw[red!75!black,dashed,thick]
   ({\a+\b+\c},0)
   -- ({\a+\b+\c},3.05);

\node[anchor=south,red!75!black]
    at ({\a+\b+\c},3.05)
    {$C_{\max}=0.87985$};

\draw[->,thick] (0,-0.25) -- (1.04,-0.25)
    node[right] {time};

\foreach \t in {0,0.2,0.4,0.6,0.8,1.0}{
    \draw[gray!45,dotted]
        (\t,0) -- (\t,2.75);
    \draw (\t,-0.31) -- (\t,-0.19);
    \node[below,font=\scriptsize]
        at (\t,-0.31) {\t};
}
\end{tikzpicture}

\caption{A feasible schedule for the six jobs
of Example~\ref{ex:exact-merge} on three uniformly related
machines. The horizontal lengths of the
rectangles equal the processing times
$p_j/s_i$. The third machine remains idle.
The makespan is $0.87985<T=1$.}
\label{fig:example1-schedule}
\end{figure}
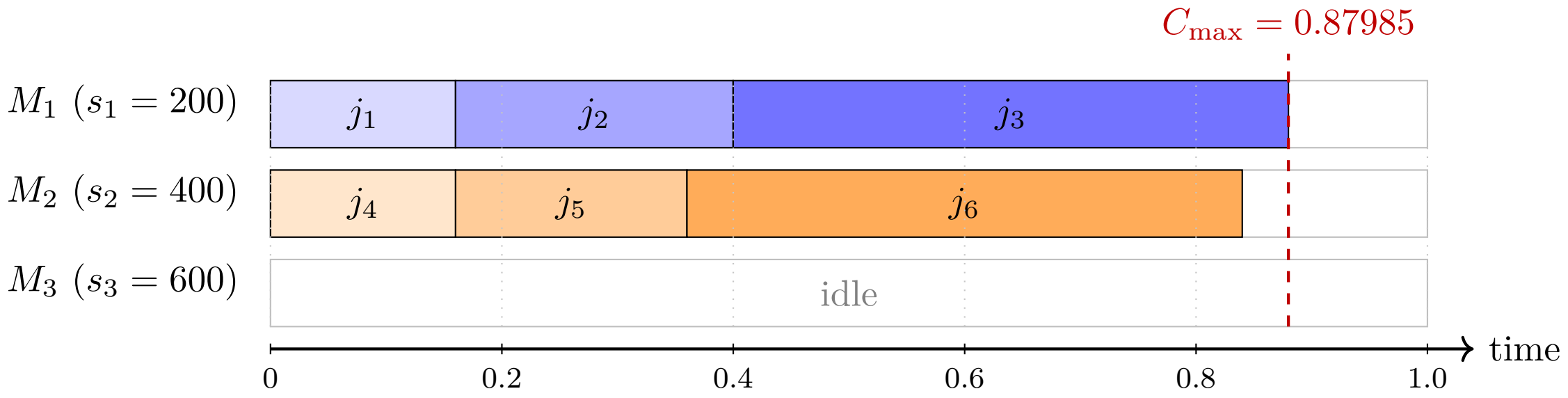

\paragraph{An exact merge certificate.}
The feasible schedule also admits an exact
representation by the merge operations
introduced above.

On machine~1, the rounded job sizes
$32$, $48$, and $96$ can be combined by
\[
R(32+48)=80,\qquad
R(80+96)=176\le C_1=218.24.
\]
On machine~2, the rounded job sizes
$64$, $80$, and $192$ can be combined by
\[
R(64+80)=144,\qquad
R(144+192)=336.64\le C_2=436.48.
\]
Machine~3 is represented by an
empty-machine operation of capacity
$C_3=655.36$.

The four merge columns, the two machine-assignment columns, and the empty-machine column are, respectively,
\[
\begin{aligned}
 &e_{32}^{\mathrm J}+e_{48}^{\mathrm J}-e_{80}^{\mathrm J},\quad
 e_{80}^{\mathrm J}+e_{96}^{\mathrm J}-e_{176}^{\mathrm J},\\
 &e_{64}^{\mathrm J}+e_{80}^{\mathrm J}-e_{144}^{\mathrm J},\quad
 e_{144}^{\mathrm J}+e_{192}^{\mathrm J}-e_{336.64}^{\mathrm J},\\
 &e_{176}^{\mathrm J}+e_{C_1}^{\mathrm M},\quad
 e_{336.64}^{\mathrm J}+e_{C_2}^{\mathrm M},\quad e_{C_3}^{\mathrm M}.
\end{aligned}
\]
Their sum is
\[
 b=e_{32}^{\mathrm J}+e_{48}^{\mathrm J}+e_{96}^{\mathrm J}
 +e_{64}^{\mathrm J}+e_{80}^{\mathrm J}+e_{192}^{\mathrm J}
 +e_{C_1}^{\mathrm M}+e_{C_2}^{\mathrm M}+e_{C_3}^{\mathrm M}.
\]
In particular, the row for rounded size $80$ has right-hand side one: one object of this size is produced on machine~1, two objects of this size are consumed (one on each of machines~1 and~2), and the difference is one. Selecting the seven columns above, once each, yields a nonnegative integer solution of $Ax=b$.
\end{example}

The next statement connects a feasible schedule to the matrix equation \(Ax=b\). The corollary also bounds the total number of selected column occurrences (counting multiplicities) and identifies the largest scale among them; both facts will be used in the dynamic program.

\begin{corollary}[Exact certificate and its cardinality]\label{cor:exact}
If there is a schedule of makespan at most $T$ on the retained machines, then the ILP $Ax=b$, $x\in\NN^M$, has a feasible solution. Conversely, from any such integer solution we can construct an assignment of all original non-tiny jobs with total processing requirement at most $C_i$ on every retained machine $i$. Hence their makespan is at most \((1+20\delta)T\).
Every such exact solution has at most
\[
 B=n_L+m_{\mathrm{ret}} \le 2n
 \label{eq:B}\tag{9}
\]
operation occurrences where $n_L$ is the number of non-tiny jobs and $m_{\mathrm{ret}}$ is the number of retained machines. The maximum column 
scale is \(U\).
\end{corollary}
\begin{proof}
The first statement gives the algorithm an exact certificate for every feasible \(T\). The second gives the reconstruction argument.
The other two statements bound the number of selected column occurrences and identify its largest scale for the dynamic program.

For existence, start with a schedule of makespan at most \(T\). On each machine having at least one non-tiny job, 
Lemma~\ref{lem:bin} combines its non-tiny jobs into a merge tree whose root has size at most that machine’s capacity \(C_i\). Select one column for each merge and one root column to assign the tree to the machine. Select an empty-machine column for each machine with no non-tiny jobs. For a fixed rounded size $v$, each object produced by a merge contributes $-1$ to its row, and its later use in a merge or machine assignment contributes $+1$. Every produced object is used exactly once. Original rounded jobs have no production column but are each used once. Thus the sum of the selected columns in row $(\mathrm J,v)$ equals precisely the number $b_{(\mathrm J,v)}$ of original jobs of that rounded size. Each machine contributes exactly one assignment or empty-machine column, so the sum in row $(\mathrm M,C)$ is $m_C$. Hence $Ax=b$.

Conversely, suppose \(Ax=b\) for some \(x\in\mathbb Z_{\ge0}^{M}\). Expand \(x\) into separately labeled column occurrences and construct a graph as follows. A slot is a labeled place at a node of the graph, associated with a rounded size: an output slot supplies one object of that size and an input slot requires one. Two slots of the same size can be matched, creating a directed edge from the supplier to the consumer. Repeated inputs of the same size remain distinct slots. This is a combinatorial matching of lists, not an optimization problem over matchings. Each original non-tiny job \(j\) becomes a node with one output slot of type \(R(p_j)\). Each merge occurrence \(e_u^{\mathrm J}+e_v^{\mathrm J}-e_w^{\mathrm J}\) becomes a node with two input slots, of types \(u,v\), and one output slot of type \(w=R(u+v)\). Each root occurrence \(e_v^{\mathrm J}+e_C^{\mathrm M}\) becomes a node with one input slot of type \(v\), labeled with machine capacity \(C\); an empty-machine occurrence \(e_C^{\mathrm M}\) becomes a capacity-\(C\) node without slots. For every rounded size $v\in G$, let $S_v$ denote the number of output slots of size $v$, including original jobs and merge outputs, and let $D_v$ denote the number of input slots of size $v$. Of the $S_v$ output slots, $b_{(\mathrm J,v)}$ come from original jobs. The remaining outputs are produced by merges, contributing $-1$ each to the row $(\mathrm J,v)$. Each input contributes $+1$. The corresponding linear equality therefore gives
\[
 b_{(\mathrm J,v)}=(Ax)_{(\mathrm J,v)}
 =D_v-(S_v-b_{(\mathrm J,v)}),
 \qquad\text{hence}\qquad S_v=D_v.
\]
Thus we can match the output slots bijectively to the input slots of the same type. For each match, draw an arc \((u,v)\) from the node producing the output to the node containing the matched input. Every job or merge node has exactly one outgoing arc, whereas root and empty-machine nodes have none. Directed cycles are impossible because object weights strictly increase through every merge. Consequently, the graph is a forest of directed trees whose arcs point toward root or empty-machine nodes. The machine-row equation for class \(C\) states that there are exactly as many such capacity-\(C\) roots as actual machines in that class, so match them bijectively to those machines. Assign each original job to the machine associated with its tree’s root. Each job belongs to exactly one tree. Moreover, its original processing requirement is at most its rounded leaf weight, each merge satisfies \(u+v\le R(u+v)\), and each root input satisfies \(v\le C\). Induction up each tree therefore shows that the original total work assigned to machine \(i\) is at most \(C_i\). Hence the non-tiny jobs have a schedule with makespan
\(
\max_i\frac{C_i}{s_i}\le(1+20\delta)T
\).

To bound the number of selected columns, consider any $x\in\mathbb Z_{\ge0}^M$ satisfying $Ax=b$. Count columns with their multiplicities, and let \(h,r,e\) be the numbers of merge, root, and empty-machine occurrences. Summing all object-row equations gives
\(h+r=n_L \). Indeed, a merge column \(e_u^{\mathrm J}+e_v^{\mathrm J}-e_w^{\mathrm J}\) contributes \(1+1-1=1\) to this sum, a root column contributes \(1\), and an empty-machine column contributes \(0\). The right-hand sides sum to the number \(n_L\) of non-tiny jobs.

Summing all machine-row equations gives
\(r+e=m_{\mathrm{ret}}\), because each root or empty-machine column contributes \(1\), and the right-hand sides count all \(m_{\mathrm{ret}}\) retained machines. Therefore the total number of operation occurrences is
$$ |x|_1=h+r+e =(h+r)+(r+e)-r =n_L+m_{\mathrm{ret}}-r
\le n_L+m_{\mathrm{ret}}=B \le 2n,
$$
using $n_L + m_{\mathrm{ret}} \le 2n$. This is why the bound applies to every exact solution, not only the one constructed from a schedule.
Finally, \(U=\max_i C_i\) is the capacity of at least one retained machine, so its machine row has a positive right-hand side. To satisfy that row, \(x\) must use a root or empty-machine column for capacity \(U\). Such a column has scale \(U\). No column has scale greater than \(U\), since all rows containing a nonzero entry have weights in $G$, which ends at $U$. Thus the maximum scale among used columns is exactly \(U\).
\end{proof}

\subsection{The EPTAS for identical machines}\label{sec:identical}
We first prove the claimed running time for $P\|C_{\max}$ by using the ILP feasibility problem just constructed. This case does not require the new dynamic program or the repair of violated equations.

\paragraph{Dual test.}
For identical machines put $s_i=1$ for each $i$. No retained machine is removed by the speed threshold in Lemma~\ref{lem:prune}. For a trial satisfying~\eqref{eq:prechecks}, we have $a=\delta T$ and there is only one rounded machine capacity $C=R((1+18\delta)T)$. The grid has $g=O(q\log q)$ points because $C/a\le (1+20\delta)q$. Hence the matrix $A$ has $d=g+1=O(q\log q)$ rows and $M=O(g^2)$ columns, each of $\ell_1$-norm at most 3. Corollary~\ref{cor:exact} shows that feasibility at $T$ implies the existence of a nonnegative integer solution, and that every such solution uses at most $B=n_L+m_{\mathrm{ret}}\le2n$ columns with multiplicity.

We use the discrepancy-based dynamic program of Jansen and Rohwedder~\cite[Section~3.1 of the full version]{JR23}. For a matrix $D$ with columns $d_1,\ldots,d_h$, its hereditary discrepancy in their $0/1$ convention is
\[
 \max_{J\subseteq\{1,\ldots,h\}}\ \min_{J'\subseteq J}
 \left\|\sum_{k\in J'}d_k-\tfrac12\sum_{k\in J}d_k\right\|_\infty.
\]
In other words, it bounds the error in approximating half the sum of any subset of columns by the sum of a subcollection. By the Beck--Fiala integer-making theorem~\cite{BF81,JR23}, the hereditary discrepancy of $A$ is at most 3. We apply the dynamic program of~\cite{JR23} with $B$ as an upper bound on the number of column occurrences in a feasible solution and with objective function $-\sum_{\nu=1}^M x_\nu$ (thus choosing a solution with the fewest occurrences), to test feasibility of $Ax=b$, $x\in\NN^M$, in $2^{O(d)}\log(B+2)+\operatorname{poly}(M,d)$ arithmetic operations: at each of $O(\log(B+2))$ recursion levels it enumerates integer right-hand-side vectors within a constant $\ell_\infty$-distance of the prescribed halved right-hand side, and combines pairs of table entries. For clarity, the recursion in the cited algorithm uses $\ell=\lceil\log_{6/5}B\rceil$, and at level $i$ it uses integer target vectors within $\ell_\infty$-distance $4H_0$ of $2^{i-\ell}b$, where $H_0=3$ bounds the hereditary discrepancy. The base entries represent the empty multiset or one column; the other entries combine two entries at level $i-1$ with the required total sum. Retain the pair with the smallest total number of occurrences, and require this number to be at most $(6/5)^i$. Lemma~4 of the full version of~\cite{JR23} guarantees that any feasible multiset of more than one occurrence can be divided into two parts, each with at most five sixths of its occurrences and with discrepancy at most $2H_0$. The child targets are admissible, since their deviation from $2^{i-1-\ell}b$ is at most $2H_0+4H_0/2=4H_0$. An empty multiset or a single occurrence can be divided into itself and an empty multiset, also satisfying the child bounds when $i>0$. Thus if a solution at level $i$ exists, the corresponding child entries can represent multisets with no more occurrences than these two parts, and their sum satisfies the bound at level $i$. The root at level $\ell$ represents an exact integer solution whenever it exists with at most $B$ occurrences. Conversely, an accepted root represents an exact solution, which by Corollary~\ref{cor:exact} has at most $B$ occurrences regardless of the slightly larger bound $(6/5)^\ell$. This specifies the choice of partial solutions and the size test explicitly. There are $2^{O(d)}$ entries and pairs to check per level, as $H_0$ is constant. This is the exact discrepancy DP, with no omission of constraints.

If the test succeeds, reconstruct the non-tiny jobs by the input/output slot matching from Corollary~\ref{cor:exact}; their makespan is at most $(1+20\delta)T$. The remaining jobs have size at most $\delta T$. Since $P\le m_{\mathrm{ret}}T$, while one of these jobs remains there is a machine with current work at most $T$. Insert jobs on such a machine until its work exceeds $T$, and then proceed to the next eligible machine. This preserves the bound $(1+20\delta)T$ and takes $O(n+m_{\mathrm{ret}})$ operations. As in the uniform case, a failed exact test implies infeasibility at $T$.

\paragraph{Search and the additive linear input term.}
If $n=1$, assign the job to any retained machine and stop. Otherwise, $B_0=\max\{p_{\max},P/m_{\mathrm{ret}}\}$ is a lower bound and $2B_0$ is a feasible upper bound by list scheduling~\cite{Graham66}. Set $T_0=B_0$, use the interval $[B_0,2B_0]$, and perform the binary search described in Section~\ref{sec:optimization}. Its $O(\log q)$ tests need not rescan all jobs. Specifically, use the first rounding step of that section, with base $\delta B_0$ and $10q$ possible sizes per dyadic interval. As $p_{\max}\le B_0$, it has only $O(q\log q)$ relevant rounded sizes. Grouping by integer keys (of size $O(q^2)$ in this case) takes $O(n)$ plus a polynomial in $q$, by radix sorting when $q\le n$ and comparison sorting otherwise. At each test derive the multiplicities of the final rounded sizes from these stored sizes and their multiplicities. The extra rounding factor $1+\delta/10$ is covered by the enlarged capacities, as shown in Section~\ref{sec:optimization}. In these trials use the jobs considered in the DP and their final rounded sizes defined there, rather than rounding the original job sizes directly. Each job temporarily set aside has original size at most $\delta T$.

Keep the final accepted table. To recover the column multiplicities, associate a counter with each stored entry, initialize the counter of the accepted root to one, and process the stored entries from the final recursion level towards the base level, adding each entry's counter to each of its two chosen children (twice if the same child is chosen twice). At the base entries, add the counter to the multiplicity of the selected column (and add nothing for an empty selection). This takes time linear in the number of stored entries and avoids expanding a recursion tree containing many empty selections. The recovered multiplicities sum to at most $B$. Expand only the nonzero multiplicities into labeled column occurrences and perform the exact graph reconstruction and tiny-job insertion once in $O(n+\operatorname{poly}(q))$ additional operations. The total DP cost is at most $2^{O(q\log q)}\log(n+2)\log q$. By Corollary~\ref{cor:additive-runtime}, this is $2^{O(q\log q)}+O(n)$. The returned makespan is at most $(1+20\delta)(1+\delta)\OPT\le(1+\eps)\OPT$. There is no slow-machine loss and no need for the auxiliary uniform-machine EPTAS used later. The same rational-arithmetic analysis as in Section~\ref{sec:runtime} gives bit complexity $2^{O(q\log q)}+|I|^{O(1)}$. This proves Theorem~\ref{thm:main} for identical machines.

\subsection{Why the exact DP does not suffice for uniform machines}
For arbitrary speeds, even after Lemma~\ref{lem:prune}, the bound on the number of possible rounded sizes is $g=O(q\log(nq))$, rather than $O(q\log q)$. Direct use of the exact discrepancy DP on all the rows would only give a bound of $2^{O(q\log(nq))}\operatorname{poly}(\log(n+2),q)$, with an exponent of $n$ depending on $q$. To obtain an EPTAS, we will enforce only the constraints associated with sufficiently large row weights at each state of the dynamic program. The remaining sections explain the new DP, why it accepts whenever an exact integer solution exists, and how the resulting equation violations can be repaired. We extend the graph-based reconstruction from Corollary~\ref{cor:exact} to the case where some linear equality constraints are violated.

\section{Overview of the algorithm for uniformly related machines}\label{sec:summary}

We have established the result for identical machines in Section~\ref{sec:identical}. For uniform machines the larger number of possible rounded sizes prevents us from using that exact dynamic program with the desired running time. Before giving the new DP and its analysis, we summarize the complete algorithm. In the following, a proposed makespan $T$ is accepted if the dual approximation test of Section~\ref{sec:preprocess} succeeds. Acceptance guarantees a schedule of makespan at most $(1+22\delta)T$ on the retained machines; the schedule itself is constructed only for the final accepted value of $T$.

\begin{enumerate}
\item Set $q=\lceil100/\varepsilon\rceil$ and $\delta=1/q$. Retain the fastest $\min\{m,n\}$ machines and remove very slow machines according to Lemma~\ref{lem:prune}.

\item Compute a feasible upper bound $T_{\mathrm{ub}}<2\OPT_{\mathrm{ret}}$ by the initialization procedure of Section~\ref{sec:optimization}. Recall from Section~\ref{sec:preprocess} that $P$ is the total processing requirement, $p_{\max}$ the largest processing requirement and $S_{\mathrm{tot}}$ the sum of the retained speeds. Define
\[
T_0=\max\left\{\frac{T_{\mathrm{ub}}}{2},\frac{p_{\max}}{s_{\max}},\frac{P}{S_{\mathrm{tot}}}\right\}.
\]
Then $T_0\le\OPT_{\mathrm{ret}}\le T_{\mathrm{ub}}\le2T_0$.

\item Perform the preprocessing of Section~\ref{sec:optimization} once. Set $a_0=\delta T_0s_{\min}$ and set aside jobs of size at most $a_0$. Round the other jobs upward using the set of rounded sizes used in the first rounding step defined there. For each distinct rounded size, store its multiplicity and the list of original jobs rounded to that size. The matrix $A$ can also be constructed once: dividing the possible rounded sizes and capacities for any trial $T$ by $T$ gives values independent of $T$.

\item For each proposed makespan $T$, first check the necessary conditions~\eqref{eq:prechecks}. In the second rounding step consider only first-rounded sizes greater than $a(T)=\delta Ts_{\min}$. Round them again using the rounding function of Section~\ref{sec:grid} with base $a(T)$. Compute the right-hand side $b(T)$ from the stored multiplicities, without examining the original jobs individually. Let $n_L(T)$ be the number of jobs considered in this test and set $N=n_L(T)+m_{\mathrm{ret}}$. As explained in Section~\ref{sec:dp}, add an auxiliary zero column to allow exactly $N$ selected column occurrences. The DP tests a single table entry at depth zero (the root entry), which represents all selected columns. It enforces only a subset of the linear equality constraints in each table entry; its precise recurrence is given in Section~\ref{sec:dp}.

\item Perform binary search with endpoints $L_{\mathrm{search}}=T_0$ and $U_{\mathrm{search}}=T_{\mathrm{ub}}$. The upper endpoint is accepted by completeness. While $U_{\mathrm{search}}>(1+\delta)L_{\mathrm{search}}$, test their midpoint $T$. On rejection replace the lower endpoint by $T$; on acceptance replace the upper endpoint by $T$ and retain the new accepted DP table and its associated trial data. This does not require the acceptance decisions to be monotone; rejection implies $T<\OPT_{\mathrm{ret}}$.

\item After binary search, recover the multiset of columns represented by the final accepted root entry. As in Corollary~\ref{cor:exact}, construct a graph by matching input and output slots of equal types. Some constraints may now be violated, so some trees in the resulting forest may not yet be assigned to machines. Section~\ref{sec:repair} explains how the violations of individual constraints, computed in Section~\ref{sec:errors}, determine the final machine for each such tree. Finally assign the jobs temporarily set aside using Lemma~\ref{lem:tiny} and return the schedule.
\end{enumerate}

The number of dual tests is $O(\log q)$. The preprocessing and final reconstruction require only a constant number of linear-time scans of the original input data on the retained instance, apart from work included in the DP bound. Equation~\eqref{eq:rawtime} and Corollary~\ref{cor:additive-runtime} in Section~\ref{sec:runtime} give the total DP bound $2^{O(q\log q)}+O(n)$. The following sections establish the correctness and running time of these steps.

\section{Two lemmas used by the dynamic program}\label{sec:lemmas}

We first establish the discrepancy bound used to divide a multiset of columns into two parts. We then prove a bound on the sum of the scales of the columns represented in one tree of the reconstruction graph. The second bound will be used in Section~\ref{sec:repair} to control the additional work assigned to each machine.

Recall from Section~\ref{sec:grid} that the constraint matrix $A$ has rows indexed by rounded sizes of jobs or groups of jobs and by rounded machine capacities. A multiset $X$ of columns consists of separately labeled occurrences, with repetitions allowed; $AX$ denotes their sum, not a matrix-vector product with a multiset as its argument. We write $|X|$ for the number of occurrences. For a real vector $z$ with at least one entry, $\|z\|_1$ is the sum of the absolute values of its entries and $\|z\|_\infty$ is their maximum absolute value.

We use the real-matrix formulation of the Beck--Fiala integer-making theorem~\cite{BF81,JR23}.

\begin{theorem}
Let $D$ be a real matrix with $d$ rows and $h$ columns where 
every column has an $\ell_1$-norm of at 
most $\Delta$. For any real vector $p \in [0,1]^h$, there exists a Boolean (integer) vector $y \in \{0,1\}^h$  
such that $\norminf{D(p-y)} \le \Delta$.
\end{theorem}

\begin{lemma}[Splitting result]\label{lem:split}
Let $X$ be a finite multiset of vectors of the same dimension, each of $\ell_1$-norm at most $\Delta>0$. There is a partition into two disjoint multisets of occurrences $X_1\dot\cup X_2=X$ such that
\[
 \left\|\sum_{\alpha\in X_j}\alpha-\frac12\sum_{\alpha\in X}\alpha\right\|_\infty\le\Delta,\qquad j=1,2.
\]
\end{lemma}
\begin{proof}
The purpose is to split a collection of selected columns so that both parts have approximately half of its sum. Write $X=(\alpha_1,\ldots,\alpha_h)$ with separate labels for repetitions, and let $D$ be the matrix with these $h$ columns. Apply the integer-making theorem to $p=\frac12\mathbf1$, where $\mathbf1$ is the vector of $h$ ones, to obtain $y\in\{0,1\}^h$ with $\|D(y-p)\|_\infty\le\Delta$. Put the occurrences with $y_j=1$ in $X_1$ and the others in $X_2$. Their sums are $Dy$ and $D(\mathbf1-y)$, so their deviations from $Dp$ have opposite signs and satisfy the same bound.
\end{proof}

Lemma~\ref{lem:split} will be used to prove that the DP accepts whenever the ILP has a feasible solution. The algorithm enumerates table entries and does not have to compute the partition in the lemma.

For a column $\alpha$ of $A$, let $\widehat\alpha=(\alpha,1)$, and denote the matrix with these augmented columns by $\widehat A$. The additional row consists of ones, so $\widehat AX=(AX,|X|)$. Every column of $\widehat A$ has $\ell_1$-norm at most 4.
Splitting with \(\Delta=4\) now controls both
\[
\left\|AX_j-\tfrac12AX\right\|_\infty\le4
\quad\text{and}\quad
\left||X_j|-\tfrac12|X|\right|\le4.
\]
The additional coordinate ensures that both parts have approximately half the number of selected column occurrences, as well as approximately half the sum in each scheduling row. This is the connection to discrepancy-based recursive ILP methods of Jansen and Rohwedder \cite{JR23}.

\paragraph{Weights of nodes in the reconstruction graph.}
Recall the two kinds of scheduling rows of $A$: a row $(\mathrm J,v)$ has weight $v\in G$, and a row $(\mathrm M,C)$ has weight $C\in\mathcal C$. An object type is its rounded size $v\in G$, not its original processing requirement. Recall also that the scale of a nonzero column $\alpha$ is
\[
 \scal(\alpha)=\max_{\rho:\alpha_\rho\ne0}w_\rho,
\]
the largest row weight among its nonzero entries. In particular, a merge column of two objects of sizes $u,v$ has scale $R(u+v)$, and a machine-assignment or empty-machine column for capacity $C$ has scale $C$. The set $G$ has $g$ elements.

The reconstruction graph from Corollary~\ref{cor:exact} has a node for each original non-tiny job and for each selected operation occurrence. In Section~\ref{sec:repair} we will also allow the following additional kind of leaf, in order to match input and output slots even when some linear constraints are violated. A \emph{real leaf} represents one original non-tiny job $j$, with an output slot of type $R(p_j)$ and original work $p_j$. A \emph{fictitious leaf} is an additional node with an output slot of a prescribed type $v\in G$, but with no original job and zero original work. It supplies an output slot when a selected operation requires an object of size $v$ and there are insufficient outputs of that size. The weight of either leaf is the size of its output slot. Thus a fictitious leaf has positive weight, even though its actual work is zero. No fictitious leaf is assigned as a job to a machine.

For example, the merge column $2e_{32}^{\mathrm J}-e_{64}^{\mathrm J}$ requires two inputs of size 32. If only one such output is available, a fictitious leaf of type 32 supplies the second output. The resulting merge node has weight 64, whereas the original work represented by it is at most 32.

The next lemma bounds the sum of the scales of all selected operation occurrences in one reconstruction tree. It applies whether the tree contains only real leaves or also fictitious leaves. Its purpose is to control the total error associated with operations in the same tree, even if the operations were selected at different nodes of the recursion tree of the DP.

\begin{lemma}[Operation weight in a component]\label{lem:height}
Consider a rooted tree whose leaves represent original jobs or fictitious leaves as defined above, and whose merge nodes represent selected merge columns. Its root is either an object of weight $W$, or a machine-assignment node of capacity $W$. We also allow a single empty-machine node of capacity $W$. Each merge node has two children whose weights $u,v$ satisfy $w=R(u+v)$ for the parent weight $w$; a machine-assignment root has a single child of weight at most $W$. Every object weight lies in $G$. The sum below runs over selected operation occurrences (not original jobs or fictitious leaves).
Then
\[
 \sum_{\alpha\text{ an operation in tree}}
       \scal(\alpha)\le (g+1)W.
 \label{eq:height}\tag{10}
\]
\end{lemma}
\begin{proof}
The proof idea is to show that merge nodes of the same output size form an antichain, that is, a set of nodes no one of which is an ancestor of another. We bound their total weight by $W$ and sum over the $g$ possible rounded output sizes.
Let $\mathcal T$ denote this tree and write $w(x)$ for the weight of node $x$. Give each object node its rounded size as its weight. A merge node with children of weights \(u,v\) has weight \(R(u+v)\ge u+v\). If the root is a machine-assignment node, give it its capacity as weight; its single child has weight at most that capacity. An empty-machine root has no children and its weight is its capacity. In either case the root has weight \(W\). Every operation occurrence corresponds to its output node (for a merge) or its machine node (for a root or empty-machine operation), and the weight of that node is exactly the operation’s scale.

\begin{claim} For every node \(z\) and every antichain \(S\) within the subtree rooted at \(z\),
\[
\sum_{x\in S}w(x)\le w(z).
\]
\end{claim}
\begin{proof}
Proof by induction on the number of nodes in that subtree. If \(z\) is a leaf, then \(S\) is either empty or \(\{z\}\), so the claim holds. Now suppose \(z\) is internal and the claim holds for each child subtree.
If \(z\in S\), the antichain property forces \(S=\{z\}\), and equality holds. If \(z\notin S\), let \(S_y\) be the nodes of \(S\) in the subtree of child \(y\). Each \(S_y\) is an antichain, so the induction hypothesis gives
\[
\sum_{x\in S}w(x)
=\sum_{y\text{ child of }z}\ \sum_{x\in S_y}w(x)
\le\sum_{y\text{ child of }z}w(y)
\le w(z).
\]The final inequality holds because the weight of each merge or machine node is at least the sum of the weights of its children. This completes the induction. In particular, every antichain in \(\mathcal T\) has total weight at most \(W\).
\end{proof}

For each possible rounded output size \(v\in G\), let \(S_v\) contain the output nodes of all merge occurrences of scale \(v\) in \(\mathcal T\). The set \(S_v\) is an antichain: along a path from a child object to a merge parent, weight increases strictly, because
\(R(u+v)\ge u+v>\max\{u,v\}\). Hence two merge outputs of the same weight cannot lie on one path. Applying the claim at the root,
\[
\sum_{\substack{\alpha\text{ a merge occurrence in }\mathcal T\\\scal(\alpha)=v}}
\operatorname{sc}(\alpha)
=\sum_{x\in S_v}w(x)\le W.
\]There are \(g\) possible values of \(v\), so summing over them bounds the scales of all merge occurrences by \(gW\). The component contains at most one root-assignment or empty-machine occurrence. If present, its scale is \(W\). Therefore
\[
\sum_{\alpha\text{ an operation occurrence in }\mathcal T}
\operatorname{sc}(\alpha)\le gW+W=(g+1)W.
\]For a component ending at an object, the final machine occurrence is absent. For an empty-machine component, there are no merges. Both cases satisfy the same bound.
\end{proof}

\section{Definition of the dynamic program}\label{sec:dp}

We now construct the dynamic program for uniformly related machines. Its purpose is to find a multiset of columns of $A$ that can be transformed into a schedule. Unlike the exact DP for identical machines (Section~\ref{sec:identical}), we do not require the sum of the selected columns to satisfy every linear constraint of $Ax=b$. The constraints we enforce depend on the sizes represented by the columns in each table entry. We first explain the information stored in an entry, and then give the recurrence and an example.

\paragraph{Why divide the selected columns?}
Suppose an exact solution is represented by a multiset $X$ of $N$ column occurrences, so $AX=b$. Lemma~\ref{lem:split}, applied to the augmented matrix $\widehat A$ from Section~\ref{sec:lemmas}, shows that $X$ can be divided into two parts with column sums close to $b/2$ and numbers of occurrences close to $N/2$. Repeated division suggests using $b/2^t$ and $N/2^t$ as reference values at depth $t$ of a recursion. Here depth is the number of edges from the root of the recursion tree of the DP; it is unrelated to the depth of a merge tree. In the actual recurrence we first designate and remove one column occurrence and then divide the remaining ones. Section~\ref{sec:dp-correct} proves that deviations from these reference values remain at most 12 in each coordinate.

\paragraph{Fixing the number of selected column occurrences.}
By Corollary~\ref{cor:exact}, any exact solution uses at most $B=n_L+m_{\mathrm{ret}}$ column occurrences. We add one auxiliary zero column $z=0$ to $A$, and allow repeated uses of it, so any exact solution can be extended to exactly $N=B$ occurrences without changing its sum. We redefine $M$ to be the number of columns including $z$ (still $O(g^2)$). The column of $\widehat A$ corresponding to $z$ is $(0,1)$ and has $\ell_1$-norm one. Thus the splitting bound of 4 is unchanged. The zero column is not a scheduling operation and has no node in the reconstruction graph.

\paragraph{Scales and anchors.}
Recall that each row $\rho$ of $A$ has a weight $w_\rho$, equal to its rounded job-group size or machine capacity. The scale of a nonzero column $\alpha$ is the largest of the weights $w_\rho$ for which $\alpha_\rho\ne0$, namely
\[
 \scal(\alpha)=\max_{\rho:\alpha_\rho\ne0}w_\rho.
\]
This is not the largest coefficient of the column. We set $\scal(z)=a$, the smallest rounded size, by convention. For any nonempty multiset $Y$ of separately labeled column occurrences, define its scale to be $c(Y)=\max_{\gamma\in Y}\scal(\gamma)$. An \emph{anchor} of $Y$ is a distinguished occurrence $\alpha\in Y$ satisfying
\[
 \scal(\alpha)=c(Y)=\max_{\gamma\in Y}\scal(\gamma).
\]
If several occurrences attain this maximum, any one can be designated. The anchor is one of the occurrences in $Y$, not an additional column. A nonzero anchor corresponds to a node of the reconstruction graph described in Section~\ref{sec:grid}. It will identify a tree to which initially unassigned jobs may be assigned during repair (Section~\ref{sec:repair}).

For illustration, take the seven selected columns in Example~\ref{ex:exact-merge}. Their scales, in the order in which the columns were listed, are $80,176,144,336.64,218.24,436.48,655.36$. The empty-machine column $e_{C_3}^{\mathrm M}$ has the largest scale, $655.36$, and is therefore the anchor of this multiset. If we take six copies of the multiset, as in the example below, there are six such occurrences; we designate just one of them as the root anchor. Even though the corresponding machine initially receives no jobs, it can later receive jobs during repair.

\paragraph{Formal definition of the Dynamic Program (DP).}
Set
\[
 \RRad=12,\qquad K=32,\qquad E_{\max}=200,\qquad
 H=g+1,\qquad \eta=\frac{\delta}{10000qH}.
 \label{eq:constants}\tag{11}
\]
The constant $\RRad$ bounds the deviation from the reference values; $K$ bounds the number of occurrences for which we enumerate all tuples directly. The constant $E_{\max}$ will bound the local violations of individual constraints in Section~\ref{sec:errors}. The factor $H$ is the factor $g+1$ in Lemma~\ref{lem:height}. The number $\eta\in(0,1)$ is a relative threshold factor: for a multiset of scale $c$, we enforce the linear constraints whose row weights are at least $\eta c$. The purpose of the particular choice of $\eta$ is to make the violations of the other constraints small enough in terms of their associated sizes for the repair analysis in Section~\ref{sec:repair}. We call $\eta c$ the threshold for enforcing constraints at scale $c$.

Fix $N=B=n_L+m_{\mathrm{ret}}\le2n$. Since $b$ records the multiplicities of all non-tiny jobs and retained machines and has nonnegative entries,
\[
 \norminf{b}\le\normone{b}=N.
 \label{eq:Ncheck}\tag{12}
\]
Let $L=\ceil{\log_2N}$. A table entry (also called a state in the DP) at depth $t\in\{0,\ldots,L\}$ is indexed by a triple $(c,\tau,\beta)$, where:
\begin{enumerate}[label=(\roman*)]
\item $c\in G$ is the required maximum scale of the selected column occurrences.
\item $\tau\in\mathbb Z_{>0}$ is the required number of selected column occurrences, including zero columns. We require $|\tau-N/2^t|\le\RRad$.
\item $\beta\in\ZZ^{\Phys}$ is a vector of target sums of column entries, one for each scheduling row $\rho\in\Phys$. It satisfies
\[
\beta_\rho\in
\begin{cases}
 \{0\},&w_\rho>c,\\
 \{h\in\ZZ:|h-b_\rho/2^t|\le\RRad\},&\eta c\le w_\rho\le c,\\
 \{\floor{b_\rho/2^t}\},&w_\rho<\eta c.
\end{cases}
\label{eq:state}\tag{13}
\]
For every row of weight $w_\rho>c$, additionally require $b_\rho/2^t\le\RRad$.
\end{enumerate}
A triple satisfying all these requirements is called an admissible state. We enumerate these triples at each depth. The last condition ensures that even the prescribed zero coordinates differ from the reference $b_\rho/2^t$ by at most $\RRad$. The prescribed floor coordinates differ by less than one. Thus every admissible state satisfies $\|\beta-b/2^t\|_\infty\le\RRad$. Target entries may be negative because a merge column has a negative entry; they are signed sums of column entries, not numbers of available jobs.

\paragraph{Which linear constraints are enforced?}
Recall once more that $c$ is the maximum row weight associated with a nonzero entry of any selected column (with the stated convention for zero columns). A column of scale at most $c$ necessarily has zero entries in all rows of weight larger than $c$. At depth $t$ we nevertheless compare the prescribed target zero for such a row with $b_\rho/2^t$, because columns of larger scale may be selected elsewhere in the recursion tree. For a row of weight between $\eta c$ and $c$, the DP enumerates an integer target and requires exact agreement with it. For a row of weight less than $\eta c$, the target is prescribed but agreement is not required. These prescribed targets will be needed to express the total violation as a sum of local violations in Section~\ref{sec:errors}.

Define
\[
 \Hard(c)=\{\rho\in\Phys:w_\rho\ge\eta c\}.
\]
We call these the \emph{enforced rows} (also called hard rows); rows outside $\Hard(c)$ are the \emph{unenforced rows} (also called low rows). The interval $[\eta c,c]$ of row weights is called the band of the state: only its coordinates are independently chosen and explicitly stored. The full target vector $\beta$ includes all coordinates, including those determined by the prescribed zero and floor rules. The prescribed target $\floor{b_\rho/2^t}$ on an unenforced row is sometimes called its canonical target. For a candidate multiset $Y$ of $\tau$ occurrences of maximum scale $c$, Table~\ref{overview::weights} summarizes the three cases.

\begin{table}[htbp]
\centering
\begin{tabular}{@{}l p{.36\linewidth} p{.38\linewidth}@{}}
\toprule
Row weight & Target $\beta_\rho$ & Requirement on selected multiset $Y$\\\midrule
$w_\rho>c$ & $0$; require $b_\rho/2^t\le\RRad$ & Automatically $(AY)_\rho=0$.\\
$\eta c\le w_\rho\le c$ & Enumerated integer within $\RRad$ of $b_\rho/2^t$ & Require $(AY)_\rho=\beta_\rho$.\\
$w_\rho<\eta c$ & Prescribed integer $\floor{b_\rho/2^t}$ & No equality test on $(AY)_\rho$.\\\bottomrule
\end{tabular}
\caption{Definition of the target coordinates and requirements for a multiset at depth $t$ and scale $c$.}
\label{overview::weights}
\end{table}

\paragraph{Meaning of an accepted table entry.}
For every admissible state, the entry $T_{N,t}(c,\tau,\beta)$ is a Boolean value (accepted or rejected), together with a description of a selected multiset if accepted. More precisely, every accepted entry represents a multiset $Y$ of columns of $A$ satisfying
\[
 |Y|=\tau,\qquad \max_{\gamma\in Y}\scal(\gamma)=c,
 \qquad (AY)_\rho=\beta_\rho\quad(\rho\in\Hard(c)).
\]
The multiset, counted with repetitions, is a partial solution of the DP: it demonstrates the three stated properties but need not satisfy the remaining linear constraints of the ILP. We refer to it simply as the multiset represented by the entry. We store a description of just one such multiset per accepted entry, rather than listing all of its occurrences. Acceptance is determined by the tests below, not merely by the existence of a multiset satisfying the three properties. Lemmas~\ref{lem:substitution} and~\ref{lem:dp-complete} establish the two correctness properties of these tests.

\subsection{Base cases and recurrence}

We fill the table entries from depth $L$ down to zero. First consider an admissible entry $(c,\tau,\beta)$ at depth $t$.

\paragraph{Base case ($1\le\tau\le K$).}
Enumerate all ordered tuples $(\alpha_1,\ldots,\alpha_\tau)$ of $\tau$ columns of $A$, with repetitions allowed. Accept the entry if at least one tuple has maximum scale $c$ and its column sum agrees with $\beta$ in every row of $\Hard(c)$. Store one such tuple and designate an occurrence of scale $c$ as its anchor. Otherwise reject. Enumerating ordered tuples rather than multisets merely duplicates some possibilities.

\paragraph{Recurrence ($\tau>K$).}
Try all choices of a column $\alpha$ of scale $c$ and two accepted entries $(c_1,\tau_1,\beta^{(1)})$ and $(c_2,\tau_2,\beta^{(2)})$ at depth $t+1$ with $c_1,c_2\le c$. These are called the child entries of the current entry. The current entry is accepted if at least one choice satisfies
\[
 \tau=1+\tau_1+\tau_2
 \quad\text{and}\quad
 \beta_\rho=\alpha_\rho+\beta^{(1)}_\rho+\beta^{(2)}_\rho
 \quad(\rho\in\Hard(c)).
 \label{eq:transition}\tag{14}
\]
Otherwise it is rejected. For an accepted entry, store the chosen column $\alpha$ and the indices of its two child entries. The represented multiset consists of one occurrence of $\alpha$, which is its anchor, and the two multisets represented by the child entries. The equality for $\tau$ ensures that the total number of occurrences is correct. Since $\tau_1,\tau_2\ge1$, each child has fewer occurrences than the current entry. We call a successful application of this recurrence a transition of the DP; an entry obtained in this way is also called an internal entry (as opposed to a base entry).

At depth $L$, the bound on $\tau$ gives $\tau\le N/2^L+\RRad\le13<K$. Thus all entries at that depth are covered by the base case and no child entries beyond depth $L$ are needed.

\paragraph{The recursion tree of an accepted entry.}
Starting from an accepted entry, construct a tree by creating one node for each use of a table entry: a node using the recurrence has two children corresponding to its two stored child entries, and a node using the base case is a leaf with its stored tuple. If the same entry is used more than once, make a distinct copy for every use. Each internal node contributes exactly its anchor occurrence, while each leaf contributes all the occurrences in its tuple, including its distinguished anchor. The disjoint union of these contributions is the multiset represented by the starting entry. This tree, also called the expanded DP decomposition tree, is a tree of subproblems and not a merge tree of jobs. In Section~\ref{sec:errors} we associate a violation introduced by a node of this tree with its anchor occurrence.

\subsection{Root state}
The entry tested at depth zero (the root entry) is
\[
 c=U,\qquad \tau=N=B,\qquad \beta=b.
 \label{eq:root}\tag{15}
\]
It is admissible: $\tau=N$, the explicitly enumerated coordinates equal their reference values, the prescribed floors equal $b_\rho$, and no row has weight above $U$. The dual approximation test accepts if this entry is accepted, and otherwise rejects.

\begin{example}[An accepted root entry of the dynamic program]
\label{ex:accepting-dp}

We illustrate the recurrence and the meaning of its table entries using six copies
of the instance from Example~\ref{ex:exact-merge}.

Let $X^{(1)}$ be the multiset of seven column occurrences giving the exact solution from Example~\ref{ex:exact-merge},
and let $b^{(1)}$ be its right-hand side. Add two occurrences of
the zero column $z$ to obtain a multiset including two auxiliary zero columns
$X^{\mathrm{pad}}$ of cardinality~9.

For six copies of the instance, put
\[
b=6b^{(1)},\qquad N=6(6+3)=54,\qquad
U=C_3=655.36.
\]
Take six separately labeled copies of $X^{\mathrm{pad}}$.
Choose one occurrence $\alpha=e_{C_3}^{\mathrm M}$ as the root anchor. As in the preceding illustration, the scale of each such column is $C_3=655.36$. No selected column has larger scale. The six occurrences of this column are separately labeled, so selecting one as the anchor leaves the other five available for the two child entries.

The first child consists of three padded copies with this
anchor removed. The second child consists of three complete
padded copies. Their numbers of column occurrences and their full target vectors are
\[
\tau_1=20+6=26,\qquad
\beta^{(1)}=\frac b2-e_{C_3},
\]
and
\[
\tau_2=21+6=27,\qquad
\beta^{(2)}=\frac b2.
\]

In particular, at depth one the first child is indexed by $(655.36,26,b/2-e_{C_3}^{\mathrm M})$. This entry specifies 26 occurrences (20 nonzero columns and six zero columns), not 26 original jobs. Its target for the machine-capacity row $(\mathrm M,C_3)$ is $3-1=2$; its target for the row $(\mathrm J,80)$ is 3. The second child has target 3 in each of these two rows. These values are sums of column entries, not necessarily numbers of available objects in a partial schedule.

Both children have maximum scale $U$: the first still contains
two empty-machine occurrences of capacity $C_3$, and the
second contains three.

At depth~1, their deviations in the number of column occurrences from $N/2=27$ are $-1$
and~0, respectively. Their row deviations from $b/2$ have
magnitude at most~1. Since both numbers of occurrences are at most $K=32$,
their tuples are accepted by the base-case enumeration.

Moreover,
\[
1+26+27=54
\]
and
\[
\alpha+\beta^{(1)}+\beta^{(2)}=b.
\]
Thus the two child entries and the root anchor satisfy~\eqref{eq:transition}.

Finally,
\[
\eta U\le \frac{U}{10000q^2}<1=a.
\]
Every scheduling row is therefore enforced in this example. Consequently, the selected column sums agree with the entire target vectors, including at the root.

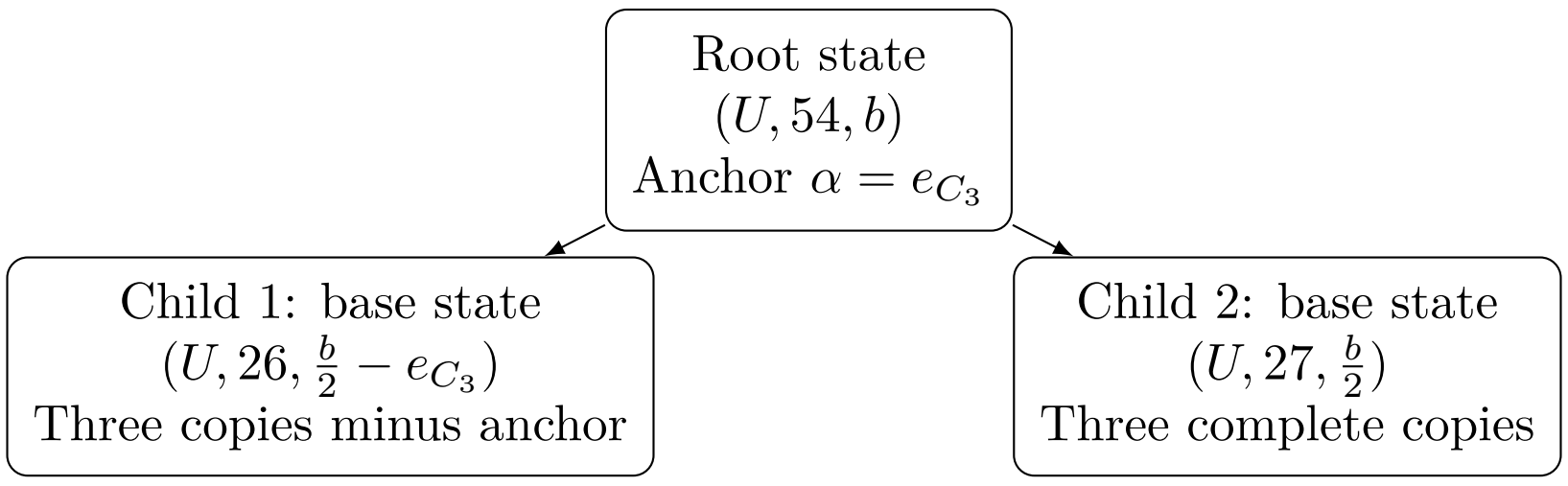
\begin{figure}[htbp]
\begin{center}
\begin{tikzpicture}[
    level distance=17mm,
    sibling distance=66mm,
    every node/.style={
        draw,
        rounded corners,
        align=center,
        font=\small,
        inner sep=5pt
    },
    edge from parent/.style={
        draw,-latex
    }
]
\node {
    Root state\\
    $(U,54,b)$\\
    Anchor $\alpha=e_{C_3}$
}
child {
    node {
        Child 1: base state\\
        $(U,26,\frac b2-e_{C_3})$\\
        Three copies minus anchor
    }
}
child {
    node {
        Child 2: base state\\
        $(U,27,\frac b2)$\\
        Three complete copies
    }
};
\end{tikzpicture}

\captionof{figure}{
An accepted root entry of the dynamic program. The root has
$N=54$ column occurrences, including zero columns, and the two children
have cardinalities $26$ and $27$.
Both children are accepted by the
base-case enumeration.
}
\label{fig:example2-dp}
\end{center}
\end{figure}

\paragraph{Interpretation.}
This example shows how an accepted root entry is obtained from two accepted entries at depth one and one anchor occurrence. Although
the two child states have different
numbers of occurrences and target vectors, their
deviations from the ideal half-sized targets
remain within the prescribed radius $\RRad=12$.
Moreover, every scheduling row is enforced and the target at every node equals the sum of its selected column occurrences. No constraint violation occurs.
Thus the example illustrates the completeness
argument of Lemma~\ref{lem:dp-complete}. The more general case of accepted states with violated constraints is analyzed in Sections~\ref{sec:errors} and~\ref{sec:repair}.
\end{example}

\paragraph{An example in which some linear constraints are not enforced.}
The small instance above has no constraint violations, because its largest rounded capacity is too small for the threshold $\eta c$ to exceed the smallest rounded size $a$. To see why selective enforcement matters, we preview the larger instance analyzed fully in Section~\ref{sec:full-example}. There are 33 machines of rounded capacity $C_s=218.24$ and one fast machine of rounded capacity $U=2^{50}$. The non-tiny jobs have rounded sizes $32,48,64,V=2^{49}$, with multiplicities $3,2,3,1$, respectively. In addition there are $2^{35}$ tiny jobs of size $1/2$. For the speeds and parameters specified in Section~\ref{sec:full-example}, $q=200$, $a=1$, $g=10001$, $N=43$, and the threshold $\eta U$ is approximately $281.419$.

Consider the root entry $(U,43,b)$ and its anchor $r_f=e_V^{\mathrm J}+e_U^{\mathrm M}$. Its scale is $U$ because the machine-capacity row is the nonzero row of largest weight. At the root, for example, the equation for size 48 is not enforced, since $48<\eta U$. The machine-capacity equation for $C_s$ is not enforced either. In contrast, the equations for size $V$ and capacity $U$ must be satisfied. Section~\ref{sec:full-example} gives two accepted child entries of scale $C_s$ with 21 occurrences each. Since $\eta C_s<a$, all equations are enforced at both child entries. The root entry obtained from those children and $r_f$ is accepted even though its selected multiset $X$ satisfies
\[
 b-AX=-e_{32}^{\mathrm J}+2e_{48}^{\mathrm J}+2e_{128}^{\mathrm J}.
\]
For instance, the target in row $(\mathrm J,48)$ is 2, but the selected columns sum to 0 there. The two jobs of size 48 will have unmatched outputs during slot matching. The anchor $r_f$ identifies the tree assigned to the fast machine; Section~\ref{sec:full-example} shows precisely how the repair assigns these jobs and the other unassigned groups to it. This illustrates both the role of the anchor and the difference between enforcing an equation and prescribing a target used to account for its violation.

\begin{remark}
The root scale is fixed to $U$, since Corollary~\ref{cor:exact} guarantees that every exact solution uses a column of scale $U$. The root entry therefore does not exclude any feasible integer solution. Every accepted entry represents at least one selected column occurrence, and hence has an anchor.
\end{remark}

The interval $[\eta c,c]$ determines which target coordinates must be explicitly enumerated. The next section proves that the recurrence accepts whenever an exact integer solution exists, and that every accepted entry represents a multiset satisfying its enforced constraints. Sections~\ref{sec:errors} and~\ref{sec:repair} then explain how to reconstruct a schedule despite violations of other constraints.

\section{Correctness of the dynamic program's representation}
\label{sec:dp-correct}

Recall from Section~\ref{sec:dp} that an accepted entry $(c,\tau,\beta)$ represents a multiset of $\tau$ column occurrences of maximum scale $c$, and $\Hard(c)=\{\rho:w_\rho\ge\eta c\}$ is its set of enforced rows. We prove two separate assertions: the multiset actually selected by the recurrence satisfies its enforced constraints, and an exact solution of the ILP guarantees acceptance of the root entry. The multiset stored by the algorithm may differ from the exact solution used in the proof of acceptance.

\begin{lemma}[Correctness of the stored partial solutions]\label{lem:substitution}
Every accepted entry $(c,\tau,\beta)$ represents a multiset $Y$ with $|Y|=\tau$, maximum scale $c$, and $(AY)_\rho=\beta_\rho$ for all $\rho\in\Hard(c)$. Replacing a child multiset by another multiset satisfying these same three conditions for its entry does not change whether the parent recurrence accepts.
\end{lemma}
\begin{proof}
The proof uses induction from the deepest table entries upwards. The key observation is that every row enforced at a parent entry is also enforced at both its children. 
At a base state, the assertion follows directly from the tuple test: the program computed the tuple’s column sum on every hard row, checked the number of occurrences, and checked that its maximum scale is \(c\).

Now take an accepted internal state of scale \(c\). Its stored description consists of an anchor column \(\alpha\) of scale \(c\) and two accepted child states of scales \(c_1,c_2\le c\). By induction, each child represents a multiset \(Y_j\) with its required number of occurrences and target sums on enforced rows. The multiset represented by the parent is
\(
Y=\{\alpha\}\mathbin{\dot\cup}Y_1\mathbin{\dot\cup}Y_2
\). The transition checks \(1+|Y_1|+|Y_2|=\tau\), so \(Y\) has the required number of occurrences. Every column in \(Y\) has scale at most \(c\), and the anchor has scale \(c\), so its maximum scale is exactly \(c\).
It remains to check balances. Let \(\rho\) be hard for the parent, meaning \(w_\rho\ge\eta c\). Since \(c_j\le c\),
\(
w_\rho\ge\eta c\ge\eta c_j
\). Thus \(\rho\) is hard for each child too. Their selected multisets satisfy
\( (AY_j)_\rho=\beta^{(j)}_\rho\). The transition equation therefore gives
\[
(AY)_\rho
=\alpha_\rho+\beta^{(1)}_\rho+\beta^{(2)}_\rho
=\beta_\rho.
\]
This proves the parent claim. It also explains substitution: replacing the multiset of a child entry with another multiset satisfying the three requirements of that entry does not change any balance the parent checks.
\end{proof}

\begin{lemma}[Completeness]\label{lem:dp-complete}
If \(Ax=b\) has a nonnegative integral solution, then the root is
accepted for \(N= B\).
\end{lemma}
\begin{proof}
The idea is to start with an exact integer solution, designate an anchor, and apply Lemma~\ref{lem:split} to the remaining occurrences. We show that both resulting multisets meet the bounds defining table entries at the next depth. This proves acceptance without needing to find the partition algorithmically.

Start with an exact solution of the original operation matrix (before adding the zero column).
By Corollary~\ref{cor:exact}, its selected columns form a multiset $X_0$
with $|X_0|\le B$. Add $B-|X_0|$ zero-column occurrences to
obtain a multiset $X$ satisfying
\(
AX=b,\qquad |X|=N=B.
\)
Regard all occurrences as separately labeled.
Append a \(1\) to each column of \(A\), giving \(\widehat A\). Then the two equalities combine into
\(
\widehat AX=(b,N)
\). The additional coordinate controls the number of selected column occurrences as well as the sums in the scheduling rows.
The padding fixes $N=B$; the bound~\eqref{eq:Ncheck} holds for the scheduling right-hand side independently of the selected multiset.
Call a nonempty submultiset \(Y\) \emph{admissible at depth \(t\)} if
\[
 \left\|\widehat A Y-\frac{(b,N)}{2^t}\right\|_\infty\le 12.
 \label{eq:admissible}\tag{16}
\]
Associate with \(Y\) the state with $\tau=|Y|$, scale
\(c=\max_{\alpha\in Y}\scal(\alpha)\), exact target \(AY\) on hard
rows, and prescribed floors on unenforced rows.
Rows above \(c\) have zero actual contribution, so~\eqref{eq:admissible}
also verifies the state's admission check.

We show by descending induction on depth that every such associated
state is accepted. If \(|Y|\le32\), the tuple enumeration includes \(Y\).
Otherwise remove a maximum-scale occurrence \(\alpha\).
Apply Lemma~\ref{lem:split} to split the remaining multiset
\(
Z=Y\setminus\{\alpha\}
\) into \(Y_1,Y_2\). Since every column of the augmented matrix \(\widehat A\) has \(\ell_1\)-norm at most \(4\), each child satisfies
\(
\left\|\widehat AY_j-\tfrac12\widehat AZ\right\|_\infty\le 4.
\) To compare it with the desired next-depth center, use \(\widehat AZ=\widehat AY-\widehat\alpha\):
\[
\widehat AY_j-\frac{(b,N)}{2^{t+1}}
={}
\left(\widehat AY_j-\tfrac12\widehat AZ\right)
+\tfrac12\left(\widehat AY-\frac{(b,N)}{2^t}\right)
-\tfrac12\widehat\alpha.
\]
The three terms have \(\ell_\infty\)-norm at most \(4\), \(12/2=6\), and \(2/2=1\), respectively. Hence
\[
\left\|\widehat AY_j-\frac{(b,N)}{2^{t+1}}\right\|_\infty
\le4+6+1=11\le12.
\]
This calculation explains the chosen radius \(12\): it is large enough to survive repeated splitting.
The children are nonempty. The last coordinate of the splitting bound gives
\(
|Y_j|\ge\frac{|Y|-1}{2}-4>0
\qquad\text{when }|Y|>32.
\) Their scales are at most \(c\), because they contain only columns from \(Y\). Also, a row enforced at the parent is also enforced at the child, exactly as in Lemma \ref{lem:substitution}. 
The children’s state targets on those rows are their actual sums \(AY_j\), so together with \(\alpha\) they pass the parent transition equation.
Repeat this argument until reaching at most $K$ occurrences. At the final depth \(L=\lceil\log_2N\rceil\), admissibility implies
\(
|Y|\le N/2^L+12\le13<32
\); such states are covered by direct tuple enumeration. Working back up shows that every state associated with a submultiset in this splitting tree is accepted.
Finally, \(X\) itself is admissible at depth zero with zero deviation. Corollary \ref{cor:exact} gives its maximum scale as \(U\). Its hard-row target is \(AX=b\), and on low rows the prescribed target is \(\lfloor b_\rho\rfloor=b_\rho\). Thus its associated state is exactly the tested root
\(
(U,N,b)
\), which the program accepts.

\end{proof}

The subtle point is that this argument uses an exact \(X\) only to prove that the root will be accepted. The multiset the program actually represents at an entry may be a different multiset. 
Combining Lemma~\ref{lem:dp-complete} with
Corollary~\ref{cor:exact} proves the completeness requirement of the dual test.
Section~\ref{sec:errors} then explicitly accounts for the violations of the unenforced constraints in the selected multiset.

\section{Local errors and their accounting}\label{sec:errors}
Recall from Sections~\ref{sec:grid} and~\ref{sec:dp} that $w_\rho$ is the rounded size or machine capacity associated with row $\rho$ of $A$, and that the scale of a nonzero column $\alpha$ is $\scal(\alpha)=\max_{\rho:\alpha_\rho\ne0}w_\rho$. The zero column has scale $a$. The anchor of a nonempty multiset of selected column occurrences is one distinguished occurrence of maximum scale. An accepted table entry $(c,\tau,\beta)$ represents $\tau$ occurrences of maximum scale $c$; its column sum agrees with the target vector $\beta$ on all rows in $\Hard(c)=\{\rho\in\Phys:w_\rho\ge\eta c\}$.

Let $X$ be the multiset represented by the accepted root entry $(U,N,b)$. Its sum $AX$ may differ from $b$ on the unenforced rows. The purpose of this section is to express $b-AX$ as a sum of vectors, one for each node of the recursion tree of the DP. Each such vector will have bounded integer coordinates, and its nonzero coordinates will be associated with sizes much smaller than the scale of the node's anchor. These properties are needed for assigning the initially unassigned jobs in Section~\ref{sec:repair}.

\paragraph{Recursion tree of the selected column multiset.}
Recall the recursion tree defined in Section~\ref{sec:dp}. Starting with the accepted root entry, follow the stored tuples and choices in the recurrence to construct a rooted tree \(\mathcal T\):
\begin{itemize}
\item If an occurrence of a state is obtained by the recurrence for $\tau>K$, create a node \(v\), record its selected anchor column \(\alpha_v\), and create two children for the two selected child states.
\item If an occurrence of a state is reconstructed by a base case, create a leaf \(v\) and record its selected tuple of at most \(K\) column occurrences.
\end{itemize}
If the same DP table entry is used more than once, create a separate node on each use. This is what “expanded” means: \(\mathcal T\) records uses of states, rather than identifying equal states.
Each node with two children contributes one selected column occurrence. Each leaf contributes all occurrences in its base tuple. Together, these are exactly the occurrences in \(X\).

\paragraph{The anchor at each node.}
For a node $v$ of this recursion tree, denote the associated entry by $(c_v,\tau_v,\beta^{(v)})$. For a node \(v\) with two children, its anchor is the column occurrence selected in the recurrence. A leaf \(v\) corresponding to the base case stores the tuple \(X_v\) of at most \(K=32\) columns that was checked directly. Here choose one maximum-scale operation occurrence in its tuple as its anchor. The base-case condition guarantees that this operation has scale \(c_v\).
Write \(\alpha_v\) for the column of the matrix \(A\) corresponding to this designated occurrence. In either case,
\( \scal(\alpha_v)=c_v \).
Different nodes can have equal anchor columns. Their designated occurrences are nevertheless distinct.

\paragraph{The reconstruction graph node $a_v$ corresponding to an anchor.}
For the reconstruction
in Section~\ref{sec:repair}, create one operation node for each nonzero labeled
column occurrence contributed by the decomposition tree.
Zero-padding occurrences create no graph nodes. If the designated
anchor $\alpha_v$ is nonzero, let $a_v$ be the operation node
corresponding to that particular anchor occurrence. If
$\alpha_v=z=0$, leave $a_v$ undefined. In this case $c_v=a$, so $\Hard(c_v)=\Phys$. After defining local residuals below, Lemma~\ref{lem:residual} shows that all their coordinates at such a node are zero.

For example, for a column 
\(\alpha_v=e_u+e_w-e_{R(u+w)} \)
in $A$, \(a_v\) is a merge node with two input slots of types \(u\) and \(w\) and one output slot \(R(u+w)\). If two DP nodes select this same column, the reconstruction graph contains two distinct merge nodes representing their two occurrences.

\paragraph{Definition of the local residual vector.}
For each node $v$ of $\mathcal T$, let $e^{(v)}\in\mathbb Z^{\Phys}$ measure the difference between its full target vector and the sum of the contributions specified in its stored description. If $v$ has children $v_1,v_2$, define
\[
 e^{(v)}=\beta^{(v)}-\alpha_v-\beta^{(v_1)}-\beta^{(v_2)}.
\]
If $v$ is a leaf of the recursion tree with stored tuple $X_v$, define
\[
 e^{(v)}=\beta^{(v)}-AX_v.
\]
We call $e^{(v)}$ the local residual vector at $v$. Its coordinates can be positive, negative, or zero. The recurrence and the base-case test enforce the corresponding equalities for all rows in $\Hard(c_v)$, so only rows with $w_\rho<\eta c_v$ can have a nonzero local residual. At a node with two children the vector compares the targets of three entries and the selected anchor column, not the actual sums of all columns in the three subtrees. This distinction is essential: the actual sums may already differ from their targets.

The recurrence enforces $\tau_v=1+\tau_{v_1}+\tau_{v_2}$ at every internal node and uses exactly $\tau_v$ occurrences at every leaf. Thus the auxiliary row of ones has no violation. The residual vectors $e^{(v)}$ refer only to the scheduling rows of $A$.

\begin{lemma}[Local and total residual]\label{lem:residual}
For every node \(v\) of the recursion tree,
\[
 e^{(v)}_\rho\ne0\ \Longrightarrow\ w_\rho<\eta c_v,
 \qquad
 |e^{(v)}_\rho|\le E_{\max}=200.
 \label{eq:localsupport}\tag{17}
\]
In particular,
\[
 \sum_\rho|e^{(v)}_\rho|w_\rho
       \le1600q\eta c_v.
 \label{eq:localbudget}\tag{18}
\]
The total residual satisfies
\[
 b-AX=\sum_v e^{(v)}=:\Err.
 \label{eq:telescoping}\tag{19}
\]
\end{lemma}
\begin{proof}
The idea is to bound the violation of each constraint by comparing the target vectors with the reference values at their depths. We then apply the row-weight estimate~\eqref{eq:density} and sum over the recursion tree.
Let \(v\) be a decomposition node at depth \(t\), with scale \(c_v\) and target \(\beta^{(v)}\). Recall that every coordinate of its target is within \(12\) of
\(z_\rho^{(t)}:=\frac{b_\rho}{2^t}
\). This includes rows above \(c_v\): their target is \(0\), and the state-admission test permits them only when \(z_\rho^{(t)}\le12\). For unenforced rows the target is \(\lfloor z_\rho^{(t)}\rfloor\), which is even closer than the bound above using 
\(
0\le z_\rho^{(t)}-\lfloor z_\rho^{(t)}\rfloor<1
\).

For an internal node, the program checked
\[
\beta^{(v)}_\rho
=(\alpha_v)_\rho
+\beta^{(v_1)}_\rho+\beta^{(v_2)}_\rho
\]on every row with \(w_\rho\ge\eta c_v\). This is precisely \(e^{(v)}_\rho=0\) on those rows. At a base leaf it checked \((AX_v)_\rho=\beta^{(v)}_\rho\) on the same rows. Consequently, in either case,
\(
e^{(v)}_\rho\ne0\ \Longrightarrow\ w_\rho<\eta c_v.
\)
The rest of the proof bounds how large a residual in an unenforced row can be.

\noindent{\bf Case 1: Bound at a node with two children.} Write each 
target as its reference value plus an error:
\[
\begin{aligned}
\beta^{(v)}_\rho
  &=\frac{b_\rho}{2^t}+d_\rho,\\
\beta^{(v_1)}_\rho
  &=\frac{b_\rho}{2^{t+1}}+d^{(1)}_\rho,\\
\beta^{(v_2)}_\rho
  &=\frac{b_\rho}{2^{t+1}}+d^{(2)}_\rho,
\end{aligned}
\qquad
|d_\rho|,|d^{(1)}_\rho|,|d^{(2)}_\rho|\le12.
\]Substitute these expressions into the residual definition:
\[
\begin{aligned}
e^{(v)}_\rho
&=\beta^{(v)}_\rho-(\alpha_v)_\rho
  -\beta^{(v_1)}_\rho-\beta^{(v_2)}_\rho\\
&=\underbrace{\left(
\frac{b_\rho}{2^t}
-\frac{b_\rho}{2^{t+1}}
-\frac{b_\rho}{2^{t+1}}\right)}_{=\,0}
+d_\rho-d^{(1)}_\rho-d^{(2)}_\rho-(\alpha_v)_\rho.
\end{aligned}
\]Every column of \(A\) has entries of magnitude at most \(2\). Hence
\[
|e^{(v)}_\rho|
\le12+12+12+2=38
\tag{A}\label{eq:local-internal}
\] at internal nodes. The reference values cancel exactly; this is why the estimate does not grow with \(b_\rho\).

\paragraph{\bf Case 2: Bound at a leaf of the recursion tree.} Here \(X_v\) is a tuple of exactly \(\tau\le32\) columns, and
\(
e^{(v)}_\rho=\beta^{(v)}_\rho-(AX_v)_\rho
\). Residuals on enforced rows are zero by the base test. 
On an unenforced row,
\(\beta^{(v)}_\rho=\lfloor b_\rho/2^t\rfloor\). To bound that floor, use two conditions from Section~\ref{sec:dp}:
\[
b_\rho\le\|b\|_\infty\le N,
\qquad
\left|\tau-\frac N{2^t}\right|\le12.
\]They imply
\[
0\le\frac{b_\rho}{2^t}
\le\frac{N}{2^t}
\le\tau+12
\le32+12=44.
\tag{B}\label{eq:leaf-target}
\]
Thus \(|\beta^{(v)}_\rho|\le44\). Each of the at most \(32\) tuple columns contributes a coordinate of magnitude at most \(2\), so
\(
|(AX_v)_\rho|\le 2\tau\le64
\). By the triangle inequality,
\[
|e^{(v)}_\rho|\le44+64=108
\tag{C}\label{eq:local-leaf}
\]
at base leaves. Combining~\eqref{eq:local-internal} and~\eqref{eq:local-leaf}, the uniform choice \(E_{\max}=200\) safely bounds all local residual coordinates. Estimate~\eqref{eq:leaf-target} follows from $|\tau-N/2^t|\le\RRad$ and the identity $\|b\|_1=N$, so no additional preliminary check is needed.

In the following we calculate the weighted local error and afterwards discuss how the local residuals sum up to $b-AX$.

\paragraph{Weighted local error.} Inequalities~\eqref{eq:local-internal} and~\eqref{eq:local-leaf} give
\[
\sum_\rho |e^{(v)}_\rho|w_\rho
\le200\sum_{\rho:\,w_\rho<\eta c_v}w_\rho.
\]
Recall that $w_\rho$ is the rounded size or machine capacity associated with row $\rho$. Applying inequality~\eqref{eq:density} of Lemma~\ref{lem:density} with $z=\eta c_v$, we obtain
\[
 \sum_{\rho\in\mathcal P:\,w_\rho<\eta c_v}w_\rho\le 8q\eta c_v.
\]
Therefore
\[
\sum_\rho |e^{(v)}_\rho|w_\rho
\le1600q\eta c_v,
\]
which proves \eqref{eq:localbudget}.
This bound will be used in Section~\ref{sec:repair} to limit the additional work assigned to the tree containing the anchor of node $v$.

\paragraph{Why the local residuals sum to \(b-AX\)?} It helps to see the cancellation for a root \(r\) with two base children \(v_1,v_2\):
\[
\begin{aligned}
e^{(r)}+e^{(v_1)}+e^{(v_2)}
={}&\bigl(\beta^{(r)}-\alpha_r
          -\beta^{(v_1)}-\beta^{(v_2)}\bigr)\\
&+\bigl(\beta^{(v_1)}-AX_{v_1}\bigr)
 +\bigl(\beta^{(v_2)}-AX_{v_2}\bigr)\\
={}&\beta^{(r)}
 -A\bigl(\{\alpha_r\}\dot\cup X_{v_1}\dot\cup X_{v_2}\bigr).
\end{aligned}
\]Both child targets cancel. In a larger tree, every nonroot target cancels in the same way: once positively in its own residual and once negatively in its parent’s residual. The root target is \(b\), and the anchors at nodes with two children and all selected column occurrences at leaves together comprise exactly \(X\). Thus
\( \sum_v e^{(v)}=b-AX
 \), proving equation \eqref{eq:telescoping}.
\end{proof}

\begin{remark}
The fixed number $N=B$ of column occurrences gives $\|b\|_\infty\le N$ by~\eqref{eq:Ncheck}. Together with the bound $|\tau-N/2^t|\le\RRad$ and $\tau\le32$ at a base state, this bounds every target on an unenforced row at a leaf by 44 and every base residual coordinate by 108. We retain the uniform bound $E_{\max}=200$ to avoid changing the later repair constants.
\end{remark}

\section{Reconstruction of a schedule from the selected columns}
\label{sec:repair}

This section proves that every accepted root entry yields a schedule of the non-tiny jobs with makespan at most \((1+22\delta)T\), even when the proposed makespan $T$ is below the optimum. Recall that $\Err=b-AX$ is the total residual vector, where $X$ is the multiset of selected column occurrences. We use the local residual vectors of Section~\ref{sec:errors} to bound the additional work assigned to the machines.
The proof has two stages. First it connects the selected operations into a forest by matching input and output slots of equal types. Additional nodes are introduced if the numbers of these slots differ. Then it assigns the jobs in each tree not yet assigned to a machine, using the anchor occurrences and the local residual vectors to determine their destinations. The trees of the initial forest are kept distinct from the recursion tree of the DP.

\subsection{Constructing a forest by matching input and output slots}\label{sec:slots}
Recall that an object type is a rounded size $v\in G$ and that an input (respectively output) slot requires (respectively supplies) one object of that size. A real leaf represents an original job, while a fictitious leaf supplies an object of a prescribed rounded size but has zero original work (Section~\ref{sec:lemmas}). As in Corollary~\ref{cor:exact}, we keep separate slots even when their types coincide.

Construct for each original non-tiny job a job node in a reconstruction graph with one output slot of its rounded type in $G$. A selected merge \(u,v\to w\) gets a merge node that has two demanded input slots, of types \(u\) and \(v\), and an output slot of type \(w\). For a selected root assignment with job type $v \in G$ and capacity $C$ (such that $v \le C$) we use a node with one demanded input slot for job type $v$.  An empty-machine operation has no input slot.

For each object type $v\in G$, let $S_v$ be the number of output slots of that type, including the $b_{(\mathrm J,v)}$ outputs of original jobs, and let $D_v$ be the number of input slots of that type. Let $S_v^{\mathrm{merge}}$ be the number of outputs of type $v$ supplied by selected merges. Thus $S_v=b_{(\mathrm J,v)}+S_v^{\mathrm{merge}}$. The signs in the columns of $A$ imply
\[
 (AX)_{(\mathrm J,v)}=D_v-S_v^{\mathrm{merge}}
 =b_{(\mathrm J,v)}+D_v-S_v.
\]
Consequently,
\[
 S_v-D_v=b_{(\mathrm J,v)}-(AX)_{(\mathrm J,v)}=\Err_{(\mathrm J,v)}.
\]
For brevity we write $b_v$, $(AX)_v$ and $\Err_v$ for these job-row coordinates, as in Section~\ref{sec:grid}.

If $S_v<D_v$, add $D_v-S_v$ fictitious leaves of type $v$, each with one output slot and zero original work. There are then exactly enough outputs to match all the inputs of that type. If $S_v>D_v$, introduce $S_v-D_v=\Err_v$ additional nodes, each having one input slot of type $v$ and no output slot. We call each such node an additional root. It has no machine-capacity label, and the tree ending at it is not yet assigned to a machine. The additional input slots are included in the matching below. If the two original numbers are equal, no new node is necessary.

After these modifications, the numbers of input and output slots agree for every object type. Match the output slots bijectively to the input slots of the same type. For each matched pair, draw an arc \((u,v)\) from the node producing the output to the node containing the input. Distinct slots are matched separately, including the two input slots of a merge with equal input types. Every original-job, fictitious-leaf, or merge node has exactly one outgoing arc; root-assignment, empty-machine, and additional-root nodes have none. Directed cycles are impossible: a cycle would consist entirely of merge nodes, but object weights increase strictly through every merge. Each weakly connected component therefore has exactly one node without an outgoing arc and, after forgetting orientations, is a tree. Indeed, following outgoing arcs reaches such a node, and adjacent nodes reach the same terminal node; consequently a component with \(k\) nodes has exactly \(k-1\) edges. We thus obtain a forest of directed trees, with arcs pointing toward their roots.

Define the weight $W_Q$ of each tree $Q$ (also called its nominal weight, to distinguish it from its actual work) as follows: its root capacity if it ends at a root-assignment or empty-machine operation, and its root input type if it ends at an additional root. Its original total job work is at most \(W_Q\). To prove this, proceed from the leaves toward the root. A real leaf carries work \(p_j\le R(p_j)\), a fictitious leaf carries zero work, and a merge of input weights \(u,v\) has output weight \(R(u+v)\ge u+v\). A root-assignment operation has capacity at least its input weight, while an additional root preserves its input weight. Every original non-tiny job belongs to exactly one of these trees.

Next we handle the machine rows. Recall that $m_C$ is the number of retained machines with rounded capacity $C$; their indices are stored in the list for capacity class $C$. Here $\Err_C$ denotes the coordinate of the machine-capacity row $(\mathrm M,C)$. The selected root and empty-machine columns give
\[
(AX)_C=m_C-\mathcal E_C.
\]
Match as many trees ending at machine-assignment or empty-machine nodes of capacity $C$ as possible to distinct retained machines of that capacity. If $\Err_C<0$, exactly $-\Err_C$ such trees remain unassigned. If $\Err_C>0$, exactly $\Err_C$ retained machines of that capacity remain unused. After this step, every tree, together with its real jobs, is either assigned to an actual machine or remains unassigned. Every original non-tiny job belongs to exactly one tree of the forest.

We next illustrate the reconstruction by matching slots for the jobs and machines from Example~\ref{ex:exact-merge}. We deliberately select a multiset of columns whose sum violates some of the constraints for rounded sizes, so that the example requires both fictitious leaves and additional roots.
The example demonstrates the combinatorial
construction independently of the dynamic
program's acceptance conditions.

\begin{example}[Slot matching and reconstruction
for a multiset of columns violating some constraints]
\label{ex:slot-matching}

We continue with the six jobs and three machines
from Example~\ref{ex:exact-merge}. Recall that
\[
T=1,\qquad q=200,\qquad \delta=1/200,
\]
and that the rounded job sizes are
\[
32,\quad48,\quad96,\quad64,\quad80,\quad192.
\]
The machine speeds and rounded capacities are
\[
\begin{array}{c|c|c}
\text{Machine}&s_i&C_i\\ \hline
1&200&218.24\\
2&400&436.48\\
3&600&655.36
\end{array}
\]

\paragraph{A multiset of selected columns.}
Consider the following four merge operations:
\[
\begin{aligned}
\alpha_1&=2e_{32}-e_{64},&
\alpha_2&=2e_{64}-e_{128},\\
\beta_1&=e_{80}+e_{96}-e_{176},&
\beta_2&=e_{160}+e_{192}-e_{352}.
\end{aligned}
\]
All four operations are valid columns of the
merge matrix: their output weights equal the
sum of their input weights and belong to the
grid.

Select two root-assignment operations and
one empty-machine operation:
\[
r_1=e_{176}+e_{C_1},\qquad
r_2=e_{352}+e_{C_2},\qquad
z_3=e_{C_3}.
\]
Here $176\le C_1$ and $352\le C_2$.
Let
\[
X=\{\alpha_1,\alpha_2,\beta_1,\beta_2,
      r_1,r_2,z_3\}.
\]

The object and machine right-hand sides are
\[
\begin{aligned}
b={}&e_{32}+e_{48}+e_{96}
     +e_{64}+e_{80}+e_{192}\\
   &+e_{C_1}+e_{C_2}+e_{C_3}.
\end{aligned}
\]
By summing the selected columns, we obtain
\[
\begin{aligned}
AX={}&2e_{32}+e_{64}-e_{128}
       +e_{80}+e_{96}\\
    &+e_{160}+e_{192}
       +e_{C_1}+e_{C_2}+e_{C_3}.
\end{aligned}
\]
In this example write $E$ for the total residual vector $\Err$. Consequently,
\[
\boxed{
E=b-AX=-e_{32}+e_{48}+e_{128}-e_{160}.
}
\]

The nonzero object-row residuals are:

\[
\begin{array}{c|r|r|r}
\text{Object type }v&
b_v&(AX)_v&E_v\\ \hline
32 &1&2&-1\\
48 &1&0&+1\\
128&0&-1&+1\\
160&0&1&-1
\end{array}
\]

Every machine-capacity equation is satisfied
exactly. Notice that $|X|=7$, whereas
$n_L+m_{\mathrm{ret}}=9$. If one considers the padded
cardinality used by the dynamic program,
two zero-column occurrences must be added.
They have no effect on the reconstruction.

This example illustrates the matching of input and output slots and the assignment of the remaining trees to machines for a prescribed multiset of columns violating some constraints. It cannot be obtained from an accepted root entry of the DP: here $a=1$, $U=655.36$, $q=200$, and $\eta U=U/(10000q^2H)<1$ (since $H=g+1\ge1$). Thus every row weight is at least $a>\eta U$, so every linear equality constraint is enforced at the root entry. Since $AX\ne b$, even after padding with zero columns, this multiset cannot be represented by an accepted root entry. The complete example in Section~\ref{sec:full-example} illustrates an accepted root entry with nonzero violations.

\paragraph{Input and output slots.}
Create one node for each original job, each
selected merge, and each selected root or
empty-machine operation.

Every original job has one output slot of
its rounded type. A merge operation has
two input slots and one output slot.
A root-assignment operation has one input
slot, whereas an empty-machine operation
has none.

The selected operations have the following
slots:

\[
\begin{array}{c|c|c|c}
\text{Node}&
\text{Input types}&
\text{Output type}&
\text{Capacity}\\ \hline
\alpha_1&32,32&64&--\\
\alpha_2&64,64&128&--\\
\beta_1&80,96&176&--\\
\beta_2&160,192&352&--\\
r_1&176&--&C_1\\
r_2&352&--&C_2\\
z_3&--&--&C_3
\end{array}
\]

For an object type $v$, let $S_v$ denote
the number of available output slots,
including original-job outputs and merge
outputs, and let $D_v$ denote the number
of demanded input slots.

As shown in Section~\ref{sec:slots},
\[
S_v-D_v=b_v-(AX)_v=E_v.
\]
The four nonzero discrepancies lead to
the following modifications:

\[
\begin{array}{c|r|r|l}
v&S_v&D_v&\text{Action}\\ \hline
32 &1&2&
 \text{Add fictitious leaf }f_{32}\\
48 &1&0&
 \text{Add additional root }d_{48}\\
128&1&0&
 \text{Add additional root }d_{128}\\
160&0&1&
 \text{Add fictitious leaf }f_{160}
\end{array}
\]

A fictitious leaf supplies one output slot when there are fewer output slots than input slots of its type; it represents no original processing requirement. An additional root supplies one input slot when there are more output slots than input slots of its type. Its tree is not yet assigned to a machine.

All other object types already have
equal numbers of input and output slots.

\paragraph{Matching equal types.}
After inserting the two fictitious leaves
and two additional roots, we match every
output slot to an input slot of the same
type.

One possible matching is given below.
When a merge has two equal input types,
the two input slots are distinguished.

\[
\begin{array}{c|c|r}
\text{Producer}&\text{Consumer}&
\text{Type}\\ \hline
j_1&\alpha_1\text{ (input 1)}&32\\
f_{32}&\alpha_1\text{ (input 2)}&32\\
\alpha_1&\alpha_2\text{ (input 1)}&64\\
j_4&\alpha_2\text{ (input 2)}&64\\
\alpha_2&d_{128}&128\\
j_2&d_{48}&48\\
j_5&\beta_1\text{ (input 1)}&80\\
j_3&\beta_1\text{ (input 2)}&96\\
\beta_1&r_1&176\\
f_{160}&\beta_2\text{ (input 1)}&160\\
j_6&\beta_2\text{ (input 2)}&192\\
\beta_2&r_2&352
\end{array}
\]

Originally, there are ten output slots
(six job outputs and four merge outputs)
and ten demanded input slots
(eight merge inputs and two root inputs).
The two fictitious leaves introduce two
additional outputs, while the artificial
roots introduce two additional inputs.
Thus all twelve output slots are matched
bijectively to the twelve input slots.

\paragraph{The resulting forest.}
Direct every matching edge from the
producer toward the consumer.
Each job or merge node has exactly
one outgoing edge. Root-assignment,
empty-machine, and artificial-root nodes
have no outgoing edges.

Since object weights strictly increase
through merges, directed cycles are
impossible. Hence the matching produces
a forest of five components: two unassigned trees and three machine components.

Figure~\ref{fig:slot-matching-reconstruction}
illustrates the resulting forest.
Solid arrows represent slot matches.
The dashed arrows indicate a possible
subsequent assignment of the unassigned
trees to the empty third machine;
they are not slot matches.

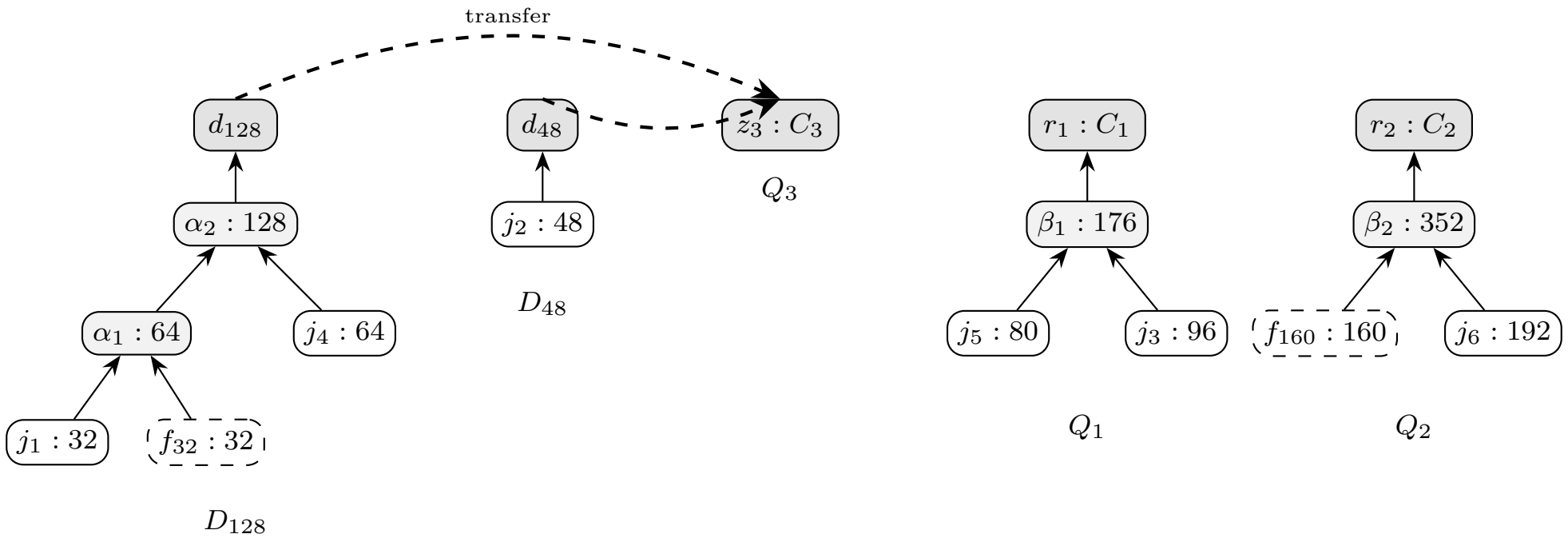
\begin{figure}[htbp]
\centering
\begin{tikzpicture}[
  >=Stealth,
  scale=0.82,
  transform shape,
  every node/.style={font=\scriptsize},
  op/.style={
    draw,rounded corners,
    fill=gray!10,
    inner sep=3pt
  },
  job/.style={
    draw,rounded corners,
    inner sep=3pt
  },
  fict/.style={
    draw,dashed,rounded corners,
    inner sep=3pt
  },
  root/.style={
    draw,rounded corners,
    fill=gray!22,
    inner sep=4pt
  },
  edge/.style={->,thin},
  repair/.style={
    ->,dashed,thick,
    bend left=18
  }
]

\node[root] (d128) at (-5.5,4.2)
 {$d_{128}$};
\node[op] (a2) at (-5.5,3.2)
 {$\alpha_2:128$};
\node[op] (a1) at (-6.5,2.1)
 {$\alpha_1:64$};
\node[job] (j4) at (-4.4,2.1)
 {$j_4:64$};
\node[job] (j1) at (-7.3,1)
 {$j_1:32$};
\node[fict] (f32) at (-5.8,1)
 {$f_{32}:32$};

\draw[edge] (j1) -- (a1);
\draw[edge] (f32) -- (a1);
\draw[edge] (a1) -- (a2);
\draw[edge] (j4) -- (a2);
\draw[edge] (a2) -- (d128);

\node[root] (d48) at (-2.4,4.2)
 {$d_{48}$};
\node[job] (j2) at (-2.4,3.2)
 {$j_2:48$};
\draw[edge] (j2) -- (d48);

\node[root] (z3) at (0,4.2)
 {$z_3:C_3$};

\node[root] (r1) at (3.1,4.2)
 {$r_1:C_1$};
\node[op] (b1) at (3.1,3.2)
 {$\beta_1:176$};
\node[job] (j5) at (2.2,2.1)
 {$j_5:80$};
\node[job] (j3) at (4,2.1)
 {$j_3:96$};

\draw[edge] (j5) -- (b1);
\draw[edge] (j3) -- (b1);
\draw[edge] (b1) -- (r1);

\node[root] (r2) at (6.4,4.2)
 {$r_2:C_2$};
\node[op] (b2) at (6.4,3.2)
 {$\beta_2:352$};
\node[fict] (f160) at (5.5,2.1)
 {$f_{160}:160$};
\node[job] (j6) at (7.3,2.1)
 {$j_6:192$};

\draw[edge] (f160) -- (b2);
\draw[edge] (j6) -- (b2);
\draw[edge] (b2) -- (r2);

\draw[repair]
 (d128.north) to[bend left=23]
 node[above,font=\tiny] {transfer}
 (z3.north);

\draw[repair]
 (d48.north) to[bend right=24]
 (z3.north);

\node at (-5.5,0.2) {$D_{128}$};
\node at (-2.4,2.4) {$D_{48}$};
\node at (0,3.55) {$Q_3$};
\node at (3.1,1.15) {$Q_1$};
\node at (6.4,1.15) {$Q_2$};

\end{tikzpicture}

\caption{Slot matching for the prescribed
multiset of columns violating some constraints. Solid arcs
represent matches between equal object types.
Dashed boxes are fictitious leaves carrying
zero work. Dashed arrows indicate a possible
reassignment of unassigned trees to
the unused third machine.}
\label{fig:slot-matching-reconstruction}
\end{figure}

\paragraph{Components and their nominal weights.}
Let $W_Q$ denote the weight of the root
of tree $Q$ and $\operatorname{own}(Q)$
the total original processing requirement
of its real job leaves.

The five trees are:

\[
\begin{array}{c|r|l|r}
\text{Tree}&W_Q&
\text{Original jobs}&\operatorname{own}(Q)\\ \hline
D_{128}&128&j_1,j_4&95.98\\
D_{48}&48&j_2&47.99\\
Q_1&218.24&j_3,j_5&175.98\\
Q_2&436.48&j_6&191.99\\
Q_3&655.36&\text{none}&0
\end{array}
\]

For every component $Q$, its original
job work is bounded by its nominal
root weight:
\[
\operatorname{own}(Q)\le W_Q.
\]
This follows directly from the
parent-weight inequalities of the
merge operations.

\paragraph{Assignment of the remaining trees.}
The initial forest has three trees
ending at machine operations. They can
be assigned to the three actual machines:
$Q_i$ is associated with machine $i$.

The two trees $D_{128}$ and $D_{48}$
are initially unassigned. In this small
example, we can simply move their original
jobs to machine~3, which is empty.

This is a direct reassignment justified
by its explicitly computed load.
It is not an application of Claim~\ref{repair:pointer}:
as explained above, this multiset cannot be represented by an accepted root entry of the DP. The assignments here are justified solely by the numerical loads.

After reassignment, machine~3 receives
jobs $j_1,j_2,j_4$, machine~1 receives
jobs $j_3,j_5$, and machine~2 receives
job $j_6$.

The resulting work values are
\[
\begin{aligned}
W_1^{\mathrm{final}}
 &=95.99+79.99=175.98,\\
W_2^{\mathrm{final}}
 &=191.99,\\
W_3^{\mathrm{final}}
 &=31.99+47.99+63.99=143.97.
\end{aligned}
\]
Consequently, the makespan is
\[
\begin{aligned}
C_{\max}
&=\max\left\{
\frac{175.98}{200},
\frac{191.99}{400},
\frac{143.97}{600}
\right\}\\
&=\max\{0.8799,0.479975,0.23995\}\\
&=0.8799<T.
\end{aligned}
\]

\paragraph{Interpretation.}
The example illustrates three important properties of the reconstruction procedure.

First, if the sum of the selected columns of $A$ does not satisfy all linear equality constraints, the numbers of input and output slots of a given type may differ. If there are fewer output slots than input slots, we introduce fictitious leaves with output slots of that type. If there are more output slots than input slots, we introduce additional roots with input slots of that type. The trees ending at these additional roots are not yet assigned to machines.

Second, a tree not yet assigned to a machine may contain several original jobs and merge operations. For example, $D_{128}$ contains the original jobs $j_1$ and $j_4$, the operations corresponding to $\alpha_1$ and $\alpha_2$, and a fictitious leaf of type 32.

Third, matching input and output slots constructs an initial forest. Some trees are then assigned to machines of the corresponding rounded capacities, while other trees still have to be assigned to machines. For an arbitrary multiset of columns, there is no guarantee that the latter trees can be assigned without substantially increasing the makespan. For a multiset represented by an accepted root entry of the DP, however, we can use the bounds on the local violations established in Section~\ref{sec:errors}.

In the following analysis, each unassigned tree is associated with a local violation at a node of the DP recursion tree. Recall that the anchor of that node is a distinguished selected column occurrence of maximum scale among the occurrences represented by its table entry. We introduce a directed edge from the unassigned tree to the tree containing the operation corresponding to that anchor. We prove that the weights of the trees increase strictly along these edges, so that each unassigned tree can be associated with an actual machine. We also bound the total additional processing requirement assigned to each machine.

\end{example}

\subsection{Assigning the remaining trees to machines}
Recall that an anchor is a distinguished selected column occurrence of maximum scale in a DP entry. In the reconstruction graph, every nonzero selected occurrence corresponds to exactly one operation node. The argument below uses this correspondence to associate an unassigned tree with the tree containing the anchor of the DP node that supplied a violation of the appropriate constraint. 
The construction has two separate steps:
\begin{enumerate}
\item Associate each unassigned tree with a local violation of a linear constraint at a node of the DP recursion tree.
\item Use the anchor of that node to define a directed edge and determine the final machine assignment.
\end{enumerate}

Let \( \mathcal Q=\{Q_1,\ldots,Q_s\} \)
be the initial trees that we obtained above. 
Each initial tree \(Q\) has a unique root \(s_Q\), which is either:
(a) a selected root operation, 
(b) a selected empty-machine operation, or
(c) an additional root.
Define
$$
W_Q=
\begin{cases}
C,&s_Q\text{ is a root or empty operation of capacity class }C,\\
u,&s_Q\text{ is an additional root with input slot of type }u.
\end{cases}
$$
For each tree $Q$, define its set of original jobs and its real work:
\[ J(Q)=\{j:j\text{ is an original job node in }Q\},
\qquad
\operatorname{own}(Q)=\sum_{j\in J(Q)}p_j. \]
Clearly, every original non-tiny job belongs to exactly one initial tree $Q$, and
\( \operatorname{own}(Q)\le W_Q \).

For each class \(C\), let \(\mathcal Q_C\) contain the initial trees ending at selected root or empty operations of class \(C\). Then
\(|\mathcal Q_C|=(AX)_C=m_C- \mathcal E_C.\)
Use the matching to actual machines already constructed in Section~\ref{sec:slots}. Let \(\mathcal A\subseteq\mathcal Q\) be the assigned trees, and define the injective map
\( \sigma:\mathcal A\longrightarrow\{1,\ldots,m_{\mathrm{ret}}\}. \)
It satisfies
\( W_Q=C_{\sigma(Q)}. \)
Initially assign every job in \(J(Q)\), \(Q\in\mathcal A\), to machine \(\sigma(Q)\). 
Reading the tree backward from its root identifies these jobs.
Let \(\mathcal D=\mathcal Q\setminus\mathcal A
\) be the set of unassigned trees. It consists of the trees ending at additional roots and the trees ending at machine-assignment or empty-machine nodes that could not be matched to retained machines. 


The next step is to describe the relation between a DP node and an initial tree.
Let $\mathcal T$ be the expanded DP recursion tree, with vertex set $V(\mathcal T)$, and put
\(
V^*=\{v\in V(\mathcal T):e^{(v)}\ne0\}.
\)
For a node in $V^*$ we define a map $h$ to the initial reconstruction tree containing the operation node of its anchor.

For every $v\in V^*$, Lemma~\ref{lem:residual} provides a scheduling row $\rho$
such that
\[
a\le w_\rho<\eta c_v.
\]
Consequently, $c_v>a/\eta>a$.
Since the auxiliary zero column has scale~$a$, the designated
anchor $\alpha_v$ is nonzero and corresponds to an operation
node $a_v$ in the reconstruction forest.

For $v\in V^*$, define $h(v)$ to be the unique initial tree
containing $a_v$.
Nodes outside $V^*$ have zero local residual vector, so we need not define $h$ for them. In particular, a node whose designated anchor is the
zero column has scale~$a$, so all rows are enforced and
its local residual is zero.

\begin{claim} The map \(h\) is well defined, and for $v \in V^*$ we have
\[
c_v\le W_{h(v)}.
\] 
\label{well-defined-h}
\end{claim}
\begin{proof} The claim links the scale of the DP entry to the weight of the initial tree used for repair. Each selected occurrence $\alpha_v$ corresponding to a node $a_v$ belongs to exactly one initial tree. The anchor has scale \(c_v\), and every operation’s scale is at most its tree’s root weight.
\end{proof}

Several DP nodes may have anchors in the same initial tree. Conversely, the operation occurrences in one DP subtree may lie in several initial trees. The DP decomposition partitions operation occurrences; it does not partition the jobs by machine.
Thus \(h(v)\) concerns the anchor of \(v\), not every operation below \(v\) in the DP tree.

By~\eqref{eq:telescoping}, the total residual in row $\rho$ is
\[
 \Err_\rho=\sum_{v\in V(\mathcal T)}e_\rho^{(v)}.
\]
For a row $\rho$ and a node $v$ with $e_\rho^{(v)}\ne0$, we introduce $|e_\rho^{(v)}|$ labels $(\rho,v,j)$, where $1\le j\le |e_\rho^{(v)}|$. Each label has the sign of $e_\rho^{(v)}$. We call such a label a residual unit; it represents one unit of the integer violation in that row at that node. Each label may be used at most once. Section~\ref{sec:reconstruction-size} explains how to select the required labels without explicitly creating them all.

For each unassigned tree $D\in\mathcal D$, define a row index $\rho(D)$ as follows. Here a machine node means a machine-assignment or empty-machine node.
\[
 \rho(D)=\begin{cases}
 (\mathrm J,u),&\text{if the root of $D$ is an additional root of type $u$},\\
 (\mathrm M,C),&\text{if $D$ ends at a machine node of capacity $C$}.
 \end{cases}
\]
By the definition of the weight $W_D$, in both cases $w_{\rho(D)}=W_D$. In the first case choose an unused positive residual unit in row $\rho(D)$; in the second case choose an unused negative residual unit in that row. Let $v(D)$ denote the node of the DP recursion tree specified by the chosen label. The next claim proves that these choices can be made for every unassigned tree.

\begin{claim}\label{claim:residual-association} These associations can be made without using any residual unit twice.
\end{claim}
\begin{proof} 
Recall that
\(
\Err_\rho=b_\rho-(AX)_\rho
       =\sum_{v\in V(\mathcal T)}e_\rho^{(v)}
\). For a fixed row \(\rho\), define
\( P_\rho=\sum_v\max\{e_\rho^{(v)},0\},
\qquad M_\rho=\sum_v\max\{-e_\rho^{(v)},0\}
\).
These are the numbers of positive and negative local residual units in row $\rho$, respectively. Therefore
\( \Err_\rho=P_\rho-M_\rho \).
For a row $\rho=(\mathrm J,u)$ associated with a rounded size $u$, we have $\Err_\rho=S_u-D_u$. If $\Err_\rho>0$, the forest construction creates exactly $\Err_\rho$ additional roots of type $u$, and hence that many unassigned trees. Since
\( P_\rho=\Err_\rho+M_\rho\ge \Err_\rho \),
we can associate each such tree with a distinct positive local residual unit. 
For example, if three DP nodes have residuals
\[
e_\rho^{(v_1)}=5,\qquad
e_\rho^{(v_2)}=-3,\qquad
e_\rho^{(v_3)}=2,
\]
then \(\Err_\rho=4\). We need to associate four unassigned trees, and there are seven positive units available. The three negative units reduce the total residual to four, but seven positive units are still available for the four associations.

For a machine-capacity row $(\mathrm M,C)$, use the shorthand $\Err_C=\Err_{(\mathrm M,C)}$, and similarly for $P_C$ and $M_C$. The sign is reversed. Here
\( \Err_C=m_C-(AX)_C. \)
If there are too many selected machine operations, then \(\Err_C<0\), and exactly \(-\Err_C\) machine trees remain unassigned. We associate them with distinct negative local residual units because
\(
M_C=-\Err_C+P_C\ge -\Err_C\).
\end{proof}

For each unassigned tree $D\in\mathcal D$, the chosen label satisfies $e^{(v(D))}_{\rho(D)}\ne0$. Thus $v(D)\in V^*$, and $h(v(D))$ is defined. Recall that $h(v)$ is the initial tree containing the operation node $a_v$ corresponding to the anchor at node $v$ of the DP recursion tree. Define
\[
 \pi(D)=h(v(D)).
\]
Add a directed edge $D\longrightarrow\pi(D)$ between the two initial trees. We call this a repair edge: it specifies the next tree on the path used to determine the final machine for the jobs of $D$. In the reconstruction graph this edge corresponds to the arc $(s_D,a_{v(D)})$, from the root of $D$ to the operation node of the chosen anchor. These arcs specify assignments of jobs, not additional merge operations, and they are not columns of $A$.

\begin{claim} Every repair edge goes to an initial tree of strictly larger weight:
\[
W_D<\eta c_{v(D)}
\le\eta W_{\pi(D)}
<W_{\pi(D)}.
\]
\label{repair:pointer}
\end{claim}
\begin{proof}
Fix an unassigned tree $D$. By the definition of $\rho(D)$, the weight of the row associated with $D$ is $W_D$. The chosen residual unit belongs to node $v(D)$ and satisfies $e_{\rho(D)}^{(v(D))}\ne0$. Inequality~\eqref{eq:localsupport} of Lemma~\ref{lem:residual} therefore gives
\[
 W_D=w_{\rho(D)}<\eta c_{v(D)}.
\]
By Claim~\ref{well-defined-h}, the scale $c_{v(D)}$ of the anchor is at most the weight of the initial tree containing that anchor. Since $\pi(D)=h(v(D))$, we obtain $c_{v(D)}\le W_{\pi(D)}$. Multiplying by $\eta>0$ and using $0<\eta<1$ and $W_{\pi(D)}>0$ gives
\[
 W_D<\eta c_{v(D)}\le\eta W_{\pi(D)}<W_{\pi(D)},
\]
as claimed.

\end{proof}

Consequently, the directed graph whose vertices are the initial trees and whose edges are the repair edges has no directed cycle. Each unassigned tree has exactly one outgoing edge, and each assigned tree has none. Since the graph is finite, every maximal directed path obtained by following the outgoing edges ends at an assigned tree. For each initial tree $Q$, let $\operatorname{dest}(Q)$ denote this assigned tree, with $\operatorname{dest}(Q)=Q$ if $Q$ is already assigned. Recall that $J(Q)$ consists of the original jobs in tree $Q$. Assign every job $j\in J(Q)$ directly to machine $\sigma(\operatorname{dest}(Q))$.

It remains to bound the total original processing requirement assigned to each machine by following these directed paths. For an initial tree \(Q\in\mathcal Q\), define
\[
\mathcal B(Q)=
\{Q'\in\mathcal Q:\text{the directed path from }Q'\text{ contains }Q\}.
\]
We include the starting tree itself in this path, so \(Q\in\mathcal B(Q)\). Define
\(
F(Q)=\sum_{Q'\in\mathcal B(Q)}\operatorname{own}(Q')
\)
where $\operatorname{own}(Q')$ is the total processing requirement of the original jobs in tree $Q'$. The sets of trees reaching distinct immediate predecessors of $Q$ are disjoint, as the following argument shows.

Every tree has at most one outgoing repair edge, and directed cycles are impossible by Claim~\ref{repair:pointer}. 
Therefore
\[
\mathcal B(Q)=\{Q\}\;\dot\cup\!
 \bigcup_{D:\,\pi(D)=Q}\mathcal B(D).
\]
The union is disjoint because a directed path reaching \(Q\) has a unique immediate predecessor of \(Q\). Consequently,
\[
F(Q)=\operatorname{own}(Q)
     +\sum_{D:\,\pi(D)=Q}F(D).
\]
If \(Q\) is assigned to an actual machine, \(F(Q)\) is exactly the work ultimately assigned to that machine. The next lemma bounds this quantity using a parameter $\theta$ defined in its statement.

\begin{lemma}[Accumulated repair cost]\label{lem:repair}
Define
\[
 \theta=1600q\eta H=\frac{4}{25}\delta<\delta.
 \label{eq:theta}\tag{22}
\]
For every initial tree \(Q\) of nominal weight \(W_Q\),
\(F(Q)\le W_Q/(1-\theta)\).
After assigning each non-tiny job to the terminal machine of its
directed path in the graph of initial trees, each actual machine receives 
work at most
\(C_i/(1-\theta)\).
\end{lemma}
\begin{proof}
The proof first bounds the sum of the weights of trees with repair edges entering a fixed tree, then uses induction on tree weights to bound the work of all trees whose paths reach it. Recall that $H=g+1$, and Lemma~\ref{lem:height} bounds the sum of the scales of selected operation occurrences in a tree of weight $W$ by $HW$. The total weight of unassigned trees associated with the
anchor of node \(v\) is at most
\(\sum_\rho |e^{(v)}_\rho|w_\rho\), because each residual unit is
used at most once. This is at most \(1600q\eta c_v\) by
\eqref{eq:localbudget}.

Fix an initial tree \(Q\) of nominal weight \(W_Q\). The designated anchors lying in \(Q\) are distinct selected operation occurrences. If \(Q\) ends at a root-assignment or empty-machine operation, Lemma~\ref{lem:height} applies directly. If \(Q\) ends at an additional root, remove that additional root, which has just one child. The remaining tree ends at an object of weight \(W_Q\), so Lemma~\ref{lem:height} applies to it as well. The additional root is not a selected column occurrence and contributes no operation scale. Hence, in every case,
$$ \sum_{v \in V^*:\,h(v)=Q}c_v
\le
\sum_{\alpha\text{ a selected operation occurrence in }Q}
       \operatorname{sc}(\alpha)
\le HW_Q. $$

Every unassigned tree $D$ with $\pi(D)=Q$ is associated with a
distinct residual unit at a node $v\in V^*$ with $h(v)=Q$.
Combining the local residual bound~\eqref{eq:localbudget} with the preceding
anchor-scale bound therefore gives

\begin{equation}
\sum_{D:\pi(D)=Q}W_D
\le1600q\eta
  \sum_{\substack{v\in V^*\\h(v)=Q}}c_v
\le1600q\eta H W_Q
=\theta W_Q. 
\label{eq:incoming-weight} \tag{23}
\end{equation}

Order the finitely many initial trees by nondecreasing nominal weight and prove the bound by induction in this order. By Claim~\ref{repair:pointer},
every tree \(D\) with \(\pi(D)=Q\) satisfies \(W_D<W_Q\), so the induction hypothesis applies to every term in the recurrence for \(F(Q)\).
The total original work of \(Q\) is at most \(W_Q\).
By the induction hypothesis and \eqref{eq:incoming-weight}, 
the total
work accumulated by the trees with an edge to $Q$ is at most
\(
\sum_{D:\,\pi(D)=Q}\frac{W_D}{1-\theta}
\le \frac{\theta W_Q}{1-\theta}.
\)
Its total is consequently at most
\[
 W_Q+\frac{\theta W_Q}{1-\theta}=\frac{W_Q}{1-\theta}.
\]
The base case, an initial tree with no incoming repair edges, follows from \(F(Q)=\operatorname{own}(Q)\le W_Q\).
At a terminal tree assigned to machine \(i\), \(F(Q)\) is exactly the real work ultimately assigned there, and \(W_Q=C_i\). Thus that machine receives at most \(C_i/(1-\theta)\) work.
\end{proof}

\begin{corollary}\label{cor:large-load}
After repair, the makespan of the non-tiny jobs is at most
\((1+22\delta)T\).
\end{corollary}
\begin{proof}
For every actual retained machine \(i\), including those in a class
whose original speeds are not identical,~\eqref{eq:capacity} holds
individually. Lemma~\ref{lem:repair} therefore gives
\[
 \frac{\text{work on }i}{s_i}
 \le\frac{C_i}{(1-\theta)s_i}
 \le\frac{1+20\delta}{1-\delta}T
 \le(1+22\delta)T.
\]
The last inequality follows from $\delta(1-22\delta)\ge0$, since $\delta\le1/100$.
Unused machines start with zero work.
\end{proof}

\begin{remark}[Why empty-machine occurrences matter]
Their machine-row contributions count toward the number of available
machines, and their occurrences may be anchors. They must therefore
be included as zero-work components before capacity matching and
association with local residual units. 
Ignoring them would invalidate both the row accounting and the
claim that every anchor used for association with local residual units belongs to an initial reconstruction tree.

\end{remark}

\subsection{A complete example with an accepted state and nonzero violations}\label{sec:full-example}
The preceding examples explain the individual constructions. Here we give a single instance for which an actual accepting DP transition violates equations and the repair destinations follow from its anchor. We use the constants of the algorithm itself, not a different illustrative threshold.

\begin{example}[Four non-tiny job types and a nonzero root residual]
Set $\eps=1/2$, $q=200$, $\delta=1/200$, and $T=1$. Take 33 machines of speed 200 and one machine of speed $s_f=2^{50}/(1+18\delta)$. The non-tiny jobs have the following sizes and multiplicities:
\[
\begin{array}{c|rrrr}
\text{processing requirement}&32&48&64&V=2^{49}\\\hline
\text{multiplicity}&3&2&3&1
\end{array}
\]
In addition take $2^{35}$ tiny jobs of size $1/2$. The large multiplicity is used only to ensure that the slow-machine removal rule does not remove the slow machines. It denotes that many separate input jobs, not a different input model. There are $n=2^{35}+9$ jobs and $m=m_{\mathrm{ret}}=34$ machines. The slow-machine threshold $\delta s_f/n$ is less than 200 (approximately 150.312), so all machines remain. All non-tiny jobs are already grid points, $a=1$, and the rounded capacities are $C_s=218.24$ and $U=2^{50}$. The trial is feasible: put the large job and the tiny jobs on the fast machine and assign the eight other jobs separately to slow machines. The fast machine's completion time is less than 1.

The grid has $g=50q+1=10001$ points, $H=g+1=10002$, and the threshold for enforcing constraints (Section~\ref{sec:dp}) satisfies
\[
 \eta U=\frac{2^{50}}{10000q^2H}\approx281.419,\qquad \eta C_s<a.
\]
Thus rows of weights 32, 48, 64, 128 and $C_s$ are not enforced at a state of scale $U$, but all scheduling rows are enforced at scale $C_s$. There are $n_L=9$ non-tiny jobs, and the required total number of column occurrences, including zero columns, is $N=43$. The right-hand side is
\[
 b=3e_{32}+2e_{48}+3e_{64}+e_V+33e_{C_s}+e_U.
\]

\paragraph{Selected columns and the DP transition.}
Define $\alpha=2e_{32}-e_{64}$, $\beta'=2e_{64}-e_{128}$, $r_s=e_{64}+e_{C_s}$, $r_f=e_V+e_U$, and $z_s=e_{C_s}$. Let $z$ denote the zero column. Use $r_f$ as the root anchor, and the two child tuples
\[
\begin{aligned}
 X_1&=\{\alpha,\beta',r_s\}\dot\cup16\{z_s\}\dot\cup2\{z\},\\
 X_2&=\{\alpha,\beta'\}\dot\cup16\{z_s\}\dot\cup3\{z\}.
\end{aligned}
\]
Here $k\{z_s\}$ denotes $k$ distinct copies of the same column, and similarly for $z$. Both tuples have 21 occurrences and maximum scale $C_s$. They are therefore base tuples, with targets
\[
 \beta^{(1)}=2e_{32}+2e_{64}-e_{128}+17e_{C_s},\qquad
 \beta^{(2)}=2e_{32}+e_{64}-e_{128}+16e_{C_s}.
\]
Their deviations in the number of occurrences from $N/2=21.5$ have magnitude $1/2$; every target differs from $b/2$ by at most 1 (including the zero targets in the rows with weight exceeding $C_s$). All rows are enforced in the children, so the tuples pass the base tests. The parent equality for the number of occurrences is $43=1+21+21$. The sum $r_f+\beta^{(1)}+\beta^{(2)}$ agrees with $b$ on every enforced parent row. Hence this is an accepting transition for $(U,N,b)$.

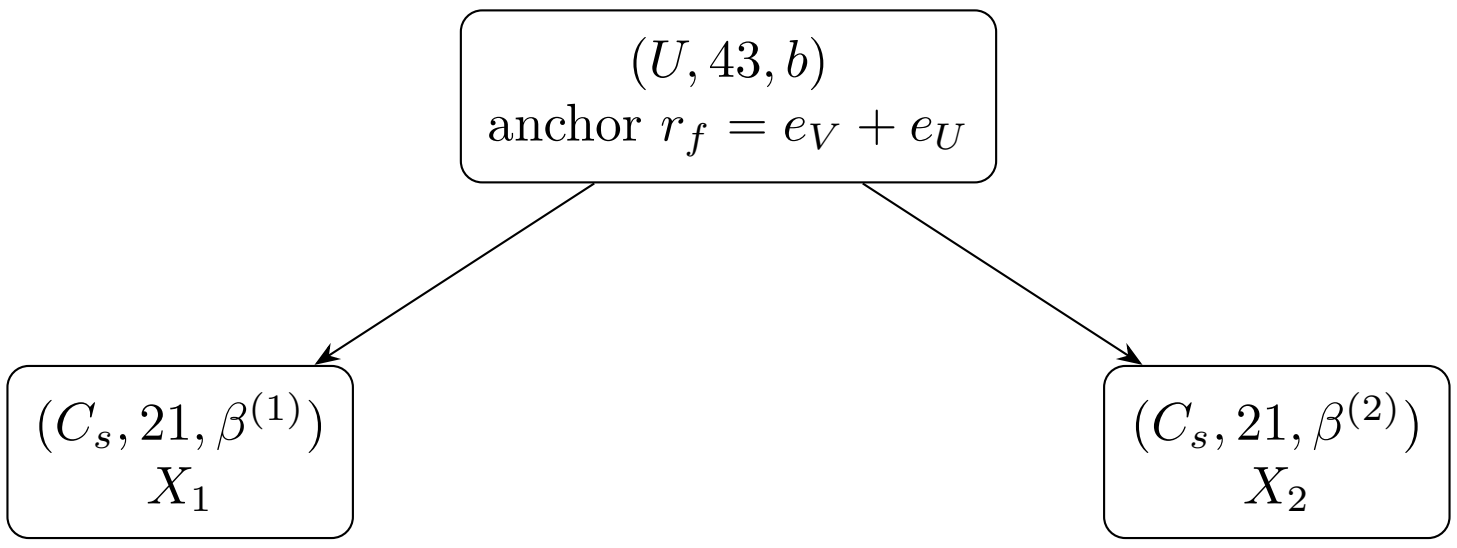
\begin{center}
\begin{tikzpicture}[node distance=8mm,every node/.style={font=\small},box/.style={draw,rounded corners,align=center,inner sep=5pt}]
\node[box] (p) {$(U,43,b)$\\anchor $r_f=e_V+e_U$};
\node[box,below left=12mm and 7mm of p] (l) {$(C_s,21,\beta^{(1)})$\\$X_1$};
\node[box,below right=12mm and 7mm of p] (r) {$(C_s,21,\beta^{(2)})$\\$X_2$};
\draw[-{Stealth}] (p)--(l);\draw[-{Stealth}] (p)--(r);
\end{tikzpicture}
\end{center}
The full multiset $X=\{r_f\}\dot\cup X_1\dot\cup X_2$ has total residual $E=\Err$, given by
\[
 E=b-AX=-e_{32}+2e_{48}+2e_{128}.
\]
This is the local residual at the root; the two base nodes have zero residual. The machine-capacity equations are exact even though the slow-machine equation is not tested at the root. Notice that a multiset represented by an accepted root entry need not be the exact solution guaranteed by feasibility. This example specifies one possible choice of the stored tuples and transition.

\paragraph{Input/output slots and repair.}
There are three original jobs of size 32 and four input slots of that size at the two $\alpha$ nodes, so introduce one fictitious leaf of type 32. Match two original jobs to the first $\alpha$ and the third original job and fictitious leaf to the second $\alpha$. There are now five outputs of type 64 (three original jobs and two merge outputs), matching the four input slots of the two $\beta'$ nodes and the single input of $r_s$. Match each $\beta'$ to one $\alpha$ output and one original 64 job; match the last original 64 job to $r_s$. The two output slots of type 128 and the two output slots of the original jobs of size 48 have no corresponding input slots yet. Introduce two additional-root nodes of type 128 and two of type 48, each with a single input slot. Finally match the original job of size $V$ to $r_f$. All slots now match.

\begin{center}
\begin{tabular}{lrrl}
\toprule
Initial tree & Nominal weight & Actual work & Initial assignment\\\midrule
$D_{128}^{(1)}$ &128&128&unassigned\\
$D_{128}^{(2)}$ &128&96&unassigned\\
$D_{48}^{(1)},D_{48}^{(2)}$ (each)&48&48&unassigned\\
$Q_s$ &218.24&64&one slow machine\\
$Q_f$ &$U$&$V$&fast machine\\
32 empty slow trees (each)&218.24&0&remaining slow machines\\
\bottomrule
\end{tabular}
\end{center}
The two positive residual units in each of the rows $(\mathrm J,48)$ and $(\mathrm J,128)$ belong to the root DP node. Associate the four unassigned trees with these four distinct units. The anchor at that node is $r_f$, which belongs to $Q_f$. All four repair edges therefore end at $Q_f$; their combined nominal weight is $2\cdot48+2\cdot128=352$, and their combined original work is 320. The fictitious leaf supplies the one missing output slot of type 32; it contributes no real work. The fast machine receives total non-tiny work $V+320$, and one slow machine receives work 64. The remaining machines are initially empty. Tiny jobs can be inserted by the procedure of Section~\ref{sec:tiny}. This completes the example of the DP, slot matching, and assignment using the anchors, with the same instance and the same threshold factor throughout.
\end{example}

\subsection{Size and implementation of the reconstruction}\label{sec:reconstruction-size}
We show that the reconstruction requires $O(n+m_{\mathrm{ret}})=O(n)$ arithmetic operations in addition to work bounded by the cost of constructing the DP tables. Recall that $N=n_L+m_{\mathrm{ret}}\le2n$ is the number of selected column occurrences, including the auxiliary zero columns. The reconstruction is performed only for the final accepted trial in the makespan search.

\paragraph{Constructing the initial forest.}
The expanded DP recursion tree has at most $N$ nodes, because each node contributes at least one of the $N$ selected column occurrences. We construct it by following the stored choices in the DP table. Every nonzero occurrence gives one operation node. Each such node has at most two input slots and at most one output slot. Together with the $n_L$ original job nodes, there are at most $2N$ input slots and at most $n_L+N\le2N$ output slots before introducing additional nodes. Consequently at most $2N$ fictitious leaves and at most $2N$ additional roots are needed. The resulting forest has at most $n_L+N+2N+2N\le6N$ nodes. It also has $O(N)$ edges.

For each rounded size, store a list of input slots and a list of output slots. After adding the fictitious leaves and additional roots, match the slots by traversing the two lists together. Similarly, match trees ending at machine nodes to the lists of retained machines of their rounded capacities. A traversal of the initial forest records, for each operation node, the tree containing it. These steps require $O(g+N+m_{\mathrm{ret}})$ operations: $O(g)$ for initializing lists, and constant work per slot, node, edge and retained machine. The $O(g)$ term is included in the cost of the DP.

\paragraph{Associating unassigned trees with local residuals.}
Recall the row $\rho(D)$ associated with an unassigned tree $D$ and the required sign of its residual unit: positive for an additional root of type $u$, negative for an unmatched machine node of capacity $C$. Store the unassigned trees in lists indexed by their associated rows. In each list all trees require the same sign. There are $O(N)$ such trees in total.

It would be too expensive to compute a full residual vector separately for each node of the expanded DP recursion tree. Instead, let $\mathcal K$ denote the set of distinct table entries used in this tree (including the depth as part of the index of an entry). During expansion, store for each such entry the list of nodes representing its separate uses. All nodes in the same list have the same local residual vector: the target vectors and the column or tuple selected by the DP are identical. We compute this vector only once for each entry, using the formulas in Section~\ref{sec:errors}.

Process each distinct entry $k\in\mathcal K$ once, and let $e^{[k]}$ be its common local residual vector. For each row $\rho$ whose list of unassigned trees is nonempty and whose residual has the required sign, put $r=|e^{[k]}_\rho|>0$. Go through the list of nodes representing separate uses of $k$. At each node $v$, remove up to $r$ trees from the beginning of the row's list, associate each with $v$, and add its repair edge to $h(v)$, the initial tree containing the anchor of $v$. Stop as soon as the row's list is empty or the list of nodes has been exhausted. No node is used more than $r$ times for this row; each pair $(k,\rho)$ is processed only once. By Claim~\ref{claim:residual-association}, the available residual units of the required sign suffice, so all unassigned trees receive an edge.

Computing the common residual vectors and examining every row for each distinct entry costs $O(g|\mathcal K|)$ operations. Each visit to a node in a list of separate uses of an entry assigns at least one tree, because the row's list is nonempty and $r>0$. Each tree is assigned only once, and removing it from the list and recording its edge take constant time. Thus the remaining cost is $O(N)$. The term $O(g|\mathcal K|)$ is already bounded by the DP computation in Section~\ref{sec:runtime}, which allows $O(g)$ operations per constructed table entry. This is the same analysis as above for the forest: we process only the objects needed for the final assignment, not all possible residual units.

\paragraph{Final assignment to machines.}
By Claim~\ref{repair:pointer}, every maximal directed path of repair edges ends at a tree assigned to a machine. Store the repair edges in reverse direction and start a traversal at each assigned tree, labeling every tree reached with that machine's index. Each initial tree is visited exactly once, since every unassigned tree has one outgoing edge in the original direction and there are no cycles. Each original job is then assigned to the machine recorded for its initial tree. This requires $O(N+n_L+m_{\mathrm{ret}})$ operations.

Combining the three steps, the work bounded by the DP computation is $O(g+g|\mathcal K|)$, and the additional work of expanding the selected columns, constructing the forest, forming the repair edges and assigning the jobs is $O(N+n_L+m_{\mathrm{ret}})=O(n+m_{\mathrm{ret}})$. In particular, we do not enumerate residual units that are not needed to assign a tree.

\section{Reinserting the tiny jobs}\label{sec:tiny}

Recall that a job temporarily set aside at a proposed makespan $T$ has original processing requirement at most $a=\delta Ts_{\min}$ (Section~\ref{sec:grid}). Let $W_i$ denote the current total original processing requirement assigned to retained machine $i$. The following lemma uses the averaging argument underlying list scheduling~\cite{Graham66}, but does not require finding a machine of minimum completion time at each insertion.

\begin{lemma}[Tiny-job insertion]\label{lem:tiny}
Let $T>0$ be a proposed makespan and $a=\delta Ts_{\min}$, where $s_{\min}$ is the smallest speed of a retained machine. Suppose~\eqref{eq:prechecks} holds, the jobs already assigned have makespan at most $(1+22\delta)T$, and every remaining job $j$ has processing requirement $p_j\le a$. All remaining jobs can be inserted in $O(n+m_{\mathrm{ret}})$ arithmetic operations without increasing the makespan beyond $(1+22\delta)T$.
\end{lemma}
\begin{proof}
The idea is to use only machines whose current completion time is at most $T$. While any job remains, the average of the completion times weighted by machine speeds satisfies
\[
 \min_i\frac{W_i}{s_i}\le\frac{\sum_i W_i}{\sum_i s_i}\le\frac{P}{\sum_i s_i}\le T.
\]
Here and below the sums over machines range over the retained machines. Hence at least one such machine exists. Placing a remaining job $j$ on it increases its completion time by $p_j/s_i\le a/s_i\le\delta T$. The modified machine has completion time at most $(1+\delta)T$, and all other machines keep their current loads.

For the linear-time implementation, initially list all machines with $W_i\le Ts_i$. Process the list in its given order. On the first remaining machine insert jobs until either no job remains or its work becomes strictly larger than $Ts_i$. In the latter case remove the machine from the list and continue with the next one. Machines not on the list already have work exceeding their capacities for makespan $T$; no assigned work is ever removed in this procedure. The list therefore cannot be exhausted while a job remains: otherwise all machines would have $W_i>Ts_i$, contradicting the displayed averaging bound. Each insertion has the guarantee proved above. Every job is inserted once, and every machine is considered at most once, proving the claimed running time.
\end{proof}

\begin{theorem}[The dual test]\label{thm:dual}
The procedure above always terminates. If \(T\) is feasible on the
retained machines it accepts, and every acceptance yields a schedule
of all jobs on those machines with makespan at most
\((1+22\delta)T\).
\end{theorem}
\begin{proof}
The proof combines completeness of the DP with the reconstruction and insertion guarantees. All enumerations are finite. A feasible \(T\) passes the prechecks,
has an exact certificate by Corollary~\ref{cor:exact}, and is accepted
by Lemma~\ref{lem:dp-complete}. For every acceptance, the reconstruction,
Corollary~\ref{cor:large-load}, and Lemma~\ref{lem:tiny} give the stated
schedule.
\end{proof}

\section{Optimization and proof of the main theorem}
\label{sec:optimization}

We use the retained instance $I_{\mathrm{ret}}$ of Section~\ref{sec:preprocess}, consisting of the original jobs and retained machines,
with $m_{\mathrm{ret}}\le n$ and $s_{\max}/s_{\min}\le nq$.
Our arithmetic analysis counts exact rational arithmetic,
comparisons, floor/ceiling operations, and operations on integer indices and keys as unit-cost operations. These include integer digit extraction, array indexing, and writing a table entry, as defined in Section~\ref{sec:intro}. The separate bit analysis accounts for the lengths of rational numbers and table addresses.

The preprocessing keys have $O(\log(nq))$ bits.
Selecting the fastest
$\min\{m,n\}$ machines costs an additional $O(m)$
operations if these machines have not already been supplied.
A separate bit-complexity analysis is given in Section~\ref{sec:runtime}.

\paragraph{An initial bound from Berndt et al.}
The EPTAS of Berndt et al.~\cite[Theorem~4]{DBLP:conf/isaac/0001BJMS23}, at fixed accuracy
$1/2$, gives a $3/2$-approximation in $O(n)$ time for sorted input.
To meet this input convention in linear time, let
$B_0=\max\{p_{\max}/s_{\max},P/S_{\mathrm{tot}}\}$, as in Section~\ref{sec:preprocess}. Set $\delta_0=1/100$ and $s_0=\delta_0 s_{\max}/n$.
For this auxiliary computation only, discard machines with speeds below $s_0$, put $h_s=\delta_0s_0$ and
$h_p=\delta_0 B_0s_0/n$, and form the integer instance
\[
 p'_j=\lceil p_j/h_p\rceil,\qquad s'_i=\lfloor s_i/h_s\rfloor.
\]
Since $p_j\le B_0s_{\max}$, $p_j/h_p\le10^4n^2$; similarly $s_i/h_s\le10^4n$. The integer keys are bounded by $10^4n^2+1$ and $10^4n$, respectively,
so radix sorting takes $O(n)$ operations. Write $\bar I$ for the auxiliary rounded instance in original units (job sizes $h_p p'_j$ and speeds $h_s s'_i$). Moving discarded work to a
fastest machine and rounding give, in the original units,
$\mathrm{OPT}(\bar I)\le(1+2\delta_0)\mathrm{OPT}_{\rm ret}/(1-\delta_0)
=(34/33)\mathrm{OPT}_{\rm ret}$.
Apply the cited EPTAS to the sorted integer instance and rescale its
makespan by $h_p/h_s$. The resulting feasible bound satisfies
\[
 \mathrm{OPT}_{\rm ret}\le T_{\mathrm{ub}}\le\frac{17}{11}\mathrm{OPT}_{\rm ret}
 <2\mathrm{OPT}_{\rm ret},
\]
where $T_{\mathrm{ub}} = h_p \cdot C'/h_s$ and 
$C'$ is the actual makespan of the assignment returned by the
$3/2$-approximation algorithm on the auxiliary integer instance,
recomputed from that assignment.
Notice that $h_p/h_s = B_0 /n$. Because the auxiliary jobs are larger and the auxiliary machines are slower, $OPT_{\rm ret} \le T_{\mathrm{ub}}$.
This entire initialization costs $O(n)$; $n=1$ is solved directly.
Accuracy $1/4$ may instead be used, giving the bound
$(85/66)\mathrm{OPT}_{\rm ret}<\tfrac32\mathrm{OPT}_{\rm ret}$.
Only the numerical bound $T_{\mathrm{ub}}$ is retained from this computation.

For clarity, the additional pruning in the auxiliary instance costs at most $\delta_0\OPT_{\rm ret}$ in makespan. Job rounding adds at most $nh_p/s_i\le\delta_0 B_0\le\delta_0\OPT_{\rm ret}$ on each surviving machine, and rounding its speed down increases time by a factor at most $1/(1-\delta_0)$. These three estimates justify the factor $34/33$ above. The main algorithm returns to $I_{\rm ret}$, not the auxiliary rounded instance. 
These initialization constants establish only the initial
search interval and do not enter the final
$(1+\varepsilon)$ approximation guarantee.

\paragraph{Binary search.}
For $0<\varepsilon\le1/2$, set $q=\lceil100/\varepsilon\rceil$,
$\delta=1/q$, and
\[
 T_0=\max\left\{T_{\mathrm{ub}}/2,\ p_{\max}/s_{\max},\ P/\sum_i s_i\right\}.
\]
Then $T_0\le\mathrm{OPT}_{\rm ret}\le T_{\mathrm{ub}}\le2T_0$.
Discard the auxiliary rounding and initialize $L_{\mathrm{search}}=T_0$, $U_{\mathrm{search}}=T_{\mathrm{ub}}$.
The main dual test accepts $U_{\mathrm{search}}$ by completeness. Bisect until
$U_{\mathrm{search}}\le(1+\delta)L_{\mathrm{search}}$, replacing $L_{\mathrm{search}}$ on rejection and $U_{\mathrm{search}}$ on acceptance.
Retain the latest accepting table and its trial data while subsequent
trials use a separate working table. Rejection implies
$T<\mathrm{OPT}_{\rm ret}$, so $L_{\mathrm{search}}\le\mathrm{OPT}_{\rm ret}$ remains
invariant; monotone acceptance is unnecessary. Since the initial width
is at most $T_0$, there are $O(\log q)$ trials. We store only the accepting table during the search, not an expanded multiset or a schedule. Each trial determines whether the proposed makespan is accepted; by Sections~\ref{sec:errors}--\ref{sec:tiny} this decision guarantees the existence of the stated reconstruction, which we execute only for the final accepted trial. Reconstruct the multiset represented by the final accepted root entry and insert the remaining jobs. Lemma~\ref{lem:prune} then gives
\[
 C_{\max}\le(1+22\delta)U_{\mathrm{search}}
 \le(1+22\delta)(1+\delta)^2\mathrm{OPT}
 \le(1+\varepsilon)\mathrm{OPT}.
\]

Indeed, $(1+22\delta)(1+\delta)^2-1=24\delta+45\delta^2+22\delta^3\le25\delta\le\varepsilon$, since $\delta\le1/100$.

\paragraph{Preprocessing before the binary search.}
The purpose is to avoid examining all $n$ original jobs separately for each proposed makespan. We first round the job sizes and store their multiplicities. For each proposed makespan, a second rounding step computes the right-hand side of the ILP from these multiplicities.

\paragraph{First rounding step.}
Before the main tests, put $a_0=\delta T_0s_{\min}$, set aside jobs of
size at most $a_0$, and round the others upward on
\[
 \mathcal F_0=\left\{a_0 2^\ell\left(1+\frac v{10q}\right):
       \ell\in\mathbb Z_{\ge0},\quad v=0,\ldots,10q-1\right\}.
\]
For a job $j$ with $p_j>a_0$, let $\widehat p_j$ be the least value of $\mathcal F_0$ at least $p_j$. For each distinct such value store the value, its multiplicity (number of jobs rounded to it), and a list of the corresponding original job identifiers. There are $O(q\log(nq))$ distinct stored rounded sizes because $p_{\max}/a_0\le nq^2$, and the argument of Lemma~\ref{lem:grid} gives
\[
 p_j\le\widehat p_j\le(1+\delta/10)p_j.
\]
\paragraph{Second rounding step.} For $T\in[T_0,T_{\mathrm{ub}}]$, use $a(T)=\delta Ts_{\min}$ and let $R_T$ be the upward rounding function of Section~\ref{sec:grid} with this base. Consider job $j$ in the dynamic program if $p_j>a_0$ and $\widehat p_j>a(T)$. All other jobs are temporarily set aside. Every job set aside has original size at most $a(T)$, although a job considered in the DP may have original size at most $a(T)$ because of the first rounding. This is the only change in the definition of the jobs represented in the ILP. Let $n_L(T)$ denote the number of jobs considered in the DP, and give each such job the final rounded size $R_T(\widehat p_j)$. Use these sizes instead of $R(p_j)$ in the job rows of $b(T)$, and set $N(T)=n_L(T)+m_{\mathrm{ret}}$. The machine rows and all operation columns are defined exactly as before using $R_T$ and $C_i(T)=R_T((1+18\delta)Ts_i)$. The necessary conditions~\eqref{eq:prechecks} are always tested using the original sizes and speeds.

We verify explicitly that the previous proofs apply after this change. In a feasible schedule at makespan $T$, the sum of the first-rounded sizes of its jobs considered in the DP on machine $i$ is at most $(1+\delta/10)Ts_i$. Applying the second rounding and the merge construction of Lemma~\ref{lem:bin} bounds the final root size by
\[
 (1+16\delta)(1+\delta)(1+\delta/10)Ts_i
 \le(1+18\delta)Ts_i\le C_i(T),
\]
where the inequality follows from $\delta\le1/100$. The final root bounds all intermediate sizes, so all required columns belong to the matrix. Even for a trial that passes the necessary conditions but is infeasible, each final rounded size of a job considered in the DP lies in $G(T)$ (the finite set $G$ of Section~\ref{sec:grid} for makespan $T$): $\widehat p_j\le(1+\delta/10)Ts_{\max}$, and monotonicity of $R_T$ bounds $R_T(\widehat p_j)$ by $U(T)$. Thus the exact certificate and the DP completeness proof apply whenever $T$ is feasible. In reconstruction, each original job considered in the DP has an output slot of type $R_T(\widehat p_j)$, not $R_T(p_j)$; this rounded size is at least its original processing requirement. The arguments of Sections~\ref{sec:errors}--\ref{sec:repair} use only this inequality and the multiplicities in $b(T)$, so they still hold. The jobs temporarily set aside satisfy the hypothesis of Lemma~\ref{lem:tiny}. Hence the dual approximation factor remains $1+22\delta$ (and $1+20\delta$ for the exact identical-machine algorithm).

\paragraph{Implementation of the common preprocessing.}
It is important that no trial scans all the jobs or machines. Put $h=a_0/(10q)$. For the jobs larger than $a_0$ use the integer keys $\lceil p_j/h\rceil$. For the retained machines use $\lceil(1+18\delta)T_0s_i/h\rceil$. All values of the first and second sets of rounded sizes at $T_0$ are integer multiples of $h$. If $z$ is such a value, then $x\le z$ if and only if $\lceil x/h\rceil\le z/h$. Thus equal keys can be kept together and a sweep over sorted keys and the sorted possible rounded sizes computes the correct upward rounded values without rounding a job past a value in the corresponding set of rounded sizes. The keys are bounded by $12nq^3+1$ because $p_{\max}\le T_0s_{\max}$ and $s_{\max}/s_{\min}\le nq$. If $q\le n$, a fixed number of base-$n$ radix-sort passes suffices; each pass uses $O(n)$ operations. If $q>n$, comparison sorting uses $O(n\log(n+2))=O(q\log(q+2))$ operations, included in the parameter-dependent work. The case $n=1$ is solved directly.

For each proposed makespan $T$, dividing all rounded sizes in the second rounding step by $T$ gives values of the form
\[
 \delta s_{\min}2^\ell(1+r/q),\qquad \ell\in\mathbb Z_{\ge0},\quad 0\le r<q,
\]
independent of $T$. In particular, $R_T(Tx)=TR_1(x)$ for $x\ge\delta s_{\min}$, where $R_1$ is the rounding function with base $\delta s_{\min}$. Hence $C_i(T)/T=R_1((1+18\delta)s_i)$. The finite set $G(T)/T$, the lists of machines of each rounded capacity divided by $T$, the rows and columns of $A$ (indexed by these sizes), and the row weights and column scales divided by $T$ can therefore be constructed once. For example, to construct a merge column for each pair of input sizes, scan $G(T)/T$ for the rounded sum; the cost is polynomial in $g$. Multiplying the associated sizes by $T$ does not change the entries of $A$.

For each proposed makespan $T$, traverse the stored distinct sizes from the first rounding step and the possible rounded sizes in $G(T)$ simultaneously in increasing order. Ignore stored sizes at most $a(T)$. For every remaining stored size, determine its rounded size in $G(T)$ and add its multiplicity to the corresponding coordinate of $b(T)$. Both ordered lists contain $O(q\log(nq))$ elements, so this procedure requires $O(q\log(nq))$ comparisons and additions; no original job or machine is examined individually. Retrieve the original jobs from their stored lists only for the final reconstruction. All these steps other than the original input scans and final assignment take time polynomial in $q$ and $\log(nq)$.

By Section~\ref{sec:reconstruction-size}, computing the local residual vectors for the distinct DP table entries $\mathcal K$ used in the final reconstruction requires $O(g|\mathcal K|)$ arithmetic operations. This is covered by the running-time bound for a single DP computation. All remaining steps of reconstruction and insertion of the temporarily set-aside jobs take $O(n+m_{\mathrm{ret}})=O(n)$ arithmetic operations and are performed only once.

In Section~\ref{sec:runtime}, equation~\eqref{bound_from_6_24} gives the upper bound
\[
 F(q,n)=2^{O(q\log q)}(\log(nq))^{O(q)}
\]
for one DP computation. Since binary search considers $O(\log q)$ proposed makespans, the total number of arithmetic operations, including preprocessing and reconstruction, is bounded by
\[
 O(n)+O(\log q)F(q,n).
\]
Equation~\eqref{eq:rawtime} bounds the second term by $2^{O(q\log q)}(\log(nq))^{O(q)}$. Corollary~\ref{cor:additive-runtime}, in particular inequality~\eqref{bound:linear}, then bounds this term by $2^{O(q\log q)}+O(n)$. We obtain the arithmetic running time in~\eqref{eq:final-arithmetic}, proved in Section~\ref{sec:runtime}. Selecting the fastest machines when they are not supplied adds $O(m)$ operations. This proves the arithmetic bound of Theorem~\ref{thm:main}.

\section{Running time and rational arithmetic}\label{sec:runtime}

This section bounds the arithmetic
complexity of the dynamic
program for one makespan trial and
then analyzes all trials of the
binary search from Section~\ref{sec:optimization}.
We prove that the complete
optimization algorithm, including
shared preprocessing and a single
final reconstruction, uses
\(
2^{O(q\log q)}+O(n)
\)
arithmetic operations.

The proof first bounds the number
of coordinates, states, and
transitions of one trial. It then
accounts for the $O(\log q)$
binary-search trials and uses an
inequality of Corollary~\ref{cor:additive-runtime} to
obtain the claimed bound. 

\paragraph{How many coordinates does a state store?}
Recall from Section~\ref{sec:dp} that $c$ is the maximum scale of the selected columns, and the scale of a nonzero column is the maximum row weight among its nonzero entries. Only the target coordinates of rows with weights in $[\eta c,c]$ are independently chosen and explicitly stored; all other target coordinates follow from~\eqref{eq:state}. Let \(d_*\) be the largest number of such rows over all states.
By the bound on the number of rows with weights in $[\eta c,c]$ in~\eqref{eq:banddimension},
\(
d_*\le
2q\left(\left\lceil\log_2(1/\eta)\right\rceil+2\right)
=O\!\left(q(1+\log(1/\eta))\right).
\)
Now substitute the definition of \(\eta\). Since \(\delta=1/q\),
\(
\eta=\frac{\delta}{10000qH}
=\frac1{10000q^2H}
\). Therefore
\(
\log(1/\eta)=\log10000+2\log q+\log H
\). Using
\(
H=g+1,\qquad g=O(q\log(n q))
\), we obtain
\(
\log H=O\bigl(\log q+\log\log(n q)\bigr)
\). 
Combining these estimates gives the equation:
\[
d_*=O\!\left(q\bigl(\log q+\log\log(n q)\bigr)\right).
\label{eq:dstar}\tag{24}
\]
The important improvement is the dependence on $\log\log(nq)$ rather than $\log(nq)$ in the number of stored coordinates. Storing all \(g\) coordinates would instead involve \(\log n \) inside the state-space exponent.

\paragraph{How many states are there at
one depth?}
Fix a trial makespan $T$ in the binary search.
Let $b(T)$ denote its right-hand side and put
\[
N=N(T)=n_L(T)+m_{\mathrm{ret}}\le 2n.
\]
Here $n_L(T)$ is the number of original jobs whose original sizes exceed $a_0$ and whose first-rounded sizes exceed $a(T)$ in this trial (Section~\ref{sec:optimization}). By the zero-column padding
introduced in Section~\ref{sec:dp}, it suffices to consider
this single value of $N$ for the trial; no
enumeration over smaller cardinalities is needed.

Although $b(T)$ and $N(T)$ may change between
trials, the following bound on the number of
states is uniform over all trial values
$T\in[T_0,T_{\mathrm{ub}}]$.

For a fixed depth $t$, a state chooses:
\begin{itemize}
\item A scale \(c\in G\): at most \(g\) possibilities.
\item A positive number \(\tau\) of selected column occurrences within distance \(12\) of \(N/2^t\): at most \(25\) possibilities.
\item At most \(d_*\) stored coordinates, each within distance \(12\) of its prescribed center: at most \(25\) possibilities per coordinate.
\end{itemize}

An interval of radius \(12\) has length \(24\), so it contains at most \(25\) integers. Thus
\[ S:=g\,25^{d_*+1}
\label{eq:S}\tag{25}
\]
bounds the number of states at each depth.
Rows of weight greater than $c$ have target zero, and rows of weight less than $\eta c$ have prescribed floor targets; neither introduces an additional choice.

\paragraph{Cost of checking base states and testing transitions.}
A base state has \(\tau\le32\). The direct implementation enumerates ordered tuples of \(\tau\) columns.
There are at most
\( M^\tau\le M^{32} \) such tuples, where \(M\) is the number of columns. Checking a tuple’s row sums and maximum scale takes \(O(g)\) arithmetic operations, with the constant \(32\) absorbed.
There are at most \(S\) states at each of \(L+1\) depths. Hence the base-case cost is at most
\(
O\!\left((L+1)SgM^{32}\right)
\). Although the exponent \(32\) is large, it is an absolute constant. Moreover,
\(
M=O(g^2),
\qquad M^{32}=O(g^{64})
\), so this enumeration contributes a fixed polynomial in \(g\).

For each entry with $\tau>K$, the direct implementation tries:
\begin{itemize}
\item At most \(M\) anchor columns.
\item At most \(S^2\) pairs of child states.
\item An \(O(g)\)-time check of the equality for $\tau$ and the equalities on enforced rows.
\end{itemize}

With at most $S$ parent states per depth, the
transition enumeration takes
\( O\bigl((L+1)S^3Mg\bigr) \)
arithmetic operations. This upper bound
deliberately includes combinations that do
not give valid transitions.

For the fixed trial $T$, we have
\( N=N(T)=n_L(T)+m_{\mathrm{ret}}\le 2n \) and 
\(L=\lceil\log_2 N\rceil
 =O(\log(n+2)). \)
Consequently, the total arithmetic work for
the dynamic-programming tables is bounded by
\(
O\left(
(L+1)g\left(SM^{32}+S^3M\right)
\right) \)
The preliminary tests, the construction of
$b(T)$ from the sizes and multiplicities stored in
Section~\ref{sec:optimization}, and the trial-specific initialization
have costs polynomial in $q$ and $\log(nq)$.
They can be absorbed into the same bound.

By~\eqref{eq:gridcount} and~\eqref{eq:dstar}
\(
g=O(q\log(nq))\) and
\( d_*=O\bigl(q(\log q+\log\log(nq))\bigr) \).
Using $M=O(g^2)$ and $S=g25^{d_*+1}$,
we obtain
\begin{equation}
F(q,n)
 =
2^{O(q\log q)}(\log(nq))^{O(q)}.
\label{bound_from_6_24}  \tag{26}
\end{equation}
The constants implicit in the $O$-notation
are absolute and the bound holds uniformly
for every trial $T\in[T_0,T_{\mathrm{ub}}]$.

Importantly, $F(q,n)$ does not include an
expansion of the selected multiset or
an individual scan of all original jobs.
These operations are performed only once,
after the binary search has terminated.

\paragraph{Substituting the state bound
and accounting for the binary search.}
For a single trial, the estimate for the
number of coordinates yields
\[
25^{O(d_*)}
 =
2^{O(q\log q+q\log\log(nq))}
 =
2^{O(q\log q)}(\log(nq))^{O(q)}.
\]
Fixed powers of $S$, as well as the
polynomial factors in $g$, $M$, and
$L+1$, only change the constants in these
$O$-terms. This establishes \eqref{bound_from_6_24}.
By Section~\ref{sec:optimization}, the search starts with
$T_0\le\mathrm{OPT}_{\mathrm{ret}}\le T_{\mathrm{ub}}\le 2T_0$
and stops when its endpoints satisfy
$U_{\mathrm{search}}\le(1+\delta)L_{\mathrm{search}}$.
The subscripts distinguish the search endpoints from the depth parameter $L$ and the largest rounded capacity $U$ of the dynamic program.

The initial dual test at $T_{\mathrm{ub}}$ accepts.
Each subsequent trial halves the search
interval. Therefore, the number of tests
is at most
\[
1+\left\lceil\log_2(1/\delta)\right\rceil
=O(\log q).
\]

Since the state and transition bounds hold
uniformly for every trial, the total
arithmetic work for all dynamic-programming
tests is
\[
O(\log q)\,F(q,n).
\]
The factor $\log q$ is absorbed into the
parameter-dependent exponential term.
Thus
\begin{equation}
O(\log q)\,F(q,n)
 =
2^{O(q\log q)}(\log(nq))^{O(q)}.
\label{eq:rawtime}\tag{27}
\end{equation}

The input-dependent preprocessing and the
linear-time part of the final reconstruction are not included in~\eqref{eq:rawtime}. By Sections~\ref{sec:reconstruction-size} and~\ref{sec:optimization}, they contribute a single additive $O(n)$ term. The initialization of the lists indexed by the rows of $A$ and the computation of local residual vectors for distinct DP entries are separately bounded by the cost of one DP computation.

\paragraph{Why does this logarithmic factor preserve the EPTAS bound?}
The following elementary estimate bounds the factor involving powers of $\log(nq)$ by a term depending only on $q$ and a linear term in $n$. Related separations of the input-size and accuracy dependence are used in~\cite[Section~5.3 of the full version]{JR23}. The use of the elementary exponential inequality in the next lemma to bound the running time was suggested by an anonymous STACS reviewer.

\begin{lemma}[An elementary exponential inequality]\label{lem:additive-absorption}
For $r>0$ and $y\ge0$,
\[
 y^r e^{-y/2}\le (2r/e)^r.
\]
\end{lemma}
\begin{proof}
Define $f(x)=x^r e^{-x/2}$ for $x\ge0$. Since $r>0$, $f$ is continuous at zero and $f(0)=0$. For $x>0$,
\[
 f'(x)=r x^{r-1}e^{-x/2}-\tfrac12x^re^{-x/2}
      =x^{r-1}e^{-x/2}(r-x/2).
\]
The first two factors in the last expression are positive. Therefore $f'(x)=0$ exactly when $x=2r$, with $f'(x)>0$ for $0<x<2r$ and $f'(x)<0$ for $x>2r$. Thus $f$ increases up to $2r$ and decreases thereafter, and its maximum on $[0,\infty)$ is $f(2r)=(2r)^re^{-r}=(2r/e)^r$. Substituting $x=y$ proves the inequality.
\end{proof}

\begin{corollary}\label{cor:additive-runtime}
For fixed constants $a_1\ge0$ and $\kappa\ge1$, there exists a constant
$C=C(a_1,\kappa)$ such that for every $q\ge2$ and $n\ge1$,
\[
 q^{a_1q}(\ln(nq))^{\kappa q}\le n+q^{Cq}.\label{bound:linear}\tag{28}
\]
Consequently, a running time bounded by
$2^{O(q\log q)}(\log(nq))^{O(q)}$ is also bounded by
$n+2^{O(q\log q)}$, with absolute constants whenever the original
exponents have absolute constants.
\end{corollary}
\begin{proof}
The purpose of this inequality is to separate the dependence on the number
$n$ of jobs from the dependence on the parameter $q$. The constants
$a_1$ and $\kappa$ are independent of $n$ and $q$; in particular, $a_1$
is unrelated to the smallest rounded size $a$ used earlier. We first prove
an intermediate upper bound of the form $q^{Dq}\sqrt n$, where $D$ depends
only on $a_1$ and $\kappa$. We then use the elementary inequality
$2uv\le u^2+v^2$ to obtain the desired sum of a linear term in $n$ and a
term depending only on $q$.

\smallskip\noindent\textbf{Step 1: Applying Lemma~\ref{lem:additive-absorption}.}
Multiplying the inequality of Lemma~\ref{lem:additive-absorption} by
$e^{y/2}$ gives, for $r>0$ and $y\ge0$,
\[
 y^r\le (2r/e)^r e^{y/2},
\]
where $e$ is the base of the natural logarithm. Set $y=\ln(nq)$ and
$r=\kappa q$. Both are positive since $q\ge2$, $n\ge1$, and $\kappa\ge1$.
With these choices, the inequality gives
\[
 (\ln(nq))^{\kappa q}
 \le \left(\frac{2\kappa q}{e}\right)^{\kappa q}
       e^{\ln(nq)/2}.
\]
Since $e^{\ln(nq)/2}=\sqrt{nq}=\sqrt q\,\sqrt n$, multiplying by
$q^{a_1q}$ yields
\[
 q^{a_1q}(\ln(nq))^{\kappa q}
 \le q^{a_1q}\left(\frac{2\kappa q}{e}\right)^{\kappa q}
       \sqrt q\,\sqrt n.
\]
Observe that the only factor on the right-hand side that depends on $n$
is now $\sqrt n$.

\smallskip\noindent\textbf{Step 2: Bounding the factors depending only on $q$.}
Define $d=\max\{0,\log_2(2\kappa/e)\}$. This is a fixed nonnegative
constant depending only on $\kappa$. If $2\kappa/e\le1$, then $d=0$
and $2\kappa/e\le q^0=1$. Otherwise $d>0$, and since $q\ge2$,
\[
 q^d\ge 2^d=2\kappa/e.
\]
Thus in both cases $2\kappa q/e\le q^{1+d}$, and hence
\[
 \left(\frac{2\kappa q}{e}\right)^{\kappa q}
 \le q^{\kappa(1+d)q}.
\]
Also, $\sqrt q=q^{1/2}\le q^{q/2}$ since $q\ge2$. Combining these
bounds gives
\begin{align*}
 q^{a_1q}\left(\frac{2\kappa q}{e}\right)^{\kappa q}\sqrt q
 &\le q^{a_1q}q^{\kappa(1+d)q}q^{q/2}\\
 &=q^{(a_1+\kappa(1+d)+1/2)q}.
\end{align*}
Define $D=a_1+\kappa(1+d)+1/2$. This constant is independent of $n$ and
$q$. Substituting into the inequality of Step 1, we obtain the
intermediate bound
\[
 q^{a_1q}(\ln(nq))^{\kappa q}\le q^{Dq}\sqrt n.
\]

\smallskip\noindent\textbf{Step 3: Obtaining the additive bound.}
For any two nonnegative real numbers $u,v$, the inequality
$(u-v)^2\ge0$ gives $2uv\le u^2+v^2$. Applying it with
$u=\sqrt n$ and $v=q^{Dq}$ gives
\[
 q^{Dq}\sqrt n\le\frac{n+q^{2Dq}}{2}.
\]
Choosing $C=2D$, we therefore have
\[
 q^{a_1q}(\ln(nq))^{\kappa q}
 \le q^{Dq}\sqrt n
 \le \frac{n+q^{Cq}}{2}
 \le n+q^{Cq}.
\]
This proves~\eqref{bound:linear}.

To understand why the intermediate bound yields an additive rather than a
multiplicative running time, consider two possible ranges of $n$. If
$n\ge q^{2Dq}$, then $q^{Dq}\le\sqrt n$ and consequently
$q^{Dq}\sqrt n\le n$. Otherwise, if $n<q^{2Dq}$, then
$\sqrt n<q^{Dq}$ and consequently $q^{Dq}\sqrt n<q^{2Dq}$.
Thus the intermediate bound is at most
$\max\{n,q^{2Dq}\}$ for all $n\ge1$. This distinction is only part of the
analysis; the algorithm does not have to distinguish these two cases.

\smallskip\noindent\textbf{Step 4: Binary logarithms and the running-time bound.}
In the running-time analysis, $\log$ denotes the binary logarithm, whereas
\eqref{bound:linear} uses the natural logarithm $\ln$. We now show that
this difference changes only the constant in the exponent of the term
that depends on $q$.

Since $\log_2(nq)=\ln(nq)/\ln2$, we have
\begin{align*}
 q^{a_1q}(\log_2(nq))^{\kappa q}
 &=q^{a_1q}\left(\frac{1}{\ln2}\right)^{\kappa q}
                (\ln(nq))^{\kappa q}.
\end{align*}
Define the fixed positive constant $c_1=\kappa\log_2(1/\ln2)$.
Using $q\ge2$, we obtain
\[
 \left(\frac{1}{\ln2}\right)^{\kappa q}
 =2^{c_1q}\le q^{c_1q}.
\]
Consequently,
\[
 q^{a_1q}(\log_2(nq))^{\kappa q}
 \le q^{(a_1+c_1)q}(\ln(nq))^{\kappa q}.
\]
Since $a_1+c_1$ and $\kappa$ are fixed constants, we may apply
\eqref{bound:linear} with $a_1+c_1$ in place of $a_1$. We obtain
\[
 q^{a_1q}(\log_2(nq))^{\kappa q}\le n+q^{C' q}
\]
for a constant $C'$ depending only on $a_1$ and $\kappa$.

Finally, a quantity bounded by
$2^{O(q\log q)}(\log(nq))^{O(q)}$ is at most
$q^{a_1q}(\log_2(nq))^{\kappa q}$ for suitable absolute constants
$a_1\ge0$ and $\kappa\ge1$, chosen sufficiently large to include any
constant factors. Indeed, $2^{a_1q\log_2q}=q^{a_1q}$ and
$\log_2(nq)\ge1$. The preceding bound therefore applies. Since
$q^{C'q}=2^{C'q\log_2q}=2^{O(q\log q)}$, the desired upper bound is
$n+2^{O(q\log q)}$.
\end{proof}

\paragraph{Completing the arithmetic
running-time analysis.}

We now apply Corollary~\ref{cor:additive-runtime} to the total
cost of all binary-search trials, rather
than to the cost of each trial separately.
By~\eqref{eq:rawtime}, there exist absolute constants
$a_1\ge0$ and $\kappa\ge1$ such that the total trial cost is
bounded by
\[
q^{a_1q}(\log(nq))^{\kappa q}.
\]
Corollary~\ref{cor:additive-runtime} therefore gives
\[
q^{a_1q}(\log(nq))^{\kappa q}
 \le n+q^{Cq}
 =n+2^{O(q\log q)}
\]
for a suitable absolute constant $C$.

The shared preprocessing in Section~\ref{sec:optimization}
requires $O(n)$ operations, apart from
terms already covered by the
parameter-dependent bound. The local residual vectors of the distinct DP table entries used in the final recursion tree are computed only once. Their cost is also bounded by
$F(q,n)$ and is therefore absorbed by
Corollary~\ref{cor:additive-runtime}.

The selected multiset is expanded only
for the final accepted trial. Section~\ref{sec:reconstruction-size}
shows that expansion, slot matching,
forest repair, and assignment of the
original jobs require $O(n)$ additional operations, once the row-indexed lists are initialized and the local residual vectors of the distinct DP entries have been computed. The latter costs are bounded by $F(q,n)$, as explained above.
The tiny jobs are subsequently inserted
in $O(n)$ time.

Combining these contributions, we obtain
the total arithmetic running time
\begin{equation}
2^{O(q\log q)}+O(n).
\label{eq:final-arithmetic}\tag{29}
\end{equation}
Since $q=\lceil100/\varepsilon\rceil$,
this equals
\[
2^{O(1/\varepsilon
       \log(1/\varepsilon))}+O(n).
\]

If the initial selection of the fastest machines is included,
the additive input term is $O(n+m)$.

\paragraph{Bit complexity.}
Let $\Lambda=|I|$ denote the total binary encoding length of
the rational input, including the rational accuracy parameter. For the arithmetic complexity statement, the parameter is used only through the integer $q=\lceil100/\eps\rceil$.
Exact sums of input rationals have polynomial encoding length
in~$\Lambda$: a common denominator can be chosen as the
product of the input denominators, whose bit length is bounded
by their total encoding length. Consequently, $P$,
$S_{\mathrm{tot}}$, $B_0$, and the preprocessing
thresholds have polynomial encoding length.

In the auxiliary integer instance, job sizes and machine
speeds are bounded by fixed polynomials in~$n$.
Recompute $C'$ as the actual makespan of the returned
assignment. Each machine's work is a sum of at most~$n$
bounded integers, and its speed is a bounded positive integer.
Thus $C'$ has $O(\log(n+2))$ bits. Since
\[
h_p/h_s=B_0/n,
\]
the bound $T_{\mathrm{ub}}=(B_0/n)C'$ also has polynomial
encoding length.

The binary search performs $O(\log q)$ midpoint steps.
Using a common denominator for its endpoints, these steps add
only $O(\log q)$ bits beyond the initial endpoint encoding
lengths. Every grid value is obtained by multiplying
its rational base by
\(
2^\ell(1+r/q),
\qquad
\ell=O(\log(nq)),\quad 0\le r<q.
\)
These values therefore retain polynomial encoding length.
Grid indices, multiplicities, and balance coordinates require
$O(\log(nq))$ bits. The grid can be generated by repeated
doubling and integer comparisons; exact evaluation of
transcendental logarithms is unnecessary.

Exact rational arithmetic, comparisons, and floor/ceiling
operations consequently have polynomial bit cost.
The encoding lengths of table addresses and descriptions are
polynomial in $\Lambda$ and~$q$, since the logarithm of the number of entries is $O(q(\log q+\log\log(nq))+\log\log(n+2))$. For the exact DP of Section~\ref{sec:identical}, even if a stored entry is used repeatedly, the number of copies during full expansion is at most $2^{\lceil\log_{6/5}B\rceil+1}$, so its counter has $O(\log(n+2))$ bits. The same applies to the partial solution cardinalities. The work to manipulate these integers is polynomial in their bit lengths; parameter-only polynomial
factors are absorbed into $2^{O(q\log q)}$.
Since $\log q=O(\Lambda)$, the arithmetic-operation bound
yields bit complexity
\(
2^{O(q\log q)}\Lambda^{O(1)},
\)
with an absolute polynomial exponent. In a sequential bit model, even a polynomial overhead for access to the stored tables preserves the final form $2^{O(q\log q)}+|I|^{O(1)}$: fixed powers of the arithmetic bound have the same form after the polynomial factors in the bit lengths are included. The fixed-accuracy initialization in Section~\ref{sec:optimization} uses the EPTAS of~\cite[Theorem~4]{DBLP:conf/isaac/0001BJMS23} with accuracy $1/2$. Its auxiliary integer processing requirements and speeds are polynomially bounded in $n$, hence its input has polynomial encoding length in $\Lambda$. At fixed accuracy the cited algorithm, including its polynomial-time mixed integer programming step, has polynomial bit complexity and fits this bound.

To obtain the additive bit-complexity statement, write the preceding upper bound as $f(q)\Lambda^d$ for an absolute constant $d$ and $f(q)=2^{O(q\log q)}$. The inequality $uv\le(u^2+v^2)/2$ gives $f(q)\Lambda^d\le (f(q)^2+\Lambda^{2d})/2$. Thus the bit complexity is $2^{O(q\log q)}+|I|^{O(1)}$. This is an additive polynomial input bound, not a linear bit bound. The sharper linear input term $2^{O(q\log q)}+O(n)$ is an arithmetic-operation bound under the supplied-machine convention.

\section{Conditional lower bounds}\label{sec:lowerbound}
The original lower bound of Chen, Jansen and Zhang~\cite{CJZ18} was stated under the Exponential Time Hypothesis (ETH). In view of the recent refutation of ETH discussed in~\cite{SH26}, we use the Satisfiability Hypothesis (SH) of Stearns and Hunt~\cite{SH90}, which is equivalent to Weak ETH by~\cite[Theorem~2.4]{SH26}. The equivalent formula-size version of SH~\cite[Lemma~2.1]{SH26} used here states that for every fixed $\gamma>0$, there is no deterministic algorithm for 3-SAT with $S$ equal to the sum of the numbers of variables and clauses running in time $2^{O(S^{1-\gamma})}$ times a polynomial in the input length.

\begin{theorem}[Lower bound under SH]\label{thm:sh}
Assuming SH, for every fixed $\gamma>0$, there is no deterministic $(1+\eps)$-approximation scheme for $P\|C_{\max}$ with bit complexity
\[
 2^{O((1/\eps)^{1-\gamma})}+|I|^{O(1)}.
\]
The same lower bound holds for $Q\|C_{\max}$.
\end{theorem}
\begin{proof}
The idea is to use the quantitative properties of the reduction of Chen, Jansen and Zhang, rather than their lower bound conditional on ETH. This follows the general method of transferring quantitative lower bounds through reductions under SH~\cite[Theorem~3.1]{SH26}. We give the direct argument for our scheduling parameter. We then choose the accuracy of the approximation scheme sufficiently small to distinguish the two possible cases of the constructed scheduling instance.

Let $S$ denote the sum of the numbers of variables and clauses of a given 3-SAT formula. Fix a positive constant $\alpha=1/d$, where $d\ge2$ is an integer. In the journal article of Chen, Jansen and Zhang~\cite[Lemma~6 and Section~2.2, proof of Theorem~5]{CJZ18}, the reduction first transforms the formula into an instance of a restricted satisfiability problem, denoted by 3SAT$'$, with $O(S)$ variables and clauses. It then constructs an instance $I_{\mathrm{sch}}$ of $P\|C_{\max}$ with $O(S/\alpha)$ jobs and machines, positive integral processing times, and an integral target makespan
\[
 K_0=O(2^{3/\alpha}S^{1+\alpha}).
\]
The construction runs in polynomial time for fixed $\alpha$ and the binary encoding length $|I_{\mathrm{sch}}|$ is polynomial in $S$. The two directions of the correctness proof are given in Lemmas~19 and~20 of~\cite{CJZ18}: the scheduling instance admits a schedule of makespan at most $K_0$ if and only if the original formula is satisfiable. These properties of the reduction do not depend on ETH.

Suppose a deterministic approximation scheme with the stated running time exists for some fixed $0<\gamma<1$. (A scheme for $\gamma\ge1$ would also satisfy the bound for a smaller positive $\gamma$.) As in the derivation of Theorem~1 from Theorem~5 in~\cite{CJZ18}, run the scheme with
\[
 \eps=\frac{1}{K_0+1}.
\]
If the formula is satisfiable, the returned schedule has makespan at most
\[
 (1+\eps)K_0=K_0+\frac{K_0}{K_0+1}<K_0+1.
\]
Otherwise every feasible schedule has makespan at least $K_0+1$, since all processing times are integers. Comparing the makespan of the returned schedule with $K_0+1$ therefore decides satisfiability.

For fixed $\alpha$ and $\gamma$, the total running time, including the reduction, is bounded by
\[
 2^{O((K_0+1)^{1-\gamma})}+S^{O(1)}
 \le 2^{O(S^{(1+\alpha)(1-\gamma)})}+S^{O(1)},
\]
where the polynomial time needed to read the original formula can also be included. Choose the integer $d\ge2$ sufficiently large that $\alpha=1/d\le\gamma/2$. Then
\[
 (1+\alpha)(1-\gamma)
 =1-\gamma+\alpha(1-\gamma)
 \le1-\frac{\gamma}{2}.
\]
Thus we obtain a deterministic algorithm for 3-SAT with running time $2^{O(S^{1-\gamma/2})}$ times a polynomial in the input length, contradicting the formula-size version of SH stated above. The lower bound for $Q\|C_{\max}$ follows because identical machines are a special case of uniformly related machines.
\end{proof}

This excludes replacing the exponent $k=1/\eps$ by $O(k^{1-\gamma})$ for any fixed $\gamma>0$, but neither $2^{O(k)}$ nor, for example, $2^{O(k/\log k)}$. It is a bit-complexity lower bound, not an unconditional lower bound in an unrestricted unit-cost arithmetic model.

\section{Conclusion}
We obtain EPTASs for both $P\|C_{\max}$ and $Q\|C_{\max}$
using an ILP with columns of bounded $\ell_1$-norm and discrepancy-based dynamic programming. For uniform machines we additionally repair violations of selected linear equality constraints by the graph construction of Section~\ref{sec:repair}.
Writing $k=1/\varepsilon$, the algorithm uses
$2^{O(k\log k)}+O(n)$ arithmetic operations,
provided that the fastest $\min\{m,n\}$
machines are supplied, where $n$ is the original
number of jobs and $m$ is the original number of machines.
Otherwise, selecting these machines requires an additional
$O(m)$ arithmetic operations.
For binary-encoded rational input, the bit complexity is
$2^{O(k\log k)}+|I|^{O(1)}$, with an absolute polynomial exponent.
These techniques may extend to scheduling with additional resource constraints and packing into bins of different capacities, provided that suitable merge operations and repair guarantees can be established. 
The conditional lower bound in Theorem~\ref{thm:sh} leaves the optimal dependence on $k$ unresolved. In particular, does there exist an EPTAS with running time $2^{O(k)}+|I|^{O(1)}$ for identical machines, or for uniform machines? The detecting-matrix constructions for integer programming with few constraints~\cite{KPW19} are an interesting historical direction, but their original ETH-based hardness conclusion is not a valid scheduling lower bound under SH without an additional quantitative reduction preserving the makespan gap. We make no such claim here.

\section*{Declaration of Use of Generative AI.}
The development of this work involved extensive and iterative discussions with OpenAI's ChatGPT. The author formulated the research questions, provided many of the underlying mathematical and algorithmic ideas, identified relevant techniques and connections to previous research, and guided the overall direction of the investigation.
ChatGPT assisted with organizing the presentation, preparing, and revising the LaTeX manuscript.  The author takes full responsibility for the scientific content, mathematical correctness, originality, and conclusions of the manuscript.

\end{document}